\documentclass[11pt,a4paper]{article}
\usepackage[margin=26mm,top=24mm,bottom=25mm]{geometry}
\usepackage{graphicx}
\usepackage{tikz}
\usepackage[T1]{fontenc}
\usepackage{amsmath,amssymb,amsthm}
\usepackage{newtxtext,newtxmath,microtype,booktabs,tabularx}
\usepackage[font=small,labelfont=bf,labelsep=period]{caption}
\usepackage[hidelinks]{hyperref}
\usepackage{orcidlink}
\usepackage{subfiles}
\newtheorem{theorem}{Theorem}
\newtheorem{lemma}{Lemma}
\AddToHook{env/lemma/begin}{\samepage}
\theoremstyle{definition}
\newtheorem*{centralproblem}{Central Problem}
\theoremstyle{plain}
\newcommand{\NP}{\mathrm{NP}}
\newcommand{\coNP}{\mathrm{coNP}}
\newcommand{\abstractcite}[2]{\nocite{#1}\hyperlink{cite.#1}{\mbox{[#2]}}}
\newcommand{\paperref}[2]{\ifSubfilesClassLoaded{#2}{\ref{#1}}}

\AddToHook{cmd/thebibliography/after}{%
  \setlength{\itemsep}{2pt}\setlength{\parskip}{0pt}%
  \ifSubfilesClassLoaded{}{\addcontentsline{toc}{section}{References}}}
\newcommand{\paperreferences}{%
  \begingroup\small
  \bibliographystyle{abbrvurl}
  \bibliography{prior-work}%
  \endgroup}
\newcolumntype{Y}{>{\raggedright\arraybackslash}X}
\newcommand{\hiddenconstants}{Hidden constants in asymptotic notation may depend on \(H\).}
\newcommand{\para}[1]{\par\smallskip\noindent\textbf{#1.}\enspace\ignorespaces}
\title{A Kernelization Meta-Theorem for\\[1pt]
  \(H\)-Free Edge Modification}
\author{%
  Kangyi Tian\textsuperscript{1}\,\orcidlink{0009-0004-1756-8804}
  \qquad
  Haotian Pan\textsuperscript{2,3}\,\orcidlink{0009-0000-4835-7760}
  \qquad
  Mingyu Xiao\textsuperscript{1}\,\orcidlink{0000-0002-1012-2373}\\[0.4em]
  \normalsize\textsuperscript{1}\,University of Electronic Science and Technology of China, Chengdu, China\\
  \normalsize\textsuperscript{2}\,University of Science and Technology of China, Hefei, China\\
  \normalsize\textsuperscript{3}\,Shanghai Innovation Institute, Shanghai, China\\[0.3em]
  \small\href{mailto:kangyitian947@gmail.com}{\texttt{kangyitian947@gmail.com}}
  \quad
  \href{mailto:haotianpan@mail.ustc.edu.cn}{\texttt{haotianpan@mail.ustc.edu.cn}}
  \quad
  \href{mailto:myxiao@uestc.edu.cn}{\texttt{myxiao@uestc.edu.cn}}%
}
\hypersetup{pdfauthor={Kangyi Tian and Haotian Pan and Mingyu Xiao}}
\date{December 2026}
\makeatletter
\renewcommand{\@maketitle}{%
  \begin{center}
    {\Large\bfseries \@title\par}
    \vspace{0.8em}
    {\large\begin{tabular}{c}\@author\end{tabular}\par}
    \vspace{0.5em}
    {\small \@date\par}
  \end{center}}
\makeatother

\newcommand{\moduledef}{A set \(M\subseteq V(H)\) is a \emph{module}
if every vertex outside \(M\) is adjacent to all or none of \(M\).}

\begin{document}
\documentclass[main.tex]{subfiles}
\begin{document}
\maketitle
\begin{abstract}
For a fixed graph \(H\), \(H\)-\textsc{Free Edge Modification} asks whether at most \(k\) edge modifications can transform a given graph \(G\) into a graph with no induced copy of \(H\).
There are three variants: edge deletion, edge completion (adding edges), and edge editing (allowing both operations).

We establish two kernelization meta-theorems, giving upper and lower bounds on the number of vertices in a kernel.
Let \(H\) be connected with clique number \(t\ge3\), and suppose that \(H\) is complete or has at most four vertices.
We obtain a kernel with \(O(k^{(t-1)/2}\sqrt{\log k})\) vertices for \(H\)-free edge deletion.
If \(H\) has a unique maximum clique, the same bound applies to editing, and both bounds become linear when \(t=3\).
For \(K_t\)-free edge deletion and editing with \(t\ge4\), we halve the polynomial exponent in the previous \(O(k^{t-1})\) vertex bound \abstractcite{Tsur21}{Tsur, IPL~2021}.
For paw-free edge deletion and editing, we obtain linear vertex kernels, improving on the previous bounds of \(O(k^4)\) vertices for deletion \abstractcite{YKC21}{Yuan et al., TCS~2021} and \(O(k^6)\) vertices for editing \abstractcite{ELS20}{Eiben et al., IPEC~2020}.
For diamond-free edge deletion, we improve the quadratic bound \abstractcite{TPX25}{Tian et al., COCOON~2024} to \(O(k\sqrt{\log k})\) vertices.
Our lower bounds show that the new bounds for paw-free deletion and editing and diamond-free deletion are optimal up to constant factors, and that the new polynomial exponent for \(K_t\)-free deletion and editing is optimal, assuming \(\NP\ne\coNP\).
We also obtain improved vertex bounds for diamond-free editing, prison-free deletion, and all three variants of \(P_4\)-free edge modification.

Inspired by the re-encoding technique for \(d\)-\textsc{Hitting Set} \abstractcite{SX26}{Sheng and Xiao, arXiv~2026}, we develop a graph-based re-encoding framework that uses adjacencies in a smaller graph to encode and enforce the conditions under which a candidate modification set is feasible.
\end{abstract}

\ifSubfilesClassLoaded{}{%
  \clearpage
  \setcounter{tocdepth}{3}
  \tableofcontents
  \clearpage
}

\section{Introduction}\label{sec:intro}
For a fixed graph \(H\), \(H\)-\textsc{Free Graph Modification} asks whether a given graph \(G\) can be transformed into a graph containing no induced copy of \(H\) by at most \(k\) modifications.
Depending on the allowed operations, we distinguish vertex deletion, edge deletion, edge completion (adding edges), and edge editing (adding or deleting edges).
These problems have been extensively studied in parameterized complexity~\cite{Cai96,CaiCai15,CDFG23,MS22}.
For instance, \(K_2\)-free vertex deletion is \textsc{Vertex Cover}~\cite{CKJ01,KPSXZ26,Lampis11}, \(P_3\)-free edge editing is \textsc{Cluster Editing}~\cite{CC12,CM12,FS26,KPSXZ26}, and \(P_4\)-free edge editing is \textsc{Cograph Editing}~\cite{CPT24,Tsur20}.

For every fixed graph \(H\) on \(h\ge2\) vertices, \(H\)-free vertex deletion is NP-complete~\cite{LY80} but is fixed-parameter tractable with respect to \(k\)~\cite{Cai96}.
Since vertex deletion cannot create new induced copies of \(H\), a solution is precisely a set of at most \(k\) vertices intersecting every induced copy of \(H\) in the input graph.
The vertex sets of these copies define an instance of \(h\)-\textsc{Hitting Set}~\cite{FKNRSSTW08,FG06}.
The standard kernelization reductions for this problem yield a kernel with \(O(k^{h-1})\) elements drawn from the original universe~\cite{AbuKhzam10,LiuXHS27,Moser10,vanBevern14}, and hence a kernel with \(O(k^{h-1})\) vertices for \(H\)-free vertex deletion.
For fixed \(d\ge3\), Sheng and Xiao~\cite{SX26} recently improved the element bound for \(d\)-\textsc{Hitting Set} to \(O(k^{7/4}\log^{3/2} k)\) deterministically and \(O(k\log^3 k)\) with one-sided error.
However, their kernels introduce new elements, so the improved bounds do not transfer directly to \(H\)-free vertex deletion.

Although edge modification is fixed-parameter tractable for every fixed \(H\)~\cite{Cai96}, the existence of polynomial kernels remains unresolved for some graphs \(H\), even on four vertices~\cite{CDFG23,YSX26}.
A fundamental difficulty is that edge modifications may create new induced copies of \(H\), so the reduction to \textsc{Hitting Set} does not extend directly.
For example, deleting an edge \(uv\) from any four-clique containing it creates a diamond (the graph obtained from \(K_4\) by deleting one edge).
Thus, destroying all the induced copies of \(H\) in the input graph is necessary but not sufficient in general: one must also account for the new copies that the chosen modifications may create.
This motivates the following central question.

\begin{centralproblem}
\emph{Can we adapt the kernelization techniques for \textsc{Hitting Set} to obtain small vertex kernels for \(H\)-free edge modification?}
\end{centralproblem}

To address this question, we build on the re-encoding technique of Sheng and Xiao~\cite{SX26}, which uses hashing and Boolean constraints to encode a small hitting set. For edge modification, our approach re-encodes the verification of a candidate solution directly through graph adjacencies. The challenge is to enforce the verification constraints through induced copies of \(H\) without introducing unintended obstructions. We obtain complementary meta-theorems for the vertex complexity of kernels; Section~\ref{sec:techniques} outlines the underlying techniques.

\subsection{Related Work}\label{sec:related}
In 1996, Cai~\cite{Cai96} proved that graph modification is fixed-parameter tractable for every graph class defined by finitely many forbidden induced subgraphs, even when vertex deletions, edge deletions, and edge additions are allowed together.
Two decades later, Aravind, Sandeep and Sivadasan~\cite{AravindSS17} completed the classical complexity classification of \(H\)-free edge modification: deletion, completion, and editing are NP-complete when \(H\) has at least two edges, at least two nonedges, and at least three vertices, respectively, and are polynomial-time solvable in the remaining cases.

For vertex deletion, the reduction to \textsc{Hitting Set} yields a polynomial kernel for every fixed finite family of forbidden induced subgraphs.
The situation is substantially more complicated for edge modification.
Shamir, Sharan and Tsur~\cite{SST04} studied the complexity of the three variants of cluster graph modification. For \textsc{Cluster Editing}, the early kernelization of Gramm et al.~\cite{GGHN05}, followed by further work on kernelization and preprocessing~\cite{Guo06,FLRS07,Guo09}, led to the \(2k\)-vertex kernels of Chen and Meng~\cite{CM12} and Cao and Chen~\cite{CC12}. For \textsc{Cluster Deletion}, the best known kernels also contain at most \(2k\) vertices~\cite{BBCKP22,GG23}; for its relation to \textsc{Strong Triadic Closure}, see Gr\"uttemeier and Komusiewicz~\cite{GK20}.
At IWPEC 2006, Cai~\cite[Section~2.1.3]{BCCFTM06} asked whether \(H\)-free edge deletion admits a polynomial kernel for every fixed graph \(H\).
Kratsch and Wahlstr\"om~\cite{KW13} answered this question in the negative by exhibiting a seven-vertex graph \(H\) for which neither deletion nor editing admits a polynomial kernel.
Throughout this subsection, lower bounds excluding polynomial kernels are conditional on \(\NP\nsubseteq\coNP/\mathrm{poly}\).

A major goal is therefore to characterize, for each type of edge modification, the graphs \(H\) for which a polynomial kernel exists.
The cases with \(h\le4\) have been studied extensively (see, e.g., Cai's thesis~\cite{YCai12}). Figure~\ref{fig:small-patterns} summarizes the prior kernelization status and the best known vertex bounds for connected forbidden graphs on three or four vertices. Among these graphs, the paw is a triangle with a pendant vertex. For complete forbidden graphs, edge deletion and editing are equivalent, since adding edges cannot destroy any clique; thus, every kernel for deletion also yields one for editing.
In particular, the kernelization of claw-free edge deletion remained open for over a decade~\cite{ASSClaw17,CKP13}.
Recently, Yuan, Sheng and Xiao~\cite{YSX26} obtained a polynomial kernel for deletion, while Yuan~\cite{Yuan26} ruled out a polynomial kernel for completion.
Our upper-bound meta-theorem does not cover claw-free edge deletion.
Among the graphs on at most four vertices, the remaining open cases concern edge editing for the claw and its complement \(K_3\cup K_1\).

\begin{figure}[!htb]
\centering\small
\newcommand{\patternpicture}[2]{%
  \begin{tikzpicture}[x=1cm,y=1cm,line width=.7pt,line join=round]
    \foreach \name/\x/\y in {#1} \coordinate (\name) at (\x,\y);
    \draw #2;
    \foreach \name/\x/\y in {#1} \fill[blue!60!black] (\name) circle[radius=2.05pt];
  \end{tikzpicture}}
\setlength{\tabcolsep}{3pt}
\renewcommand{\arraystretch}{1.00}
\begin{tabularx}{\linewidth}{@{}l>{\hsize=1.15\hsize\centering\arraybackslash}X>{\hsize=1.03\hsize\centering\arraybackslash}X>{\hsize=1.05\hsize\centering\arraybackslash}X>{\hsize=.77\hsize\centering\arraybackslash}X@{}}
\toprule
& \patternpicture{a/0/0,b/.56/.76,c/1.12/0}{(a)--(b)--(c)}
& \patternpicture{a/0/0,b/.48/.80,c/.96/0}{(a)--(b)--(c)--cycle}
& \patternpicture{a/0/0,b/.52/.70,c/1.04/0,d/1.56/.70}{(a)--(b)--(c)--(d)}
& \patternpicture{a/0/0,b/0/.76,c/.76/.76,d/.76/0}{(a)--(b)--(c)--(d)--cycle}\\
Modification & \(P_3\) & \(K_3\) & \(P_4\) & \(C_4\)\\
\midrule
Deletion   & \(2k\)~\cite{BBCKP22,GG23} & \((2+\epsilon)k\)~\cite{LiuX27} & \(O(k^3)\)~\cite{GHPP13} & No~\cite{CaiCai15,GHPP13}\\
Completion & P & P & \(O(k^3)\)~\cite{GHPP13} & No~\cite{CaiCai15}\\
Editing    & \(2k\)~\cite{CC12,CM12} & \((2+\epsilon)k\)~\cite{LiuX27} & \(O(k^2\log k)\)~\cite{CPT24} & No~\cite{CaiCai15}\\
\midrule
& \patternpicture{a/0/0,b/.56/.93,c/1.12/0,d/.56/.31}{(a)--(b)--(c)--cycle (a)--(d)--(b) (d)--(c)}
& \patternpicture{a/0/0,b/.46/.80,c/.92/0,d/1.59/0}{(a)--(b)--(c)--cycle (c)--(d)}
& \patternpicture{a/0/.43,b/.68/.86,c/1.36/.43,d/.68/0}{(a)--(b)--(c)--(d)--cycle (b)--(d)}
& \patternpicture{a/0/0,b/.56/.93,c/1.12/0,d/.56/.31}{(a)--(d)--(b) (d)--(c)}\\
Modification & \(K_4\) & Paw & Diamond & Claw \(K_{1,3}\)\\
\midrule
Deletion   & \(O(k^3)\)~\cite{Tsur21} & \(O(k^4)\)~\cite{YKC21} & \(O(k^2)\)~\cite{TPX25} & \(k^{O(1)}\)~\cite{YSX26}\\
Completion & P & \(38k\)~\cite{YKC21} & P & No~\cite{Yuan26}\\
Editing    & \(O(k^3)\)~\cite{Tsur21} & \(O(k^6)\)~\cite{ELS20} & \(O(k^6)\)~\cite{TX26} & \textbf{Open}~\cite{YSX26}\\
\bottomrule
\end{tabularx}
\caption{Prior kernelization results for connected forbidden graphs on three or four vertices.
Numerical entries give the best previously known upper bounds on the number of vertices, with \(\epsilon>0\) fixed. P denotes polynomial-time solvability~\cite{AravindSS17}, No excludes a polynomial kernel unless \(\NP\subseteq\coNP/\mathrm{poly}\), and Open denotes unresolved existence of a polynomial kernel. Complementation interchanges deletion and completion and preserves editing, so the results also cover the complementary patterns.}
\label{fig:small-patterns}
\end{figure}

The vertex bounds in Figure~\ref{fig:small-patterns} reflect a sequence of improvements. Tsur~\cite{Tsur21} refined the kernels for complete forbidden graphs. For the paw, Yuan, Ke and Cao~\cite{YKC21} established polynomial kernels for deletion and completion, while Eiben, Lochet and Saurabh~\cite{ELS20} established one for editing. For \(P_4\)-free edge modification, Guillemot et al.~\cite{GHPP13} gave polynomial kernels, and Crespelle, Pellerin and Thomass\'e~\cite{CPT24} later improved the bound for editing. For triangle-free edge deletion, Br\"ugmann, Komusiewicz and Moser~\cite{BKM09} obtained a \(6k\)-vertex kernel, which Sheng and Xiao~\cite{SX24} improved to \(3k\) and Liu and Xiao~\cite{LiuX27} further improved to \((2+\epsilon)k\) for every fixed \(\epsilon>0\). The initial polynomial kernel for diamond-free edge deletion~\cite{FGKNU11} was improved to cubic kernels~\cite{SS15,CRSY22}, and then to a quadratic kernel~\cite{TPX25}. For diamond-free edge editing, Cao et al.~\cite{CRSY22} obtained an \(O(k^8)\)-vertex kernel, which Tian and Xiao~\cite{TX26} reduced to \(O(k^6)\) vertices.

For graphs \(H\) on at least five vertices, Cai and Cai~\cite{CaiCai15} settled the existence of polynomial kernels for paths, cycles, and 3-connected graphs.
Marx and Sandeep~\cite{MS22} conjectured that, for such graphs, \(H\)-free edge editing admits a polynomial kernel only if \(H\) is complete or edgeless, and that \(H\)-free edge deletion admits one only if \(H\) is complete or has at most one edge.
They reduced these conjectures to nine and nineteen graphs, respectively.
However, Bel Houari-Durand, Eiben and Wahlstr\"om~\cite{BEW25} refuted the deletion conjecture by considering the prison, the graph obtained from \(K_5\) by deleting two incident edges.
They gave a polynomial kernel for prison-free edge deletion and ruled out one for completion; the editing case remains open.

Beyond establishing the existence of polynomial kernels, much effort has been devoted to reducing their vertex bounds. Most previous improvements rely on separate structural analyses for individual forbidden graphs, motivating a unified framework for upper and lower bounds.

\subsection{Our Contribution}\label{sec:consequences}
Our results concern the vertex complexity of decision kernels for \(H\)-free edge modification.
We first establish a meta-theorem giving upper bounds and then a complementary meta-theorem giving lower bounds.

Throughout, let \(h=|V(H)|\), \(t=\omega(H)\), \(L=\log_2(k+2)\), and \(R=(\log_2 L)/L\).
For each of the three edge modification problems, let \(\tau_H(G)\) denote the minimum number of permitted unordered vertex pairs needed to hit every induced copy of \(H\) in \(G\), where a pair hits a copy if both of its endpoints belong to the copy.
For deletion, only edges are permitted; for completion, only nonedges; and for editing, any pair of distinct vertices is permitted.
The dependence of \(\tau_H(G)\) on the modification type is implicit.

\begin{theorem}[Upper-Bound Meta-Theorem for Vertex Kernels]\label{thm:intro-upper}
If \(H\) is connected with \(t\ge3\) and is either complete or has at most four vertices, then \(H\)-free edge deletion admits a kernel with
\[
 O\bigl(k^{(t-1)/2}\sqrt L\bigr) \text{ vertices.}
\]
Under the same hypotheses, if the maximum clique of \(H\) is unique, the bound also holds for editing, and both bounds improve to \(O(k)\) for \(t=3\).
For \(K_3\), \(6k\) vertices suffice.

For any graph \(H\) with \(t\ge3\) such that some edge belongs to every maximum clique of \(H\), \(O(k^{(h-1)/2}\sqrt L)\) vertices suffice for deletion or editing provided that the minimum number of modifications for the corresponding variant equals \(\tau_H(G)\) for every graph \(G\).

Diamond-free edge editing and prison-free edge deletion admit kernels with \(O(k^{5/2}\sqrt L)\) vertices.
For \(P_4\), all three edge modification problems admit kernels with \(O(kL^2)\) vertices.
\end{theorem}

For the lower bounds, let \(s\) be the number of vertices common to all maximum cliques of \(H\), and put \(q=\max\{3,s\}\).
\moduledef\ In particular, we allow \(M=V(H)\).

\begin{theorem}[Lower-Bound Meta-Theorem for Vertex Kernels]\label{thm:intro-lower}
Assume \(\NP\ne\coNP\).
If \(t\ge3\) and \(s\ge2\), then neither \(H\)-free edge deletion nor \(H\)-free edge editing admits a kernel with
\[
 o\bigl(k^{(q-1)/2}R^{q-3}\bigr) \text{ vertices.}
\]
For the diamond, stronger bounds hold: deletion admits no kernel with \(o(k\sqrt L)\) vertices, and editing admits no kernel with \(o(k^2\exp(-c\sqrt L))\) vertices for some absolute constant \(c>0\).

If \(H\) has a module inducing \(P_4\), then none of the three edge modification problems admits a kernel with \(o(\sqrt{kL})\) vertices.
\end{theorem}

Table~\ref{tab:applications} summarizes the consequences of our two meta-theorems and compares them with the best previous vertex bounds.

\begin{table}[!ht]
\caption{Applications of the upper- and lower-bound meta-theorems to vertex kernels.
The upper-bound columns count vertices; the last column gives vertex bounds excluded under \(\NP\ne\coNP\). Boldface marks the best listed upper bound or an open polynomial-kernel case, and a dagger \((\dagger)\) indicates tightness up to constant factors under the same assumption. An em dash means no upper bound is obtained here. The output parameter may exceed \(k\); \(\epsilon>0\) is fixed and \(c>0\) is an absolute constant.}
\label{tab:applications}
\centering\small
\newcommand{\bestbound}[1]{{\boldmath\(#1\)}}
\setlength{\tabcolsep}{3pt}
\renewcommand{\arraystretch}{1.23}
\begin{tabular*}{\linewidth}{@{\extracolsep{\fill}}llccc@{}}
\toprule
Pattern & Modification & Previous upper bound & Our upper bound & Excluded size\\
\midrule
Triangle & Deletion, editing & \bestbound{(2+\epsilon)k}\textsuperscript{\textdagger}~\cite{LiuX27} & \(6k\) & \(o(k)\)\\
\(K_t,\ t\ge4\) & Deletion, editing & \(O(k^{t-1})\)~\cite{Tsur21} & \bestbound{O(k^{(t-1)/2}\sqrt L)} & \(o(k^{(t-1)/2}R^{t-3})\)\\
\addlinespace[2pt]
Paw & Deletion & \(O(k^4)\)~\cite{YKC21} & \bestbound{O(k)}\textsuperscript{\textdagger} & \(o(k)\)\\
Paw & Editing & \(O(k^6)\)~\cite{ELS20} & \bestbound{O(k)}\textsuperscript{\textdagger} & \(o(k)\)\\
Diamond & Deletion & \(O(k^2)\)~\cite{TPX25} & \bestbound{O(k\sqrt L)}\textsuperscript{\textdagger} & \(o(k\sqrt L)\)\\
Diamond & Editing & \(O(k^6)\)~\cite{TX26} & \bestbound{O(k^{5/2}\sqrt L)} & \(o(k^2\exp(-c\sqrt L))\)\\
Prison & Deletion & \(O(k^{65})\)~\cite{BEW25} & \bestbound{O(k^{5/2}\sqrt L)} & \(o(k^{3/2}R)\)\\
Prison & Editing & \textbf{Open}~\cite{BEW25} & \textemdash & \(o(k^{3/2}R)\)\\
\addlinespace[2pt]
\(P_4\) & Deletion, completion & \(O(k^3)\)~\cite{GHPP13} & \bestbound{O(kL^2)} & \(o(\sqrt{kL})\)\\
\(P_4\) & Editing & \(O(k^2 L)\)~\cite{CPT24} & \bestbound{O(kL^2)} & \(o(\sqrt{kL})\)\\
\bottomrule
\end{tabular*}
\par\smallskip\raggedright
\end{table}

For \(H=K_t\), we have \(h=s=t\). For every \(t\ge4\), the new upper bound halves the polynomial exponent in the previous \(O(k^{t-1})\) bound, and the upper and lower bounds have the same polynomial exponent in \(k\), assuming \(\NP\ne\coNP\).
In particular, for \(K_4\) the previous cubic bound is reduced to \(O(k^{3/2}\sqrt L)\) vertices, while kernels with \(o(k^{3/2}R)\) vertices are ruled out. Only polylogarithmic factors separate the upper and lower bounds.

The paw and the diamond illustrate a finer distinction: both have clique number three, but the paw has a unique maximum clique, whereas the two maximum cliques of the diamond share exactly one edge.
For the paw, the linear vertex bounds for deletion and editing are tight up to constant factors.
For diamond-free edge deletion, the stronger lower bound shows that even the factor \(\sqrt L\) in the upper bound is unavoidable.
Thus, assuming \(\NP\ne\coNP\), the clique number alone does not determine whether a linear vertex kernel exists.
For diamond-free edge editing, we also substantially improve the previous bound, although a gap remains between our upper and lower bounds.

For the prison, our upper bound for edge deletion improves the previous \(O(k^{65})\) bound to \(O(k^{5/2}\sqrt L)\) vertices.
The prison has a unique maximum clique of order four, so the same lower bound as for \(K_4\) applies to both prison-free edge deletion and editing, even though the existence of a polynomial kernel for the editing variant remains open.
Finally, for \(P_4\) we obtain a nearly linear vertex kernel for each of the three variants. Taking the entire path as the module in Theorem~\ref{thm:intro-lower} rules out kernels with \(o(\sqrt{kL})\) vertices for all three variants.

\subsection{Overview of Techniques}\label{sec:techniques}
Our upper-bound approach is based on re-encoding a verification procedure rather than retaining a small set of vertices of the input graph.
In the kernel of Sheng and Xiao~\cite{SX26} for \(d\)-\textsc{Hitting Set}, each Boolean variable gives two elements of the new hitting-set instance, regardless of the number of constraints on these variables.
For edge modification, we aim to store and enforce many verification constraints through the adjacencies of a graph with few vertices.

Our construction has three main steps (Figure~\ref{fig:technique-steps}(a)).
First, we preprocess the input graph into tables for verifying a candidate set of at most \(k\) modifications.
Second, we express this verification by a small amount of ordinary Boolean computation and tests that forbid incompatible choices of rows and columns in Boolean matrices.
Third, we encode these constraints in an equivalent instance of the original graph modification problem.
If the stored data and the total area of the matrices are \(O(B)\), and the remaining computation is sufficiently small, our goal is a kernel with \(O(\sqrt B)\) vertices, exploiting the \(\binom v2\) potential adjacencies of a graph on \(v\) vertices.
Throughout, guessing a candidate solution or verification data means encoding these choices in the output instance, not enumerating them during kernelization.
We illustrate the approach using diamond-free edge deletion.

\begin{figure}[!htb]
\centering
\begin{tikzpicture}[
  stage/.style={draw,rounded corners=3.5pt,line width=.45pt,
                inner xsep=6pt,inner ysep=3pt,minimum height=18pt,
                font=\small,align=center},
  proof ref/.style={font=\footnotesize,anchor=east,inner sep=0pt},
  method/.style={font=\footnotesize,anchor=west,align=left,inner sep=0pt},
  transition/.style={->,>=latex,line width=.48pt}]
  \newcommand{\proofstep}[5]{%
    \draw[transition] (#1.south) --
      node[midway,proof ref,xshift=-8pt] {#3}
      node[midway,method,xshift=8pt] {\textbf{#4}\\#5}
      (#2.north);}

  \node[font=\small\bfseries] at (0,.72) {(a) Upper bounds};
  \node[stage] (input) at (0,0)
    {\(H\)-\textsc{Free Edge Modification} \((G,k)\)};
  \node[stage] (test) at (0,-1.86)
    {Verification data: \(O(B)\) bits};
  \node[stage] (constraints) at (0,-3.72)
    {Boolean constraints and matrices};
  \node[stage] (copies) at (0,-5.58)
    {Graph encoding the constraints};
  \node[stage] (kernel) at (0,-7.44)
    {Kernel \((J,K)\) on \(O(\sqrt B)\) vertices};

  \proofstep{input}{test}
    {Secs.~\paperref{sec:upper-app}{3.2}--\paperref{sec:paw}{3.4}}
    {Preprocess the graph}
    {Build tables to check a solution.}
  \proofstep{test}{constraints}
    {Sec.~\paperref{sec:read-check}{3.1.1}}
    {Check table reads}
    {Distribute data among buckets.}
  \proofstep{constraints}{copies}
    {Sec.~\paperref{sec:realize-checks}{3.1.2}}
    {Encode the constraints}
    {Exact budget enforces choices.}
  \proofstep{copies}{kernel}
    {Sec.~\paperref{sec:packing-labels}{3.1.3}}
    {Identify vertices}
    {Track pairs; lift triangles.}

  \begin{scope}[xshift=7.95cm]
    \node[font=\small\bfseries] at (0,.72) {(b) Lower bounds};
    \node[stage] (lookup) at (0,0)
      {Table \(T\) and address circuit \(C\)};
    \node[stage] (instance) at (0,-1.86)
      {\(H\)-\textsc{Free Edge Modification} \((G,k)\)};
    \node[stage,dashed] (collision) at (0,-3.72)
      {Two distinct tables give the same kernel};
    \node[stage] (list) at (0,-5.58)
      {Polynomial-size list of candidates};
    \node[stage] (collapse) at (0,-7.44)
      {\(\NP=\coNP\)};

    \proofstep{lookup}{instance}
      {Secs.~\paperref{sec:lower-app}{4.2}--\paperref{sec:module-lower}{4.4}}
      {Encode a table lookup}
      {Allow \(2^{\Omega(F(k))}\) different tables.}
    \proofstep{instance}{collision}
      {Lemma~\paperref{lem:lookup-bound}{44}}
      {Assume a small kernel}
      {\(o(\sqrt{F(k)})\) vertices take \(o(F(k))\) bits.}
    \proofstep{collision}{list}
      {Lemma~\paperref{lem:prefix}{43}}
      {Prune candidate prefixes}
      {Retain the unique output if it exists.}
    \proofstep{list}{collapse}
      {Lemma~\paperref{lem:lookup-bound}{44}}
      {Apply parity constraints}
      {Certify circuit unsatisfiability.}
  \end{scope}
\end{tikzpicture}
\caption{Proof frameworks for upper and lower bounds on vertex-kernel size.
(a) For \(H\) with clique number at least three and an edge common to all maximum cliques, under the storage, computation and selector bounds, graph encoding and vertex identification yield a kernel on \(O(\sqrt B)\) vertices; both the stored data and the total matrix area are \(O(B)\). The identification preserves tracked pairs and ensures that every resulting triangle lifts to the original construction.
(b) A table-lookup reduction admits at least \(2^{\Omega(F(k))}\) distinct tables. For each fixed allowed address circuit \(C\), a hypothetical kernel on \(o(\sqrt{F(k)})\) vertices forces a collision between two distinct tables, leading to the prefix-pruning and parity arguments that imply \(\NP=\coNP\).}
\label{fig:technique-steps}
\end{figure}
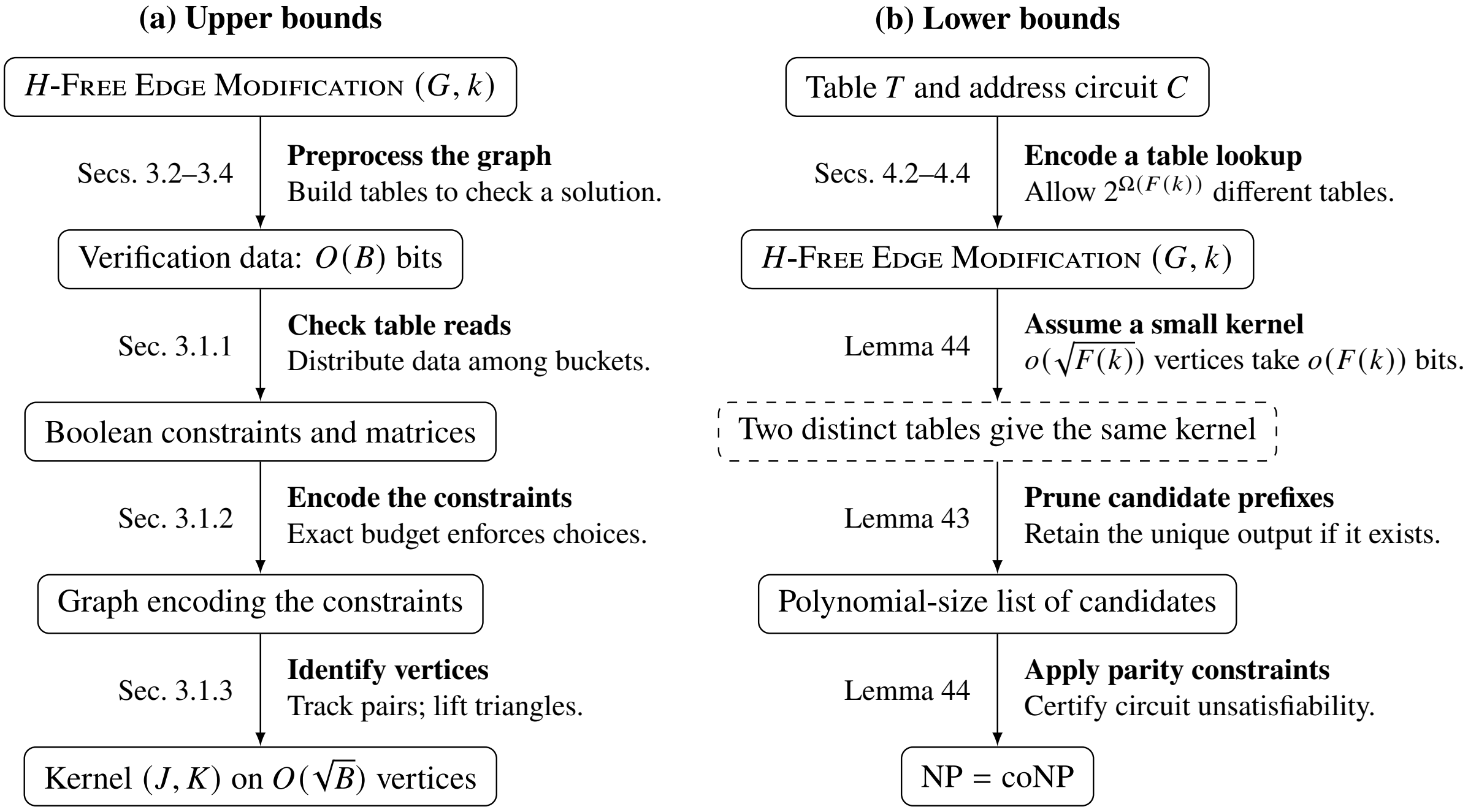

\para{Verifying a candidate solution: diamond deletion}
Consider a clique on \(a,b,c,d\) and two additional vertices \(x,y\), each adjacent only to \(a,b\).
The five induced diamonds have just one edge in common, namely \(ab\).
Deleting \(ab\) destroys all five but creates a new diamond on \(a,b,c,d\).
Deleting \(cd\) as well leaves the diamond-free graph \(K_{2,4}\).
Thus one deletion suffices to hit every original diamond, but two deletions are necessary to make the graph diamond-free.

The key to our verification is that edge deletions can create diamonds but cannot create triangles.
A graph is diamond-free if and only if its edges can be partitioned into cliques so that every triangle lies entirely in one of them (the cliques may share vertices but not edges).
Indeed, in a diamond-free graph the common neighbors of each edge form a clique, so the maximal cliques (those not properly contained in another clique) give such a partition.
Conversely, two triangles sharing an edge must lie in the same clique and hence their third vertices must be adjacent.

Let \(F\) be a proposed set of at most \(k\) deletions and let \(\mathcal Q\) be a partition of the edges of \(G-F\) into cliques.
Since no triangle lies in two such cliques, it suffices to check that
\[
  \sum_{Q\in\mathcal Q}\binom{|Q|}{3}
  = \text{number of triangles in }G-F.
\]
In our example, deleting \(ab\) leaves exactly two triangles, \(acd\) and \(bcd\).
They share the edge \(cd\) but cannot lie in the same clique, so the left-hand side is at most one whereas the right-hand side is two.
Comparing the two counts therefore detects the newly created diamond.

To compute the left-hand side efficiently, we partition the input edges into parts before the deletions are known.
For every solution \(F\), moving only \(\widetilde O(k^{3/2})\) surviving edges between parts, possibly to new parts, suffices to obtain the maximal cliques of \(G-F\), where \(\widetilde O\) suppresses polylogarithmic factors in \(k\).
We guess these moves, check that every resulting part is a clique, and update the left-hand side using only the affected parts.

We compute the right-hand side independently using the original partition.
The large parts are nearly complete, so we can count their surviving triangles from their missing and deleted edges.
The main difficulty lies in triangles outside the large parts that contain an edge of a special set \(P\) of \(O(k)\) input edges identified by preprocessing.
For each \(uv\in P\), we list the third vertices \(x\) of these triangles.
There are \(O(k^2)\) entries in total, but for every solution only \(O(k^{3/2})\) survive.
Instead of scanning all the entries, we guess the surviving ones and use matrix tests to verify that the list is correct and complete.

\para{Batching the verification by matrix tests}
A \emph{matrix test} associates a Boolean choice with each row and each column of a zero-one matrix.
An entry is selected if both its row and its column are selected; the test requires that no entry equal to one is selected.
Thus a single matrix can encode many forbidden combinations of choices.

For each \(uv\in P\), choose \(u\) to be the endpoint incident with more edges of \(P\), breaking ties consistently.
For every listed third vertex \(x\), put a one in row \(uv\) and column \((u,x)\).
Select the row if \(uv\notin F\) and, initially, the column if \(ux\notin F\).
Every surviving triangle corresponds to a selected one, but a selected one may fail to represent a surviving triangle if \(vx\in F\).
Our choice of \(u\) ensures that each deletion of \(vx\) causes only \(O(\sqrt k)\) such exceptions: either \(v\) is incident with at most \(\sqrt k\) edges of \(P\), or the possible vertices \(u\) are among the \(O(\sqrt k)\) vertices incident with more than \(\sqrt k\) such edges.
We also select every column containing at most \(\sqrt k\) ones, even if the corresponding edge \(ux\) is deleted, to reduce the number of columns whose selection needs to be checked.
This introduces only \(O(\sqrt k)\) additional exceptions per deletion.
Thus for a solution there are only \(O(k^{3/2})\) selected ones, including the exceptions.

As the matrix may be too large to store in full, we extract dense rectangles of bounded total area, divide them into square blocks, and handle the residual entries as individual lists.
We guess which blocks contain selected ones and scan only those blocks and the relevant residual lists.
Matrix tests certify that all other blocks contain no selected ones.
We then discard the exceptions by checking the three edges of each reported triangle and count each surviving triangle only once.
This gives an efficient way to verify all the surviving entries without inspecting the full matrix (Section~\paperref{sec:upper-app}{3.2}).

The same type of test also verifies a read from a stored table.
For a bit read, select a row corresponding to the requested position \(i\) and a column corresponding to the proposed value \(j\in\{0,1\}\), setting \(M_{ij}=1\) exactly when \(j\) differs from the stored bit at position \(i\). Figure~\ref{fig:overview} illustrates how a wrong answer is encoded by a forbidden row--column combination.
To support many reads without duplicating the table for every request, we use a lossless expander of Lu, Oliveira and Zimand~\cite{LOZ22}, as formulated by Bauwens and Zimand~\cite{BZ26}, to distribute encoded data among buckets.
Its expansion property guarantees that any sufficiently small set of requests can retrieve the necessary data from distinct buckets, using at most one packet per bucket.

\begin{figure}[htb]
\centering
\begin{tikzpicture}[x=1cm,y=1cm,font=\small,
  vertex/.style={circle,draw,fill=white,line width=.7pt,inner sep=2pt},
  focus/.style={draw=blue!65!black,fill=blue!7,rounded corners=1.5pt,line width=.7pt},
  accent/.style={text=blue!65!black},
  arrow/.style={->,>=stealth,line width=.75pt}]
  \node at (1.55,1.98) {\textbf{Stored bits}};
  \node at (.72,1.31) {Position \(i\)};
  \node at (2.44,1.31) {Bit \(D_i\)};
  \draw (0,1.02)--(3.10,1.02);
  \draw[focus] (2.05,-.25) rectangle (2.83,.25);
  \foreach \i/\y in {1/.65,2/0,3/-.65}{
    \node at (.72,\y) {\(\i\)};
    \node at (5.76,\y) {\(\i\)};
  }
  \node at (2.44,.65) {\(0\)};
  \node[accent] at (2.44,0) {\(\mathbf{1}\)};
  \node at (2.44,-.65) {\(1\)};
  \draw[arrow] (3.39,0)--(4.85,0);
  \node at (6.96,1.98) {\textbf{Matrix test}};
  \node at (5.76,1.31) {\(M\)};
  \node at (6.98,1.31) {\(0\)};
  \node at (8.14,1.31) {\(1\)};
  \draw (5.20,1.02)--(8.72,1.02);
  \draw (6.39,1.58)--(6.39,-.93);
  \draw[focus] (6.59,-.25) rectangle (7.37,.25);
  \node at (6.98,.65) {\(0\)};
  \node[accent] at (6.98,0) {\(\mathbf{1}\)};
  \node at (6.98,-.65) {\(1\)};
  \node at (8.14,.65) {\(1\)};
  \node at (8.14,0) {\(0\)};
  \node at (8.14,-.65) {\(0\)};
  \draw[arrow] (9.04,0)--(10.45,0);
  \node at (12.86,1.98) {\textbf{Induced diamond}};
  \node[vertex,label=left:\(r_2\)] (r) at (11.52,0) {};
  \node[vertex,label=right:\(c_0\)] (c) at (14.20,0) {};
  \node[vertex,label=right:\(u\)] (u) at (12.86,1.05) {};
  \node[vertex,label=right:\(v\)] (v) at (12.86,-1.05) {};
  \draw[line width=.72pt] (r)--(u)--(c)--(v)--(r);
  \draw[blue!65!black,line width=1.5pt] (r)--(c);
\end{tikzpicture}
\caption{Graph encoding of a bit-read constraint for the diamond.
Row \(i\) specifies the requested position and column \(j\in\{0,1\}\) the proposed value; \(M_{ij}=1\) exactly when \(j\ne D_i\). The highlighted entry \(M_{2,0}=1\) forbids reporting zero when \(D_2=1\). Its edge \(r_2c_0\) forms an induced diamond together with the two nonadjacent vertices \(u,v\), which are shared by all entries equal to one in \(M\).}
\label{fig:overview}
\end{figure}
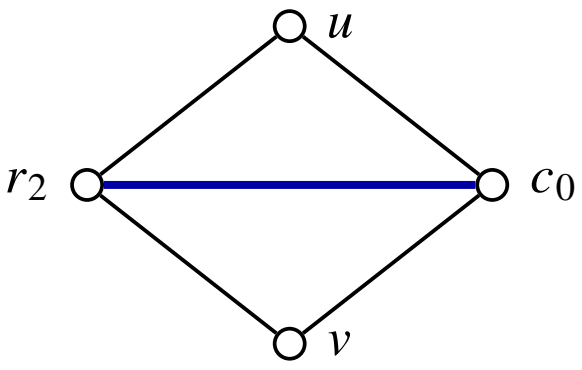

\para{Encoding the tests by induced copies of \(H\)}
Suppose \(t=\omega(H)\ge3\) and the edge \(\alpha\beta\) belongs to every maximum clique of \(H\).
For a matrix \(M\), take one copy of \(H-\{\alpha,\beta\}\) on a vertex set \(W\).
Replace \(\alpha\) and \(\beta\) by independent sets of row and column vertices, respectively, preserving their adjacencies to \(W\).
Join row vertex \(r_i\) to column vertex \(c_j\) precisely when \(M_{ij}=1\).
Each entry equal to one therefore gives an induced copy of \(H\) on \(W\cup\{r_i,c_j\}\).
For the diamond, \(W\) consists of two nonadjacent vertices, and \(r_ic_j\) is the edge shared by the two triangles.

We want selected vertices to retain all their links to \(W\) and unselected ones to lose their links.
However, a solution might simply delete \(r_ic_j\) and destroy the corresponding copy regardless of the choices.
We overcome this difficulty by an exact-budget construction.
We encode the ordinary Boolean constraints by a vertex cover of an auxiliary graph \(Q\), that is, a set of vertices meeting every edge of \(Q\).
Each vertex of \(Q\) is represented by an edge, and each edge of \(Q\) gives an additional induced copy of \(H\) that can be destroyed by deleting either of the two corresponding edges.
The construction ensures that destroying all these additional copies with at most \(K\) modifications yields a vertex cover of size at most \(K\).
We set the output budget \(K\) equal to a lower bound on the cover size.
Equality enforces consistent choices and uses up the entire budget, protecting both the matrix entries and the links of selected vertices.
Under these constraints, selecting both \(r_2\) and \(c_0\) in Figure~\ref{fig:overview} would preserve the highlighted edge and its induced diamond, so this incorrect read is forbidden.
Conversely, an accepting computation yields a cover of size \(K\); deleting the edges representing its vertices removes the links of unselected vertices and destroys the additional copies.

\para{Sharing vertices without creating new obstructions}
The preceding construction enforces the constraints, but using disjoint graphs for all matrices would require too many vertices.
Consider \(m^2\) matrices of order \(b\), indexed by pairs \((i,j)\).
Sharing row vertices for fixed \(i\) and column vertices for fixed \(j\) requires only \(O(mb)\) row and column vertices for \(m^2b^2\) entries.
The challenge is to achieve comparable savings for the entire construction, including the auxiliary copies, without creating unintended induced copies of \(H\).

We develop a labeling scheme for merging vertices with the same label, joining two labels whenever some two vertices with these labels were adjacent before the merging.
The scheme keeps distinct original edges distinct, preserves the prescribed adjacencies and nonadjacencies, and ensures that every triangle in the resulting graph comes from a triangle before merging.
Thus two triangles sharing an edge must already have shared an edge before merging, and the same property extends to cliques of order at least three.

These properties also explain why the prescribed deletions work.
Since every maximum clique of \(H\) contains \(\alpha\beta\), no \(t\)-clique survives in a graph encoding a matrix if the matrix test passes.
Every surviving \(t\)-clique lies in an auxiliary copy of \(H\), and those sharing an edge must lie in the same auxiliary copy, which has lost at least one of its maximum cliques.
Hence no edge belongs to as many \(t\)-cliques as \(\alpha\beta\) does in \(H\), ruling out an induced copy of \(H\).
Under the size bounds on the stored data and the verification, the labeling scheme reduces the entire graph to \(O(\sqrt B)\) vertices (Section~\paperref{sec:extensions}{3.1}).

\para{Applications of the framework}
For diamond deletion, the above verification uses \(O(k^2\log k)\) bits and \(\widetilde O(k^{7/4})\) ordinary steps besides the matrix tests, giving \(O(k\sqrt{\log k})\) vertices.
For the paw, \(O(k^2)\) bits suffice, yielding a linear vertex kernel.
For diamond editing and prison deletion we inspect the neighborhoods in which new copies could arise.
For complete graphs, it suffices to group and hit the original copies, since edge deletions cannot create cliques.
The triangle and the four-vertex path \(P_4\) admit separate constructions based on matchings and the recursive decomposition of \(P_4\)-free graphs, respectively.

\para{Lower bounds}
Our lower bounds proceed in the opposite direction: we encode a large amount of information in a graph and show that it cannot be compressed into a substantially smaller graph.
We start with a bit table and a Boolean circuit specifying which table positions, or \emph{addresses}, may be selected.
We construct an edge modification instance that admits a solution if and only if the circuit can select an address at which the table contains a one (Figure~\ref{fig:technique-steps}(b)).

For \(K_t\), we first encode this choice as the problem of finding a set of at most \(k\) vertices hitting every \((t-1)\)-clique of a \(K_t\)-free graph.
Adding a universal vertex \(z\) extends each such clique to a \(t\)-clique, and every \(t\)-clique contains \(z\).
Selecting a vertex \(x\) corresponds to deleting \(zx\).
Conversely, selecting an endpoint distinct from \(z\) of each deleted edge of a valid modification set recovers a hitting set of no greater size.
For general \(H\) with \(t\ge3\) and \(s\ge2\), the vertices common to all maximum cliques allow us to extend this construction.

For \(K_t\), we encode \(\Omega(k^{t-1}R^{2(t-3)})\) bits.
For diamond deletion, we encode \(\Theta(k^2\log k)\) bits by exploiting the number of deletions needed within cliques to verify a group of bits at once.
By contrast, an instance on \(v\) vertices and a parameter capped at \(\binom v2\) can be described by \(O(v^2)\) bits.
A kernel with \(o(k\sqrt{\log k})\) vertices for diamond deletion would therefore, for each fixed allowed circuit, map some two distinct tables to the same output.

Such a collision gives information about the circuit: if it can select exactly one address, the two tables must agree at that address, since otherwise the two instances would have different answers.
Every position where the tables differ can therefore be ruled out as the unique selectable address.
Adapting the collision argument of Fomin and Golovach~\cite{FG26}, we use these exclusions to prune lists of candidate strings bit by bit while retaining the unique successful output, whenever one exists.
To handle circuits with multiple satisfying assignments, we apply this argument to descriptions of their affine hull (the smallest affine subspace over the binary field containing the assignments), which has a unique canonical description.
If there are satisfying assignments, the resulting polynomial-size list allows us either to find one or to impose a parity constraint that preserves at least one satisfying assignment while strictly decreasing their affine dimension.
Repeating this process gives polynomially verifiable certificates of circuit unsatisfiability and hence implies \(\NP=\coNP\), establishing the lower bounds under the assumption \(\NP\ne\coNP\).

Section~\paperref{sec:preliminaries}{2} collects the preliminaries.
Sections~\paperref{sec:upper}{3} and~\paperref{sec:lower}{4} prove
Theorems~\ref{thm:intro-upper} and~\ref{thm:intro-lower}, respectively.
We conclude in Section~\paperref{sec:conclusion}{5}.

\ifSubfilesClassLoaded{%
  \clearpage
  \AddToHookNext{cmd/thebibliography/after}{\interlinepenalty=10000}%
  \paperreferences
}{}
\end{document}

\section{Preliminaries}\label{sec:preliminaries}
\para{Graph notation}
All graphs are finite, simple, and undirected. The order of a graph \(G\) is \(|V(G)|\). For a vertex set \(X\), let \(\binom X2\) denote the set of unordered pairs of distinct vertices of \(X\); we write \(uv\) for \(\{u,v\}\).
For \(X\subseteq V(G)\), write \(G[X]\) for the subgraph induced by \(X\), \(G-X\) for \(G[V(G)\setminus X]\), and \(\overline G\) for the complement of \(G\). For two graphs \(G,J\) on the same vertex set, \(G\cap J\) denotes the graph with edge set \(E(G)\cap E(J)\).
The open and closed neighborhoods of \(v\) are denoted by \(N_G(v)\) and \(N_G[v]=N_G(v)\cup\{v\}\), respectively, and its degree by \(d_G(v)=|N_G(v)|\). We omit the subscript when the graph is clear. For a set \(F\) of unordered pairs, \(d_F(v)\) denotes the number of pairs in \(F\) incident with \(v\). A vertex \emph{sees} its neighbors and sees an edge if it is adjacent to both endpoints.

Two disjoint vertex sets are \emph{complete} to one another if every pair between them is an edge, and \emph{anticomplete} if no such pair is an edge.
Write \(K_r\) and \(P_r\) for the complete graph and the path on \(r\) vertices, respectively, and \(\omega(G)\) for the clique number of \(G\).
A graph is complete multipartite if its vertex set can be partitioned into independent sets that are pairwise complete to one another.
The complete join of two vertex-disjoint graphs is their disjoint union with all edges added between their vertex sets.
A \emph{cograph} is a \(P_4\)-free graph; its recursive characterization is recalled in Section~\paperref{sec:paths}{3.5}.
Two distinct vertices are twins if their neighborhoods outside the pair coincide; true twins have identical closed neighborhoods and false twins have identical open neighborhoods.
A dominating set of \(G\) is a set \(D\subseteq V(G)\) such that every vertex outside \(D\) has a neighbor in \(D\). Let \(\gamma(G)\) denote the minimum size of such a set.
The definition of a module in Section~\paperref{sec:consequences}{1.2} applies to any graph, not only \(H\).
Throughout, a copy of \(H\) in \(G\) means an induced copy, identified with its vertex set \(X\) satisfying \(G[X]\cong H\).

\para{Edge modifications}
For fixed \(H\), an instance is a pair \((G,k)\) with input parameter \(k\in\mathbb Z_{\ge0}\).
A modification (or change) reverses the adjacency of one unordered pair. Let \(U\) be the set of permitted pairs. For deletion, completion, and editing, respectively, we have
\[
 U=E(G),\qquad
 U=\binom{V(G)}2\setminus E(G),\qquad
 U=\binom{V(G)}2.
\]
Write \(G\triangle F\) for the graph on \(V(G)\) with edge set \(E(G)\mathbin{\triangle}F\), where \(\triangle\) denotes symmetric difference. A set \(F\subseteq U\) is a solution if \(G\triangle F\) is \(H\)-free. The instance \((G,k)\) is a yes-instance if such a solution has size at most \(k\), and a no-instance otherwise.
For edge deletion, we also write \(G-F\) for the resulting graph.
Complementing both \(G\) and \(H\) interchanges deletion and completion and preserves editing, with the same parameter. The same correspondence holds for kernels by complementing the input and output graphs.

\para{Hitting the original copies}
Equivalently, the quantity \(\tau_H(G)\) introduced in Section~\paperref{sec:consequences}{1.2} is the minimum hitting-set size for the family
\[
 \bigl\{U\cap\tbinom X2 : X\subseteq V(G),\ G[X]\cong H\bigr\}
\]
over the universe \(U\).
We have \(\tau_H(G)=0\) if \(G\) is \(H\)-free and \(\tau_H(G)=\infty\) if the family contains an empty set.
Every solution hits this family, since otherwise an original induced copy of \(H\) remains unchanged. The converse need not hold (Section~\paperref{sec:techniques}{1.3}).
For complete \(H\), however, hitting the original copies suffices for deletion and editing, since every original clique must lose an edge and edge deletions cannot create new cliques.
In general, the equality hypothesis in Theorem~\paperref{thm:intro-upper}{1} means that for every \(G\) and \(k\), a hitting set of size at most \(k\) exists if and only if a solution of size at most \(k\) exists; it does not require every hitting set to be a solution.

\para{Kernels and conventions}
A kernelization is a deterministic polynomial-time algorithm mapping \((G,k)\) to an equivalent instance \((J,K)\) of the same problem, with \(|V(J)|\) and the output parameter \(K\) bounded by functions of \(k\). Equivalence means that the instances have the same yes/no answer.
We measure the size of a vertex kernel by \(|V(J)|\) and allow \(K\) to exceed \(k\). Since each pair need only be modified once, we may cap \(K\) at \(\binom{|V(J)|}2\).
Thus, after numbering the output vertices consecutively, a kernel on \(v\) vertices can be encoded by \(\binom v2+O(\log(v+2))\) bits. In particular, a polynomial vertex bound implies a polynomial kernel in the usual bit-size sense. All output graphs are unweighted.

Unless specified otherwise locally, we use \(h,t,s,q,L,R\) as in Section~\paperref{sec:consequences}{1.2} and the convention for \(\widetilde O\) from Section~\paperref{sec:techniques}{1.3}.
We use \(\log\) for the base-two logarithm and \(\ln\) for the natural logarithm, and \(\mathbb F_r\) denotes the finite field of order \(r\) for a prime power \(r\).
We assume \(k\ge1\), since for fixed \(H\) the case \(k=0\) can be decided in polynomial time by checking whether \(G\) is \(H\)-free. \hiddenconstants

\documentclass[main.tex]{subfiles}
\begin{document}
\ifSubfilesClassLoaded{\setcounter{section}{2}}{}
\section{Upper Bounds}\label{sec:upper}
\ifSubfilesClassLoaded{Write \(h=|V(H)|\), \(t=\omega(H)\),
\(k\ge1\) and \(L=\log_2(k+2)\). For deletion or editing,
\(\tau_H(G)\) is the minimum number of permitted pairs hitting all
induced copies of \(H\) in \(G\). A pair hits a copy if both endpoints
lie in it. A paw is a triangle with a pendant vertex, a diamond is
\(K_4\) minus an edge and a prison is \(K_5\) minus two incident edges. False twins have identical open neighborhoods. A vertex sees its neighbors and sees an edge if it is adjacent to both endpoints. For a graph or a set of pairs \(A\), write \(d_A(v)\) for the number of its edges or pairs incident with \(v\). For graphs on the same vertex set, \(G\cap J\) has edge set \(E(G)\cap E(J)\); \(G\triangle F\) has edge set \(E(G)\mathbin{\triangle}F\).
We use \(\log\) for base-two logarithms and \(\ln\) for natural logarithms. The notation \(\widetilde O\) suppresses
polylogarithmic factors in \(k\). \hiddenconstants\par}{}
We prove Theorem~\paperref{thm:intro-upper}{1} using the framework outlined in Section~\paperref{sec:techniques}{1.3}. Section~\ref{sec:extensions} establishes the general encoding lemma (Lemma~\ref{lem:matrices}), which reduces the construction of small vertex kernels to the design of compact verification procedures when \(t\ge3\) and some edge belongs to every maximum clique of \(H\).

Section~\ref{sec:upper-app} considers the case in which the optimum modification cost equals the minimum size of a set hitting all original copies of \(H\); it also gives a direct kernel for triangles.
Sections~\ref{sec:diamond-prison} and~\ref{sec:paw} develop more involved verifiers that account for copies created by the changes.
Since \(P_4\) has clique number two, the general encoding lemma does not apply. Section~\ref{sec:paths} instead exploits the recursive structure of \(P_4\)-free graphs to obtain a compact verification and a corresponding graph encoding.
Section~\ref{sec:upper-combine} puts these constructions together.

Throughout this section, unless otherwise specified, a solution consists of at most \(k\) permitted changes, where \(k\) denotes the current parameter.
We cap \(k\) at \(\binom{|V(G)|}2\) and handle bounded values of \(k\) by enumeration.
If preprocessing decides the instance, we return a fixed equivalent instance.
In the verification procedures below, we reject whenever a necessary size bound fails and explicitly check the lengths of all guessed lists.
We number the vertices of each polynomial-size representation consecutively and use sorted dictionaries to look up names, pairs and lists in \(O(L)\) word operations.

\subsection{Encoding Verification Procedures as Graphs}\label{sec:extensions}
The goal of this subsection is to turn a compact verification procedure into an instance of \(H\)-free edge modification with few vertices. To use the available edges of the output graph efficiently, we allow the verifier to express many simultaneous checks through Boolean matrices, in addition to performing ordinary computation.

Each row and each column of a Boolean matrix is associated with a Boolean variable, called its \emph{selector}. A row or column is selected if its selector is true. An entry equal to one at position \((i,j)\) forbids selecting both row \(i\) and column \(j\); an entry equal to zero imposes no restriction. The number of selected rows and columns is unrestricted. For example, with a matrix recording adjacencies, this constraint can express that two selected vertex sets are anticomplete.

We specify the computational model before stating the encoding lemma.
Here and below, a word has \(O(L)\) bits. In one step, the test may guess a word, read a stored word at a specified address, access the initially zero working memory, or execute an ordinary instruction.
For fixed \(H\) and a fixed type of modification, the ordinary computation follows a fixed program. Given \(k\), it accesses information about the input graph only through indexed reads of the stored data.
Given the values read or guessed, each transition, including the choice of instruction, has a uniformly constructible circuit of size \(L^{O(1)}\).
All gates have fan-in at most two.
The circuits computing the selectors take bits of the computation as inputs, including the guesses. The stored data, matrices and selector circuits thus account for all information specific to the input graph.
Deterministic polynomial-time preprocessing constructs these objects and fixes upper bounds on the numbers of steps and indexed reads before any guesses are made. The bounds must hold for every sequence of guesses.
The test accepts if there exists a sequence of guesses satisfying both the ordinary checks and all the matrix constraints.

\begin{lemma}[Vertex Kernels via Compact Verification]\label{lem:matrices}
Suppose that \(t\ge3\) and all maximum cliques of \(H\) share an edge.
Put \(B=k^d L\) for \(d\in\{2,5,h-1\}\), or \(B=k^2\) for \(d=2\).
Let \(b\) be the largest power of two at most \(k^{1/16}\).
Fix either deletion or editing.
Suppose polynomial-time preprocessing for the chosen type of modification gives an equivalent existential test with
\(O(B)\) stored bits and \(\widetilde O(k^{d-1/4})\) steps,
including guesses and indexed reads. The test may also use Boolean
matrices of order \(b\) and total area \(O(B)\), and
\(\widetilde O(B/b)\) additional gates computing the selectors.
Then the chosen edge modification problem admits a kernel on \(O(\sqrt B)\) vertices.
\end{lemma}

Fix an edge \(\alpha\beta\) shared by all maximum cliques of \(H\) and a third vertex \(\gamma\) of one such clique.
The common edge is crucial: deleting \(\alpha\beta\) destroys all \(t\)-cliques of \(H\), whereas deleting either \(\alpha\gamma\) or \(\beta\gamma\) destroys at least one of them.

The proof of Lemma~\ref{lem:matrices} has four steps. First, we express the computation, including the validity of its indexed reads, by clauses and matrix constraints. Second, we realize the matrices by copies of \(H\) and use a vertex cover construction to enforce the clauses. Third, since the resulting graph can have many more than \(\sqrt B\) vertices, we identify vertices while preserving the prescribed copies and controlling the triangles in the output graph. Finally, we prove correctness in both directions: an accepting computation yields a feasible set of deletions, and every solution of the constructed instance yields an accepting computation.

\subsubsection{Verifying Indexed Reads with Boolean Matrices}\label{sec:read-check}
An indexed read may use an address that depends on earlier answers. Explicitly checking each such read against the entire stored data would be too costly. We therefore encode the read checks using the same type of matrix constraints as in the original test, keeping the number of clauses small.

\begin{lemma}[Encoding Indexed Reads via Boolean Matrices]\label{lem:read-formula}
In polynomial time we can transform a test as in Lemma~\ref{lem:matrices} into an equivalent system of clauses of width at most three and Boolean matrices of order \(b\).
The clauses have \(\widetilde O(B/b)\) literal occurrences in total and the matrices have total area \(O(B)\).
Each row and column has a distinct selector variable.
\end{lemma}

\begin{proof}
We guess a computation, including the answers to its reads, and check each transition and acceptance. Pad shorter computations with idle steps up to the time bound. Since the program is fixed, each transition can be checked using \(L^{O(1)}\) gates.
For working memory, sort accesses by
address and time. At each address start with zero, update the value
at each write and check each read against the current value. We use
sorting networks with \(O(n\log^2 n)\) comparators for \(n\) records.
The cost of checking the computation except for reads of the
stored data is \(\widetilde O(k^{d-1/4})\). Split these reads into bit
requests. Fix a bound \(U=\widetilde O(k^{d-1/4})\) on their number,
increasing it to at least \(k\) if necessary.

We now address the main difficulty: checking the answers to the indexed reads without replicating the entire data for every request. We distribute encoded records among buckets so that any \(U\) requests can be served using at most one packet per bucket. To keep the total storage linear, we encode groups of records by polynomial evaluation.

We need a bipartite graph with \(N=\lceil cB\rceil\) vertices on the
left, for a sufficiently large constant \(c\), left degree
\(D=k^{o(1)}\) and at most \(Uk^{o(1)}\) vertices on the right.
Every set of \(a\le U\) left vertices must have at least \(aD/2\)
neighbors.
We use the lossless expander of Lu, Oliveira and Zimand~\cite{LOZ22} in the formulation of Bauwens and Zimand~\cite[Theorem~4.6]{BZ26} with constant error. The degree bound is
\((\log N)(\log U)^{O(\log\log U)}\) and the graph can be constructed
in polynomial time. By using two disjoint copies of the right side we
may take \(D\) even. Call the right vertices buckets.

Take a binary field of order \(2^\ell\), where
\(\ell=\lceil\log N\rceil\). We can construct the field by trying
monic polynomials and testing irreducibility by trial division.
Take records of \(w=\ell\lfloor b/(4\ell)\rfloor\) bits and group
\(D/2\) consecutive records together, padding the last group. Assign
the groups to distinct left vertices. Regard a record as a vector
over the field. For a group with records \(a_0,\ldots,a_{D/2-1}\)
evaluate the vector polynomial
\(\sum_{i=0}^{D/2-1}a_i x^i\) at \(D\) distinct field elements.
Send one evaluation along each incident edge, together with its
group number and evaluation index. Such a packet has at most \(b/2\)
bits for sufficiently large \(k\). There are \(O(B/b+D)=O(B/b)\)
packets.

Any set of at most \(U\) requested groups can obtain \(D/2\)
evaluations each, all from different buckets. Indeed, replace every
requested group by \(D/2\) copies with the same neighborhood. A set
of copies from \(a\) groups has size at most \(aD/2\) and at least
that many neighbors. Hall's theorem gives the required matching.

To read a packet by matrix tests, split each bucket into pages
of \(b\) packets. Give each page a
matrix with rows for positions and a pair of columns for each bit
of a packet. At a position forbid the wrong value of every bit,
and at an empty position forbid both values. Pad the matrix by
zero columns. The total area is
\[
 O(B+Uk^{o(1)}b^2)=O(B).
\]
An active page selects one position and one value for every bit.
An inactive page selects nothing. Prefix disjunctions check these
conditions with \(O(b)\) gates per page. Thus an active page supplies
exactly its stored packet at the selected position.

Check the addresses and sort the requests by group number. Guess
the records of each requested group, checking equality at repeated
group numbers and each answer at its specified offset. At the first
request for each group guess \(D/2\) distinct indices in
\(\{1,\ldots,D\}\) and evaluate its polynomial at those points.
By sorting, compare the multiset of resulting packets with the
packets supplied by active pages, including group numbers and
evaluation indices. Pad both lists to fixed lengths with marked
empty positions. The matching gives the supplies for correct guesses.
Conversely, \(D/2\) correct evaluations determine every coefficient.
This also verifies adaptive reads, since each transition uses the
verified values of earlier reads.

There are \(O(B/b^2)\) pages, so their checks use \(O(B/b)\) gates.
The evaluation and sorting circuits take
\(\widetilde O(UD^2b+B/b)\) gates. Indeed, each request uses
\(O(Db)\) guessed bits, each evaluation takes \(\widetilde O(Db)\)
gates, and sorting the page supplies costs \(\widetilde O(B/b)\)
gates. Since \(UD^2b^2\le k^{d-1/8+o(1)}\), the total is
\(\widetilde O(B/b)\), including the original selector circuits.
Introduce a variable for each gate and clauses of width at most
three enforcing its truth table. Use unit clauses to require that
all checks succeed.
If a bit is used by more than one selector, introduce a fresh variable for each occurrence and equate it to the bit.
There are \(O(B/b)\) selectors, so the stated bounds follow.
\end{proof}

\subsubsection{Encoding Clauses and Matrices by Induced Copies of \texorpdfstring{\(H\)}{H}}\label{sec:realize-checks}
We now encode the clause-and-matrix system of Lemma~\ref{lem:read-formula} as a graph. A Boolean matrix can be represented by the adjacencies between its row and column vertices. To turn a forbidden selection into an induced copy of \(H\), we supplement these vertices by a fixed set corresponding to \(H-\{\alpha,\beta\}\).
We call the graph representing one matrix its \emph{core}; initially, all cores are disjoint.
For each matrix make a copy of \(H-\{\alpha,\beta\}\) on a set \(W\) of central
vertices and two independent sets of \(b\) vertices each, one for
the rows and one for the columns. Call these two ordered sets the
lists. Give their vertices the neighbors of \(\alpha\) and \(\beta\),
respectively, in \(W\). Join opposite lists exactly at the ones.
For every entry equal to one, the corresponding row and column vertices together with \(W\) induce \(H\). The intended correspondence is that, for a list vertex \(P\), its links \(wP\) to \(W\) are deleted when its selector is false and protected when its selector is true. Thus an entry equal to one cannot have both selectors true in a feasible solution respecting this correspondence.

To enforce the selector assignments and the clauses simultaneously, we use a vertex cover of an auxiliary graph \(Q\).
We also assign binary addresses to the variables and clauses.
This assignment will allow us to identify vertices in Section~\ref{sec:packing-labels}.

Give each list vertex \(P\) a distinct binary string, called its \emph{row address}.
The available addresses are all strings of a fixed length, chosen so that there are \(\Theta(B/b)\) of them.
We will specify the addresses later.

\begin{lemma}[Enforcing Selectors via Minimum Vertex Covers]\label{lem:selector-cover}
For any such choice of row addresses, we can construct in polynomial time a graph \(Q\), an integer \(K\) and a vertex \(x_{wP}\) for each link \(wP\), with the following properties.
\begin{enumerate}
\item Every vertex cover of \(Q\) has size at least \(K\).
\item Every cover of size \(K\) yields an assignment satisfying the clauses.
If the selector of \(P\) is true, the cover excludes \(x_{wP}\) for every link \(wP\).
\item Every assignment satisfying the clauses gives a cover of size \(K\) containing \(x_{wP}\) exactly when the selector of \(P\) is false.
\end{enumerate}
\end{lemma}

\begin{proof}
Remove tautological clauses and repeated literals, rejecting an
empty clause. Count each link \(wP\) as one extra occurrence of
the selector of \(P\). Give each occurrence of each variable its
own copy. For a variable with at least two copies, join them by
a directed cycle of implications, forcing all copies to agree.

For each link \(wP\) introduce a fresh variable with one occurrence
reserved for the link. Connect it to the corresponding selector copy
by a chain of equalities through eight new variables. Express each
equality by two clauses. Place both endpoints, the intermediate
variables and these clauses at the address of \(P\). The chains
separate the reserved occurrences from the incidences that we
route between addresses.

Distribute the other variables and clauses evenly among the addresses.
Each address has polylogarithmically many objects and each variable
has bounded occurrence. We arrange that a variable and a clause
using it have addresses differing in at most one bit. For every
incidence outside the local chains send its value from the variable
to the clause. Give each address \(r\) input and \(r\) output positions,
where \(r\) is the smallest power of two covering the maximum load
on either side. Assign each incidence a distinct input at its variable
and a distinct output at its clause. Complete the partial matching
to a permutation with dummy positions.
Route the permutation by a Bene\v{s} network on the address and lane
bits, where the lane is the position within an address. Pair inputs
differing in the first bit and likewise pair outputs. The permutation
induces a two-regular bipartite
multigraph on the pairs. Color its cycles alternately and route the
two colors through separate networks on the remaining bits.
Recursing gives logarithmically many layers, each changing at most
one bit. At each layer introduce a fresh variable for each position
on a routed incidence. For every step put equality clauses at the
receiving end. Equate the initial value with its source and use the
final one at the clause, with the original sign. These clauses
preserve precisely the satisfying assignments on the original
variables. Each address gains \(O(r\log B)\) variables and clauses,
so its load remains polylogarithmic and every variable has bounded
occurrence.

We now encode the clauses by a vertex cover in an auxiliary
graph \(Q\). A variable with \(a\) occurrences, including
reserved ones, gives a cycle of length \(2a\) alternating between true
and false, with one consecutive pair per occurrence. Use a single edge
for \(a=1\) and discard unused variables. A clause of length one or two
gives a clique on its literals. For a clause of length three use three
consecutive vertices of a five-cycle for the literals. Join each
literal vertex to the value falsifying it at the corresponding
occurrence. For each link \(wP\) add an edge \(x_{wP}y_{wP}\) and
join \(y_{wP}\) to the true vertex at the reserved occurrence.
The edges between the individual graphs form a matching.

An independent set takes at most \(a\) vertices from a variable, one
from a short clause, two from a five-cycle and one from each added
edge. Let \(K\) be \(|V(Q)|\) minus the sum of these bounds. A vertex
cover has size at least \(K\). At equality its complement takes a
whole value class for each variable. It uses at least one true literal
per clause, since the two unlabeled vertices of a five-cycle are
adjacent. Conversely, one true literal suffices since each labeled
vertex has a nonadjacent unlabeled vertex. For a true selector,
\(y_{wP}\) is unavailable to the independent set, forcing \(x_{wP}\)
into it. For a false selector we may take \(y_{wP}\). Thus a satisfying
assignment of the clauses gives a cover of size \(K\) containing
\(x_{wP}\) exactly for the false selectors.
\end{proof}

The vertex cover of \(Q\) enforces the desired logical choices. We next translate the cover constraint into edge modification constraints by realizing edges of \(Q\) as induced copies of \(H\).
Represent each vertex of \(Q\) by an edge, called its \emph{signal}.
Within each variable or clause use a common center and a distinct outer
endpoint for every signal. For a matching edge between a variable
and a clause identify the two outer endpoints. For \(x_{wP},y_{wP}\)
use \(wP,wF_{wP}\), respectively, with a fresh vertex \(F_{wP}\).
Use \(F_{wP}\) as the outer endpoint of the reserved true signal,
whose center is denoted by \(A_{wP}\).

The signals of adjacent vertices of \(Q\) form a two-edge path.
Join its ends by an edge, called its chord. Complete the triangle
to an induced copy of \(H\), identifying the chord with \(\alpha\beta\)
and the middle vertex with \(\gamma\). The other vertices of this copy
are private. We call the copy designated. For a link \(wP\), the two edges of \(Q\) in Figure~\ref{fig:signals}(a) yield the signal paths \(P,w,F_{wP}\) and \(w,F_{wP},A_{wP}\), whose chords appear in Figure~\ref{fig:signals}(b).

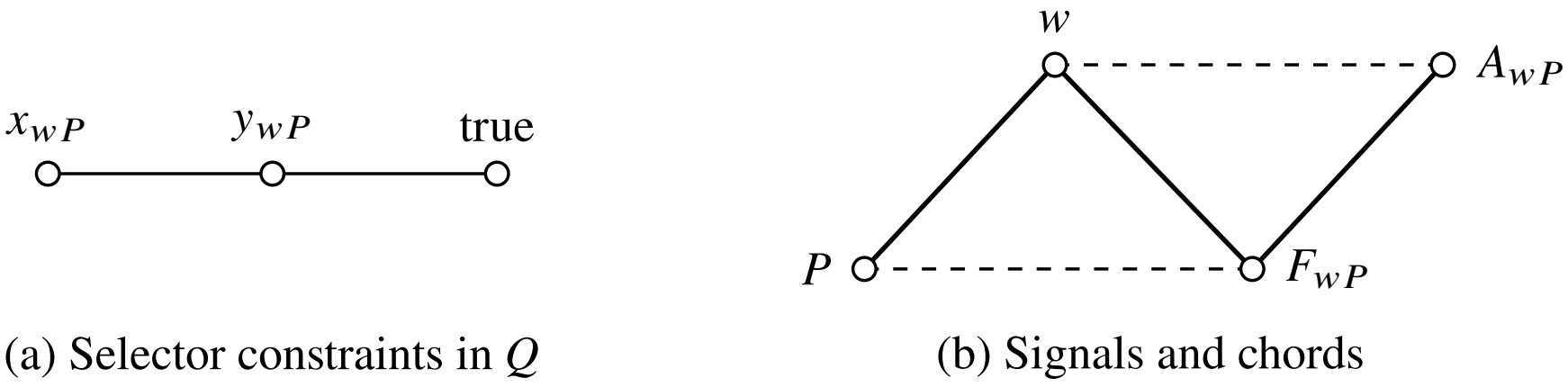
\begin{figure}[ht]
\centering
\begin{tikzpicture}[font=\small,vertex/.style={circle,draw,fill=white,inner sep=1.7pt},
  every path/.style={line width=.65pt}]
 \coordinate (x) at (0,0);
 \coordinate (y) at (1.65,0);
 \coordinate (a) at (3.3,0);
 \draw (x)--(y)--(a);
 \node[vertex,label=above:\(x_{wP}\)] at (x) {};
 \node[vertex,label=above:\(y_{wP}\)] at (y) {};
 \node[vertex,label=above:\(\mathrm{true}\)] at (a) {};
 \node at (1.65,-1.35) {(a) Selector constraints in \(Q\)};
 \begin{scope}[shift={(6,0)}]
  \coordinate (p) at (0,-.7);
  \coordinate (w) at (1.4,.8);
  \coordinate (f) at (2.85,-.7);
  \coordinate (a') at (4.25,.8);
  \draw[line width=1pt] (p)--(w)--(f)--(a');
  \draw[dashed] (p)--(f) (w)--(a');
  \node[vertex,label=left:\(P\)] at (p) {};
  \node[vertex,label=above:\(w\)] at (w) {};
  \node[vertex,label=right:\(F_{wP}\)] at (f) {};
  \node[vertex,label=right:\(A_{wP}\)] at (a') {};
  \node at (2.1,-1.35) {(b) Signals and chords};
 \end{scope}
\end{tikzpicture}
\caption{Encoding the selector constraints associated with a link \(wP\).
(a) The two edges of the auxiliary graph \(Q\) incident with \(y_{wP}\). (b) The corresponding signal edges \(Pw,wF_{wP},F_{wP}A_{wP}\) (solid) and chords \(PF_{wP},wA_{wP}\) (dashed). Each chord represents \(\alpha\beta\) in a separate designated induced copy of \(H\); the private vertices of these copies are omitted.}
\label{fig:signals}
\end{figure}

The following lemma describes the triangles before we identify vertices.
It will allow us to charge each change in a designated copy to a vertex of \(Q\).

\begin{lemma}[Intersections and Triangles in the Graph Encoding]\label{lem:signal-triangles}
Chords are distinct from one another and from all signals, and no chord lies in a core.
Any pair of vertices belonging to two distinct designated copies is a signal.
Every triangle lies in a core or a designated copy.
\end{lemma}

\begin{proof}
Omit core and private vertices for the moment. Before chords
are added the signal graph is a subdivision of the bipartite
variable--clause incidence graph, with each edge subdivided once
and with additional leaves. Each clause uses distinct variables,
so the girth is at least eight. In particular the path giving a
chord is unique. Expand the chords of a triangle into their paths.
The resulting connected graph has at most six edges and is a tree.
Its three specified vertices have mutual distances at most two.
They form a two-edge path or are three neighbors of one vertex.
In the first case the edge joining the ends must be the chord
of that path, so this is a designated triangle.
In the second case the common vertex would be an outer endpoint
of degree at least three, or the three signals would form a triangle
in one of the variable or clause graphs of \(Q\). Both are impossible.

Restoring the cores adds the links \(wP\), the signals \(wF_{wP}\)
and the chords \(PF_{wP}\) and \(wA_{wP}\). These chords are
distinct since each link has its own \(F_{wP}\) and \(A_{wP}\).
The external neighbors of \(P\) are mutually nonadjacent vertices
\(F_{wP}\), each with just \(w\) as another core neighbor.
The external neighbors of \(w\) are the \(F_{wP},A_{wP}\), with only
the matching edges between corresponding pairs. They have no second
central neighbor. This gives exactly the two specified triangles
at each link.
All other edges of a designated copy have a private endpoint.
Thus only signals can be shared by designated copies, and a triangle using a private vertex lies in its designated copy.
\end{proof}

\subsubsection{Vertex Identification and Triangle Lifting}\label{sec:packing-labels}
The construction so far uses separate vertices for different cores and clause gadgets. To obtain the desired vertex bound, we now label the vertices and identify those with the same label. Two distinct labels are adjacent if some pair of their representatives is adjacent. We \emph{track} all edges, all pairs in each designated
copy and all pairs in each core except those within a single list.
Tracking nonedges will ensure that the prescribed copies remain
induced. We require distinct tracked pairs to have distinct images.
We also require every triangle in the image to \emph{lift}, that is,
to have three pairwise adjacent representatives.

The following lemma establishes the vertex bound. The conditions on tracked pairs ensure that the matrix entries and the designated induced copies are preserved. The triangle-lifting condition lets us use Lemma~\ref{lem:signal-triangles} to control triangles, and hence maximum cliques, after identification.

\begin{lemma}[Vertex Identification and Triangle Lifting]\label{lem:labels}
In polynomial time we can choose the row addresses and label the vertices of the construction so that identifying vertices with the same label leaves \(O(\sqrt B)\) vertices.
No tracked pair collapses, distinct tracked pairs have distinct images, and every triangle in the resulting graph lifts.
\end{lemma}

\begin{proof}
We first choose the addresses and then describe the information retained by each label.

\para{Addresses}
Take powers of two \(p=\Theta(\sqrt b)\) and \(m=\Theta(\sqrt B/b)\)
with \(p^2\ge4b\) and \(m^2\) at least four times the number of
matrices. For large \(k\), \(m\ge p\). Give a matrix an address
\((x,y)\), where \(x=(X,x')\), \(y=(Y,y')\), the high coordinates
\(X,Y\) have range \(m/p\), and the low coordinates \(x',y'\) have
range \(p\). Give each selector on each side of a matrix an index
\((u,v)\) with both coordinates of range \(p\), injectively on that
side. All ranges start at zero. We restrict these choices shortly.
The row address of a selector is its side and the three blocks
\[
             (X,Y),\qquad (x',u),\qquad (y',v).
\]
There are \(2m^2p^2=\Theta(B/b)\) available addresses.

Call a vertex outside all cores a \emph{sparse vertex}. A center is placed
at its variable or clause address. A shared outer endpoint takes
the variable address, and an unshared one takes its center's
address. The vertices \(F_{wP}\) take the address of \(P\).
Place private vertices at the address of the middle vertex of their
path, using the address of \(P\) for the two special paths.
Give the sparse vertices at each address distinct local numbers.
We use two consequences of the routing in the proof of Lemma~\ref{lem:selector-cover}.
First, each address has polylogarithmically many sparse vertices.
The graph of tracked pairs on sparse vertices has bounded degree, and adjacent addresses differ in \(O(1)\) bits.
Indeed, an occurrence changes at most one bit, and a designated copy involves only a path of length two and a constant number of private vertices.

Second, a sparse vertex with a tracked core neighbor has the address of a selector \(P\).
Its tracked core neighbors belong to \(\{w,P\}\) for one link \(wP\), and all its tracked sparse neighbors have the same address as \(P\).
Only \(F_{wP},A_{wP}\) and private vertices on the two special paths can have a tracked core neighbor.
For the private vertices the assertion follows from the two paths.
For \(F_{wP},A_{wP}\), any other designated copy meeting either vertex uses only signals within two steps of the reserved occurrence, still in the local chain.

\para{Projections}
The two labels on a tracked pair must determine the original
addresses. To lift a triangle we also need the addresses recovered
from its three pairs to agree at their common corners.
Write the two endpoints of each block as binary strings of the
same fixed length. Split each into consecutive chunks of
\(\ell=\lfloor(\log\log B)/6\rfloor\) bits, shortening the last
chunk when necessary. View it as an integer vector. Let
\(a=\lceil\log B/\ell\rceil\), an upper bound on the number of
coordinates. At index \(i\ge2\) use the projection
\[
 h_i(s,t')=\bigl(s+i(t'-s),\,\|t'-s\|^2,\,\chi(t'-s)\bigr).
\]
We call the chunks digits and use ordinary integer arithmetic.
The color \(\chi\) distinguishes
distinct differences at squared distance at most \(a\). A greedy
coloring needs at most \(6^a\) colors, since for dimension at most
\(a\) the number of integer vectors of squared norm at most \(a\) is
at most \(2^a(\sum_{j\in\mathbb Z}2^{-j^2})^a\le6^a\).
At indices zero and one use just the first and second endpoints.
Two projections with distinct indices determine the block.

Call an endpoint pair \emph{admissible} if its squared distance differs from the
mean for a uniform pair in its range by at most \(a\). Each coordinate
contributes variance at most \(2^{4\ell}\), and the coordinates
are independent. Thus the fraction of inadmissible pairs is at most
\(2^{4\ell}/a=o(1)\). All but \(o(1)\) of the low endpoints have
at least \(p/2\) admissible partners. Choose distinct addresses
with admissible high block and both low endpoints of this kind.
There are \((1-o(1))m^2\) choices, and each allows at least
\(p^2/4\ge b\) selector indices with both low blocks admissible.
All these choices and colorings can be made by enumeration in
polynomial time, since the ranges have polynomial size. The
auxiliary addresses used for routing need not be admissible.

We use two facts to lift triangles. Suppose the corners have indices
\(i<j<l\). Each side comes from a block, and the two blocks incident
with each corner agree in the projection at that corner. Write
\(D_{ij},D_{jl},D_{il}\) for the differences of the three blocks.
Subtracting the projected vectors along each side gives
\[
 (l-i)D_{il}=(j-i)D_{ij}+(l-j)D_{jl}.
\]
If at least two corners record the squared norm, then the three
norms agree. The displayed identity expresses \(D_{il}\) as a
strict convex combination of the other two differences. Strict
convexity of the squared norm forces the three differences to
coincide. The projected vectors then give the same first endpoint,
so all three blocks are identical.

For the case of just one recorded norm, suppose two admissible
pairs \((s_1,t_1),(s_2,t_2)\) have the same projection of index
\(i\ge2\). Put \(D_j=t_j-s_j\), with common squared norm \(q_0\).
Expanding the square gives
\[
 \|t_2-s_1\|^2=q_0+i(i-1)\|D_1-D_2\|^2 .
\]
If the cross pair \((s_1,t_2)\) is admissible then its squared
distance differs from \(q_0\) by at most \(2a\). Since \(i(i-1)\ge2\),
we obtain \(\|D_1-D_2\|^2\le a\). Equality of the colors forces
\(D_1=D_2\), so the two original pairs and the cross pair coincide.

\para{Labels}
Use distinct types for the two lists, each central role in \(W\)
and the sparse vertices. Left and right list vertices keep
\((X,x',u,v)\) and \((Y,y',u,v)\), respectively. Each central role
has its own constant index \(i\ge2\) and keeps
\((h_i(X,Y),x',y')\).

Properly color the sparse vertices on their tracked pairs with
constantly many further indices, all larger than the central indices.
A sparse vertex \(z\) of index \(i\) keeps this index, its side, its
local number and the three projections \(h_i\). It also records the
types of its tracked core neighbors, at most one central role and
one list type. Let \(I(z)\) contain the
digit positions, with block names, in which either endpoint changes
between \(z\) and some tracked sparse neighbor. Store \(I(z)\), and
store both digits with their positions throughout
\[
 I(z)\ \cup\!
 \bigcup_{z'\text{ a tracked sparse neighbor of }z} I(z').
\]
This is a bounded number of positions.

\para{Number of labels}
The lists use at most \(2mp^2=O(\sqrt B)\) labels. On a block of
endpoint range \(n\) a projection has at most \(nB^{o(1)}\) labels.
Indeed each digit range grows by a constant factor, the norm has
polylogarithmic range and \(6^a=B^{o(1)}\). The additional digit
records, local numbers and types also cost a factor \(B^{o(1)}\).
The central and sparse labels therefore number at most
\[
 (m/p)p^2 B^{o(1)}=O(\sqrt{B/b})B^{o(1)}=o(\sqrt B).
\]

\para{Tracked pairs}
The types and proper coloring exclude loops on tracked pairs.
Within one list of a core, distinct indices give distinct labels.
Each list type remains independent. For a tracked pair in a core,
two central labels determine the matrix address, as do opposite
list labels. A central label and a list label recover the high
block from two projections and the low coordinates directly.
Each list label also specifies its own selector index.

For a sparse pair use both labels to read the digits at the
union of the two \(I\) sets. At every other position both endpoints
of the block agree across the pair and distinct projections recover
them. The side and local numbers now identify both vertices. For a
sparse vertex and a central vertex recover the high block by two
projections and each low block by its first endpoint and one
projection. For a sparse vertex and a list vertex the list supplies
one high endpoint and at least one endpoint of each low block.
In both cases the recovered selector address determines the core,
and the local number identifies the sparse vertex. Thus all tracked
pairs have unique images. Since we tracked every edge, a tracked
nonedge stays absent. Every designated copy and every core therefore
remains induced.

\para{Lifting triangles}
Consider the unique preimages of the three edges of a triangle.
We show that the two representatives at each corner coincide.
First suppose all corners are sparse. If a digit changes along a
side, its position lies in both endpoint sets \(I\). The label
at the third corner also contains its digits there, because it
stores the digits at all positions in its neighbors' sets \(I\).
Hence the two representatives at each corner agree on every
position changed on any side. Remove these positions, subtracting
their contributions from the squared norms at each corner.
On the remaining coordinates each side has a single block common
to its endpoints. The three-projection identity gives agreement
of all three blocks. The side and local number in each label now
identify a single representative.

With two sparse corners and one core corner, both sparse labels
record a tracked core neighbor. This holds for every representative
of each label, in particular on the edge joining the sparse corners.
By locality the two addresses on that edge agree. The high block
therefore follows from the three-projection identity. On a low block
the core corner supplies one endpoint or both. With one endpoint
use the same identity, regarding the endpoint as projection zero
or one. With both endpoints the specified block gives the projections
at the two sparse corners, so it is also the unique block on their
joining edge.

With one sparse corner the other two must be a central vertex and
a list vertex, since the recorded types are independent. By symmetry
take the left list. The high block again has two recorded norms.
On \((x',u)\) the list fixes both endpoints, and the central vertex
fixes the same \(x'\). Together with the sparse projection this
forces the same \(u\) on the sparse--central edge. On \((y',v)\)
the central vertex supplies \(y'\) and the list supplies \(v\).
Their edge certifies that this cross pair is admissible. Both
incidences of the sparse corner come from actual selector addresses,
so their low blocks are also admissible. The one-norm argument
forces both to equal \((y',v)\). This gives a common representative
at all three corners.

Finally a triangle of core vertices contains a central vertex.
With at least two central vertices the high block follows from
the three-projection identity. With two list vertices their edge
certifies the admissible high cross pair, and the one-norm argument
applies. Each central label supplies both low coordinates. Any
two central corners agree on them by their common edge. When
there are two list corners, their edge recovers these same low
coordinates, one from each list label. Thus the three edges
come from one core, with each list index fixed by its label.
\end{proof}

\subsubsection{Correctness of the Graph Encoding}
We now establish the equivalence between the original test and the constructed edge modification instance. The lower bound on vertex cover size forces a feasible modification set to respect all the matrix constraints. Conversely, we must show that the prescribed deletions remove every induced copy of \(H\), including any copy that could arise after identifying vertices.

\begin{proof}[Proof of Lemma~\ref{lem:matrices}]
Apply Lemma~\ref{lem:read-formula} and construct the cores for its matrices.
Use the addresses of Lemma~\ref{lem:labels} in the construction of Lemma~\ref{lem:selector-cover}.
Take the graph after identification and the output parameter \(K\) of Lemma~\ref{lem:selector-cover}.

Suppose at most \(K\) changes eliminate all induced copies of \(H\).
Each designated copy was induced and must
contain a changed pair. Charge a changed signal to its vertex of
\(Q\). Charge a changed chord or a changed pair involving a private
vertex in a designated copy to either endpoint of the corresponding
edge of \(Q\). Ignore other changes. By Lemma~\ref{lem:labels} each
changed pair in a designated copy has a unique tracked preimage.
By Lemma~\ref{lem:signal-triangles} only signals can be shared by designated
copies. We charge each such signal once, since its vertex of \(Q\)
covers all the corresponding edges. Thus the charged
vertices form a cover of \(Q\). Its size is at most the number of
changes, hence at most \(K\). By Lemma~\ref{lem:selector-cover}, equality holds.
Thus every change is charged and the cover yields a satisfying assignment of the clauses.

In particular no change affects two central vertices or two list
vertices, and no pair is added within a core. A true selector
protects every link \(wP\), since the corresponding \(x_{wP}\)
lies outside the cover. If a one had both selectors true, its two
vertices together with \(W\) would still induce \(H\). This proves
that the assignment satisfies all matrices.

Conversely, given an assignment satisfying the clauses and matrices, take the cover of size \(K\) from Lemma~\ref{lem:selector-cover}.
Delete its signals. All designated triangles lose a side, and the
links to \(W\) that survive are exactly those of true selectors.
Every remaining \(t\)-clique lifts. Indeed each of its triangles
lifts, and triangles sharing an edge must use the same preimage
of that edge. Fixing a vertex and considering all pairs of its
neighbors gives a common lift of the entire clique.

Work in the graph before identification with the same signals
deleted. No core contains a \(t\)-clique. Within a core a false
selector has neighbors only in the opposite list, an independent set.
The true selectors and \(W\) form a subgraph of \(H-\alpha\beta\)
with \(\alpha,\beta\) replaced by independent copies. Such copies
cannot increase the clique number. By Lemma~\ref{lem:signal-triangles},
every surviving triangle without a private vertex lies in a core.
As the cores are disjoint, any \(t\)-clique avoiding private vertices
would lie in one core. Thus each surviving \(t\)-clique contains
a private vertex and lies in its designated copy.

Within that copy the clique contains the chord, since every maximum
clique of \(H\) contains \(\alpha\beta\). It cannot use either signal,
as the chord and a signal would force the entire designated triangle.
Hence two surviving \(t\)-cliques sharing an edge lie in the same
designated copy. This remains true after identification by uniqueness
of edge preimages. Each designated copy lost at least one \(t\)-clique
through \(\alpha,\beta,\gamma\). No edge can therefore belong to as
many \(t\)-cliques as \(\alpha\beta\) does in \(H\), ruling out an
induced \(H\). These deletions work also for editing.
The construction and the prescribed identifications take polynomial
time, and the vertex bound follows from Lemma~\ref{lem:labels}.
\end{proof}

\subsection{Compact Verification of Original Forbidden Copies}\label{sec:upper-app}
We next develop a compact way to verify the constraints arising from induced copies of \(H\) in the input graph. Each group of copies is specified by a common vertex set \(C_i\) and a list \(X_i\) of possible remaining vertices. After guessing the changes, we activate a group if no changed pair lies entirely inside its common set. An entry \(x\in X_i\) of an active group survives if none of the pairs between \(x\) and \(C_i\) is changed.

The task is to verify a proposed list of all surviving entries, without scanning the entire collection of lists. This procedure has two uses: for problems where hitting all original copies suffices, we require the list of surviving entries to be empty; for diamond deletion, we use it to count surviving triangles.

\begin{lemma}[Compact Verification of Surviving Entries]\label{lem:lists}
Let \(d\in\{2,h-1\}\) with \(d\ge2\). Suppose preprocessing produces
\(O(k^{d-1})\) nonempty sets \(C_i\) of bounded size, each with
a list \(X_i\) of distinct vertices outside \(C_i\), with
\(\sum_i|X_i|=O(k^d)\). Each pair belongs to \(O(k^{d-2})\)
sets \(C_i\), counted with multiplicity. Given the active indices
and a set \(F\) of \(O(k)\) pairs, one can check a proposed list of
all
\[
 (i,x)\quad\text{such that}\quad
 i\text{ is active},\quad x\in X_i,\quad
 vx\notin F\text{ for every }v\in C_i
\]
within the bounds of Lemma~\ref{lem:matrices} for \(B=k^dL\), provided
the proposed list has length \(\widetilde O(k^{d-1/2})\).
\end{lemma}

\begin{proof}
We first reduce the task to reporting entries equal to one whose row and column are both selected. The resulting matrix may be too large to store explicitly. We therefore extract rectangular submatrices of bounded total area and show that the remaining entries can be checked directly. The matrix constraints will certify that no surviving entry is missed.

Write \(D(v)\) for the number of sets \(C_i\) containing \(v\).
Choose \(s_i\in C_i\) maximizing \(D(s_i)\), breaking ties consistently.
Since \(\sum_v D(v)=O(k^{d-1})\), for \(D(v)>0\) there are
\(O(k^{d-1}/D(v))\) choices of \(u\ne v\) with \(D(u)\ge D(v)\).
Each pair \(uv\) occurs in \(O(k^{d-2})\) common sets. Thus the
number of indices with \(v\in C_i\) and \(s_i\ne v\) is at most
\[
 \min\{D(v),O(k^{2d-3}/D(v))\}=O(k^{d-3/2}).
\]

Form a zero-one matrix with row \(i\) and a one in column \((s_i,x)\)
for each \(x\in X_i\). Select the active rows. Call a column
\emph{short} if it contains at most \(\lceil k^{d-3/2}\rceil\) ones.
Select \((s,x)\) if it is short or \(sx\notin F\). At most
\(O(k^{3/2})\) columns need a test by the bound on the total number
of ones. Sort their names with both orientations of the pairs in
\(F\). At most \(2|F|\) columns are deselected.

Call a one selected when both its row and its column are selected.
Every requested entry is selected. A pair \(vx\in F\) with
\(v\in C_i\) and \(x\in X_i\) can leave an extra selected entry
in two ways. If \(v=s_i\), the column \((v,x)\) must be short.
Otherwise the displayed bound applies, and \(x\) occurs at most
once in each such list. Counting both orientations, each pair
leaves \(O(k^{d-3/2})\) extra entries. If the proposed list is
correct, the number of selected ones is therefore at most its
length plus \(O(k^{d-1/2})\). Fix a corresponding upper bound
\(z=\widetilde O(k^{d-1/2})\) and reject if it is exceeded.

We extract the rectangles in preprocessing. Fix \(m=\Theta(k)\),
\(m\ge k\), bounding the number of columns that can be deselected
for any \(F\).
Initially set aside rows of length greater than \(2m\) as
individual lists. Here length counts current ones. At decreasing
powers of two \(p\), starting with the largest at most \(2m\) and
ending with the smallest at least \(\sqrt k\), consider rows of
length in \([p,2p)\). Denote their current column sets by \(N_i\).
If for some such row \(j\) there are at least \(b\) such rows \(i\)
with
\(\lvert N_i\cap N_j\rvert\ge p^2/(8m)\), store the rectangle
on all those rows and columns \(N_j\), and erase its ones from the
matrix. Here \(b\) is as in Lemma~\ref{lem:matrices}. Repeat until
no such \(j\) exists. Each participating row contributes fewer than
\(2p\) cells to the rectangle and loses at least \(p^2/(8m)\)
ones. It loses fewer than \(2p\) ones in total at this scale, so
its contribution is \(O(m)\) per scale. Over \(O(k^{d-1})\) rows
and \(O(L)\) scales the area is \(O(k^dL)\).

Set aside the remaining rows of the current scale as individual
lists. Of these, suppose \(a\) active rows have at least \(p/2\)
deselected entries each. Let \(n_j\) count these rows at deselected
column \(j\). Count ordered pairs of rows at each such column.
By Cauchy--Schwarz and the stopping condition,
\[
 \frac{a^2p^2}{4m}\le\sum_j n_j^2
 \le 2pab+\frac{a^2p^2}{8m}.
\]
Indeed, \(\sum_j n_j\ge ap/2\) and at most \(m\) columns contribute.
For the upper bound each row has fewer than \(b\) intersections
of size at least \(p^2/(8m)\), counting itself. Each such intersection
has size below \(2p\). Hence \(ap\le16mb\), so these \(a\) rows
have at most \(32mb\) entries at this scale. The other active rows
report at least half their entries, as do the initial long rows.
The last residual rows have length below \(2\sqrt k\).
Consequently we can scan every active individual list in
\(\widetilde O(z+mb+k^{d-1/2})=\widetilde O(k^{d-1/2})\)
steps whenever the number of selected ones is at most \(z\).
Check the lengths before scanning and reject on overflow.
Store the individual lists with their row indices and column names.
Their \(O(k^d)\) entries use \(O(k^dL)\) bits.

It remains to report the selected entries in the rectangular submatrices. To use the matrix constraints of Lemma~\ref{lem:matrices}, pad each rectangle with zeros and partition it into \(b\times b\) matrices.
Both dimensions were at least \(b\), so padding multiplies the area
by at most four. Keep an indexed copy of the bits as well. Over all
squares there are \(O(B/b)\) row and column positions. Store their
names and, for columns, whether they are short. These records use
\(O((B/b)L)=O(B)\) bits.

Guess a sorted list of at most \(z\) distinct square indices and
check their range. Scan these squares in full by indexed reads,
reporting exactly their selected ones. The stored names determine
the selection bits by lookups in the active rows and \(F\).
For the matrix tests, deactivate all row selectors in exactly the guessed squares. The remaining matrix constraints then certify that no entry equal to one is selected outside the scanned squares. Conversely, whenever there are at most \(z\) selected entries equal to one, it suffices to guess the squares that contain them.

Sort the names with the activation and column bits and the square
indices with the guessed list to supply the selectors. This uses
\(\widetilde O(B/b)\) gates. The scans and filtering take
\(\widetilde O(k^{d-1/2}+zb^2)=\widetilde O(k^{d-3/8})\) steps.
Each original one occurs in exactly one rectangle or individual
list. Check the bound \(z\), discard reports \((i,x)\) with
\(vx\in F\) for some \(v\in C_i\), and compare the sorted result
with the proposed list. This checks both membership and completeness.
\end{proof}

We next show how to construct a collection of representative induced copies of \(H\) with the required list structure. A collection of \(k+1\) copies that are pairwise disjoint outside their common set forces a hit inside that set. In the remaining cases, we retain lists of possible extensions and apply Lemma~\ref{lem:lists}. The representative copies will also be used in the verifiers for diamond editing and prison deletion.

\begin{lemma}[Representative Copies for Hitting Original Obstructions]\label{lem:representatives}
For \(h\ge4\), in polynomial time we can either conclude that \(\tau_H(G)>k\) or retain \(O(k^{h-1})\) induced copies of \(H\) in \(G\) with the following property.
A set of at most \(k\) permitted pairs hits all original copies if and only if it hits all retained copies.

The required hits can also be specified by \(O(k^{h-2})\) common sets \(C\), each of size at most \(h-1\).
For each \(C\) we either require a hit inside \(C\), or give a list of at most \(k\) vertices \(x\) and require a hit inside each \(C\cup\{x\}\).
Each pair occurs in \(O(k^{h-3})\) common sets with lists, counted with multiplicity.
\end{lemma}

\begin{proof}
Enumerate the induced copies of \(H\) and reject if any copy admits no permitted pair. Greedily construct a maximal family in which no two copies share a permitted pair. If this family has more than \(k\) members, no set of at most \(k\) permitted pairs can hit all original copies.
Assign each original copy to one permitted pair it shares with the
family. Start each of these \(O(k)\) groups with the endpoints of
the pair as its common set \(C\).

Within a group greedily pack copies disjoint outside \(C\). At
\(k+1\) members require a hit inside \(C\) and stop the recursion.
Every pair outside \(\binom C2\) hits at most one packed copy,
whereas any permitted pair in \(\binom C2\) hits every copy in the group.
Otherwise the maximal packing has size at most \(k\). If
\(|C|=h-1\), the distinct last vertices form a list of length at
most \(k\), which we retain. If \(|C|<h-1\), the \(O(k)\) packed
vertices outside \(C\) hit every member outside \(C\). Assign
each member to one such vertex, add it to \(C\) in its subgroup
and recurse.

The recursion has \(O(k^{h-2})\) nodes.
Keep the \(k+1\) witnesses at each forced hit and the copies at all other leaves.
This gives \(O(k^{h-1})\) retained copies and the stated description of the required hits.
To bound the multiplicity of a fixed pair, consider the roots of the recursion.
Its own root, if present, contributes at most \(O(k^{h-3})\) lists.
At each other root one endpoint must be introduced at some
level, fixing one of the \(h-3\) branching choices. This leaves
\(O(k^{h-4})\) lists per such root, and there are \(O(k)\) roots.
\end{proof}

Combining the list verifier with the representative-copy construction gives a kernel whenever the optimum modification cost equals \(\tau_H(G)\) for every input graph. Under this hypothesis, the existence of a hitting set of size at most \(k\) is equivalent to the existence of a feasible modification set of size at most \(k\). Thus the verifier only needs to check that every original copy is hit; it need not verify that the guessed hitting set itself is a feasible modification set.

\begin{lemma}[Vertex Kernels from Hitting Original Copies]\label{lem:hitting-kernel}
Let \(h\ge4\) and \(t\ge3\), and suppose all maximum cliques of \(H\) share an edge.
Fix deletion or editing.
If the optimum equals \(\tau_H(G)\) for every \(G\), then the problem admits a kernel on \(O(k^{(h-1)/2}\sqrt L)\) vertices.
\end{lemma}

\begin{proof}
Apply Lemma~\ref{lem:representatives}.
Relabel the retained vertices and store the permitted pairs within
each forced set and each retained copy in a sorted dictionary.
Together with the sets and lists this uses \(O(k^{h-1}L)\) bits.
Guess at most \(k\) dictionary pairs. Discarding other pairs from
a hitting set preserves every required hit. Check the forced sets
and activate just the lists without an internal hit, in
\(\widetilde O(k^{h-2})\) steps. Apply Lemma~\ref{lem:lists} with
\(d=h-1\) and the empty proposed list. This decides
\(\tau_H(G)\le k\), which suffices by hypothesis. The bound now
follows from Lemma~\ref{lem:matrices} with \(B=k^{h-1}L\).
\end{proof}

For triangles, the list construction for \(h\ge4\) is unnecessary. A direct matching argument of Br\"ugmann, Komusiewicz and Moser~\cite{BKM09} gives a linear vertex bound.

\begin{lemma}[\(6k\)-Vertex Kernels for Triangle-Free Edge Deletion and Editing]\label{lem:triangle-kernel}
Triangle-free edge deletion and editing admit kernels on at most \(6k\) vertices.
\end{lemma}

\begin{proof}
Take a maximal packing of edge-disjoint triangles and reject if its size exceeds \(k\). The union \(P\) of its edges and the union \(S\) of its vertices each have size at most \(3k\). Every triangle through a vertex outside
\(S\) has its opposite edge in \(P\). In the bipartite graph with
parts \(V(G)\setminus S\) and \(P\), join a vertex to each edge
with which it forms a triangle. Take a maximum matching and from
unmatched outside vertices follow alternating paths, starting with
unmatched edges. Let \(Y\) and \(W\) be the reached vertices and
packed edges, respectively.

All neighbors of \(Y\) lie in \(W\), and every member of \(W\) is
matched into \(Y\), since an unmatched one would give an augmenting
path. For each edge of \(W\) that survives a solution, the solution
must delete an edge from its matched vertex into \(S\). These
deletions are distinct. After removing \(Y\) we can therefore
replace them by deletions of the corresponding edges in \(W\).
Delete \(W\), remove \(Y\) and subtract \(|W|\) from \(k\), rejecting
if the result is negative. Conversely, restoring \(Y\) creates no
triangle since all its possible opposite edges lie in \(W\).
Every remaining outside vertex is matched. At most
\(|S|+|P|\le6k\) vertices remain.
Every original triangle must lose an edge, and deleting edges cannot create a triangle.
Thus we can discard all insertions from an editing solution and use the same reduction for editing.
\end{proof}

\subsection{Verifying Newly Created Diamonds and Prisons}\label{sec:diamond-prison}
Hitting every original copy of \(H\) is necessary, but not sufficient, for obtaining a diamond-free or prison-free graph: the changes may create new forbidden copies. We develop verifiers that account for these new copies without examining the entire modified graph explicitly.

For diamond deletion (Section~\ref{sec:diamond-deletion}), we exploit the fact that deletions cannot create triangles. We construct an edge partition and verify that, after the deletions and a small number of changes to the partition, all triangles are covered by its clique classes. For diamond editing (Section~\ref{sec:diamond-editing}), insertions can create triangles, so we instead identify the pairs and common neighborhoods that need to be inspected. For prison deletion (Section~\ref{sec:prison-deletion}), we use the structure of prison-free subgraphs to identify and test the dense vertex sets in which new prisons may arise.

In the edge partitions and incidence counts below, only maximal cliques of order at least two are considered. The following characterization is central to both diamond verifiers.

\begin{lemma}[Clique Structure of Diamond-Free Graphs]\label{lem:diamond-cliques}
A graph is diamond-free if and only if its edges admit a partition into cliques such that every triangle lies in one of the cliques.
In a diamond-free graph every edge belongs to a unique maximal clique, and a vertex outside a maximal clique sees at most one of its members.
\end{lemma}

\begin{proof}
Suppose the graph is diamond-free. The common neighbors of an edge form a clique, since two nonadjacent common neighbors together with the endpoints of the edge would induce a diamond.
Thus the endpoints and their common neighbors form the unique maximal clique containing that edge.
These maximal cliques partition the edges and contain every triangle.
A vertex seeing two members of a maximal clique belongs to the unique maximal clique of their edge.
Conversely, in any such partition two triangles sharing an edge must belong to the same clique.
Their tips are therefore adjacent, which excludes an induced diamond.
\end{proof}

\subsubsection{Diamond Deletion via Clique Partitions and Triangle Counting}\label{sec:diamond-deletion}
The verifier for diamond deletion has three stages. We first reduce the graph and bound the number of triangles that a solution can destroy. Next, we construct a compactly representable partition of the input edges that can be transformed into the clique partition of a diamond-free answer using a small number of changes. Finally, we check the resulting clique partition and compare two independently computed triangle counts.

A vertex is \emph{simplicial} if its neighborhood is a clique.

\begin{lemma}[Cubic Order Reduction and Structural Bounds for Diamond Deletion]\label{lem:diamond-order}
In polynomial time we can decide a diamond deletion instance or reduce it to an equivalent instance on \(O(k^3)\) vertices without increasing the parameter.
Write \((G,k)\) for the reduced instance.
There are \(O(k^2)\) nonsimplicial vertices and \(O(k^2)\) classes of simplicial vertices with identical closed neighborhoods.
Every solution \(F\) destroys \(O(k^2)\) triangles.
For every \(A\subseteq V(G)\) the number of incidences between \(A\) and the maximal cliques of \(G-F\) is at most \(|A|+O(k^2)\).
\end{lemma}

\begin{proof}
First remove clique components. Split a vertex with disconnected open
neighborhood into one copy per component, adjacent just to that
component. If the nonedges among the common neighbors of an edge
contain a matching of size \(k+1\), delete the edge and decrease
\(k\) by one. The matching gives \(k+1\) diamonds disjoint on all
other edges. To see that splitting is safe, identifying the copies
maps edges bijectively and preserves triangles in both directions,
even after corresponding deletions. Two triangles sharing an edge
lift along its unique preimage, and nonadjacent tips stay nonadjacent.
Conversely the tips of a diamond before identification have distinct
images by edge injectivity. If the images became adjacent, the
triangle with one center would lift, forcing the tips to be adjacent
already. Repeat to exhaustion. Between edge removals each split
increases the number of nonisolated vertices, bounded by twice the
number of edges.

Keep at most \(2k+2\) simplicial vertices with any one closed neighborhood.
In a solution on the retained graph two surviving copies in each
shortened class are untouched, so their common closed neighborhood
is still a clique. Restore further copies one at a time. A diamond
using a new copy could substitute an untouched copy unless both were
present. Two adjacent twins in a diamond would have to be its centers,
whose common neighborhood is not complete. Truncation preserves
connectivity of each neighborhood and witnesses of nonsimpliciality
by substitution. It leaves no complete component.

Fix a solution \(F\) of the reduced instance and put \(G'=G-F\).
For \(uv\in F\), the original common neighbors outside the endpoints
of \(F\) form an independent set, since an edge there would give a
diamond in \(G'\). By the matching rule this gives
\[
 \sigma=\sum_{uv\in F}|N_G(u)\cap N_G(v)|\le k(4k+1).
\]
At most \(\sigma\) triangles are destroyed. In \(G'\) the number
of incidences between any vertex set \(A\) and maximal cliques is at
most \(|A|+3\sigma\). Indeed, each final neighborhood is a disjoint
union of cliques. Starting with connected neighborhoods, removing
lost neighbors increases the total number of components by at most
the sum of their degrees in the original neighborhoods, at most
\(2\sigma\). Further deletions within neighborhoods contribute at
most \(\sigma\).

Every nonsimplicial vertex is an endpoint or a common neighbor of
a deletion, since otherwise its connected neighborhood is unchanged.
Thus there are \(O(k^2)\) such vertices. Adjacent simplicial vertices
have identical closed neighborhoods, so each simplicial class has a
nonsimplicial neighbor. Assign one representative to such a neighbor.
At most \(2k\) assignments lose their edges and surviving representatives
assigned to one vertex belong to distinct components of its final
neighborhood. The incidence bound gives \(O(k^2)\) representatives
and \(O(k^3)\) vertices.
Reject if the bounds on the number of vertices or classes fail.
\end{proof}

To group the edges of small cliques, we compare the common neighborhoods of adjacent edges.
For nonempty sets \(A,B\), write \(\rho(A,B)=|A\mathbin{\triangle}B|/|A\cup B|\) for their Jaccard distance.

\begin{lemma}[Low-Diameter Clustering under Jaccard Distance]\label{lem:diamond-comparisons}
Given \(m\) nonempty sets and a list of pairs of these sets, let \(s\) be the sum of the Jaccard distances over the listed pairs.
In polynomial time we can partition the sets into parts of diameter at most \(1/8\) so that only \(O(s\log(m+2))\) listed pairs have their ends in different parts.
\end{lemma}

\begin{proof}
The distance \(\rho\) is a metric since it equals the probability that the minima of the two sets in a random ordering differ.
Take a uniform radius in \([1/32,1/16]\) and a random order
of the sets as centers. Assign each set to the first center within
the radius. For a comparison \(A,B\), rank the centers by minimum
distance to its two ends. A center of rank \(i\) can separate the
ends only if its two distances straddle the radius and it precedes
all lower ranks, with probability at most \(32\rho(A,B)/i\).
Summing over the ranks and listed pairs gives an expected \(O(s\log(m+2))\) separated pairs.
The triangle inequality bounds the diameter of each part by twice the radius.
To derandomize, try an interior rational radius between each pair
of consecutive distance breakpoints, including the interval endpoints.
For each comparison the separation probability is the fraction of
centers covering just one end among those covering either. Minimize
the sum of these fractions over the radii. Choose centers greedily
by conditional expectation, using the same fraction on the remaining
centers for undecided comparisons. This takes polynomial time.
\end{proof}

We now construct an edge partition without knowing the solution. For an edge class, its vertex set consists of the endpoints of its edges. A pair of vertices of that set is a \emph{hole} if it is not an edge of the class, even if it is an edge of another class.
The partition approximates the maximal cliques of a diamond-free answer: after deleting the edges of a solution, moving a small number of surviving edges between classes suffices to recover the final clique partition.

\begin{lemma}[Compact Edge Partitions and Triangle Bounds]\label{lem:diamond-partition}
For diamond deletion we can in polynomial time decide the instance
or reduce it, without increasing \(k\), to a graph \(G\) on \(O(k^3)\)
vertices with an edge partition and a set \(P\) of \(O(k)\) edges.
Some classes are designated large and the remaining classes are
small. A triangle is external unless all three edges lie in one
large class. The following properties hold.
\begin{enumerate}
\item Large classes have \(O(k)\) holes in total. Each other class
has \(O(\sqrt k)\) endpoints. All classes together have
\(\widetilde O(k^{3/2})\) holes and their endpoint sets use \(O(k^2)\)
intervals in a common ordering.
\item External triangles have \(O(k^2)\) incidences with \(P\).
Of those avoiding \(P\), only \(\widetilde O(k^{3/2})\) triangles
are not contained in a single small class.
\item For every solution \(F\), only \(O(k^{3/2})\) external
incidences with \(P\) survive. After deleting \(F\), moving
\(\widetilde O(k^{3/2})\) edges between classes, possibly to new
classes, suffices to obtain the maximal cliques of \(G-F\).
\end{enumerate}
\end{lemma}

\begin{proof}
Apply Lemma~\ref{lem:diamond-order}.
The partition is computed without knowing a solution.
For the analysis, fix a solution \(F\), put \(G'=G-F\) and let \(\sigma\) be the number of triangles destroyed by \(F\).
By Lemma~\ref{lem:diamond-order}, \(\sigma=O(k^2)\).
We reject whenever a checkable bound fails.

\para{Large classes}
Put \(r=\lceil\sqrt k\rceil\), \(p=256r\), and for \(A\ne\varnothing\)
put \(\Psi(A)=\{x:|N_G[x]\cap A|\ge9|A|/10\}\).
For each edge take the intersection \(W\) of the closed neighborhoods
of its ends. Use it if \(w=|W|\ge3p/2\) and at most \(2rw\) pairs
are missing in \(G[W]\). Form \(C_0=\Psi(W)\) and the candidate
\(C=C_0\cap\Psi(C_0)\), discarding empty sets.

In \(G'[W]\) at most \(3rw\) pairs are missing. At least half the
vertices miss at most \(12r\) others, so two of these vertices are
adjacent. Their maximal clique \(Q\) in \(G'\) contains at least
\(w-24r\ge p\) members of \(W\), including the two chosen vertices.
Since \(24r\le w/10\), all members of \(Q\) belong to \(C_0\).
Each vertex of \(C_0\setminus Q\) loses at least
\(9w/10-24r-1\ge4w/5\) edges to \(Q\cap W\). Thus
\(|C_0\setminus Q|\le2k/p\le p/100\).
It follows that \(Q\subseteq C\) and every \(y\in C\setminus Q\)
loses at least \(9|C_0|/10-|C_0\setminus Q|-1\ge4|C|/5\)
edges to \(Q\).

Conversely every maximal clique \(Q\) of \(G'\) of order at least
\(2p\) is found. At most \(2r\) vertices have deletion degree
greater than \(r\). Take two others in \(Q\). Their set \(W\)
contains \(Q\) and at most \(2r\) outsiders, since each outsider
must lose a link to one of them. This set passes the tests and
the clique found from it shares an edge with \(Q\).
Candidates for the same clique intersect in at least \(p\) vertices.
Others intersect in at most \(1+4k/p<p/2\). Join candidates with
intersection of size at least \(p/2\) and keep one per connected
component. The resulting family \(\mathcal C\) has distinct
associated cliques \(Q_C\) for every solution.

For fixed \(y\), consider subsets of its deleted neighbors of sizes
at least \(4p/5\) with pairwise intersections of size at most one.
If their sizes sum to \(M\), Cauchy--Schwarz on vertex multiplicities
gives \(M^2\le d_F(y)(M+(5M/(4p))^2)\), whence \(M\le2d_F(y)\).
Apply this to the deleted neighbors in \(Q_C\) for
\(y\in C\setminus Q_C\). Writing \(a_C=|C\setminus Q_C|\), we get
\[
 \sum_{C\in\mathcal C}|C|a_C\le5k.
\]
Assign each edge inside a candidate to a largest such candidate,
breaking ties consistently. The assigned sets \(E_C\) are the
large classes. At most \(5k\) pairs over all \(C\) lie outside
\(\binom{Q_C}{2}\). Each edge of \(Q_C\) assigned elsewhere uses
one of these pairs at its destination and belongs to no other
\(Q_{C'}\). Thus
\[
 \sum_C\left|\binom C2\setminus E_C\right|\le10k,
 \qquad
 \sum_C\left|E_C\mathbin{\triangle}\binom{Q_C}{2}\right|\le10k.
\]

\para{External triangles}
We next identify the edges that can lie in many external triangles.
Let \(P_0\) consist of all edges in a maximal packing of edge-disjoint
diamonds and all edges inside at least two candidates. There are
at most \(k\) packed diamonds and each multiply eligible edge is
missing from one assignment, so \(|P_0|\le15k\).
Add to \(P_0\) every edge lying in more than \(4p\) external triangles
in \(G-P_0\), obtaining \(P\). Keep the assignments unchanged.

For an added edge \(uv\), its external tips in \(G-P_0\) together
with \(u,v\) form a clique \(Y\) in \(G\). Two nonadjacent tips
would contradict maximality of the packing. Choose in \(Y\) two
vertices of deletion degree at most \(r\) adjacent in \(G'\).
Their final clique \(Q\) contains all but at most \(2r\) vertices
of \(Y\), so \(Q=Q_C\) for some \(C\). The two endpoints cannot
both lie in \(Q\), since a tip in \(Q\) would give three edges
eligible only for \(C\). Every vertex of \(Y\setminus Q\) loses
at least \(|Y|-2r-1\ge p\) edges to \(Q\).
There are at most \(2k/p\) vertices of such deletion degree, hence
\(O(k)\) edges with both endpoints among them. Deleted edges add
at most \(k\) more. For surviving edges from \(y\notin Q\) to \(Q\),
the multiplicity bound above gives at most \(2d_F(y)/p\) choices
of \(Q\), each with at most one surviving neighbor of \(y\).
This proves \(|P|=O(k)\).

A surviving edge of \(E_C\) outside \(Q_C\) is misplaced.
There are at most \(a_C+\binom{a_C}2\) such edges in \(E_C\),
since each outsider sees at most one member of \(Q_C\) in \(G'\).
Every surviving external triangle meeting a large class has a
misplaced edge. Indeed a correctly assigned edge forces the triangle
into \(Q_C\). Both other edges are then eligible for \(C\), and
assigning either elsewhere misplaces it.
The final clique of a misplaced edge in \(E_C\) has order at most
\(2|C|\), by the threshold \(2p\) or the largest-candidate rule.
The number of these triangles is therefore at most
\[
 \sum_C 2|C|\left(a_C+\binom{a_C}2\right)
 \le (2+\max_C a_C)5k=O(k^{3/2}),
\]
using \(\sum_C a_C\le5k/p\) and taking an empty maximum as zero.
Each unassigned surviving edge belongs to a clique of order below
\(2p\). This adds at most \(2p|P|\) surviving triangles through \(P\).
Together with the \(\sigma\) destroyed triangles this proves the
two incidence bounds. External triangles avoiding \(P\) and meeting
a large class have at most \(4pk\) destroyed members, by the definition
of \(P\), and \(O(k^{3/2})\) survivors.

\para{Small classes}
Give each unassigned edge of \(P\) a singleton class and let \(D\)
consist of the remaining unassigned edges outside \(P\). Associate
to \(e=uv\in E(D)\) the set
\(X_e=\{u,v\}\cup(N_D(u)\cap N_D(v))\) of size \(d_e\le4p+2\).
In each triangle of \(D\), compare all three pairs of its edges by the Jaccard distance between their sets.
Apply Lemma~\ref{lem:diamond-comparisons} to the \(X_e\), treating equal sets as separate indices.

For each maximal clique \(Q\) of \(G'\) other than the
\(Q_C\), write \(\ell=|Q|<2p\) and
\(b_Q=|\binom Q2\setminus E(D)|\). Its missing edges belong to \(P\)
or are misplaced, so \(\sum_Q\ell b_Q=O(k^{3/2})\).
For a surviving edge \(e\) of \(D\) write \(Q(e)\) for its final
clique, \(\ell_e=|Q(e)|\) and
\(\delta_e=|X_e\mathbin{\triangle}Q(e)|\).
An extra vertex witnesses a destroyed triangle of \(D\), a missing
vertex a triangle of \(Q(e)\) with a side outside \(D\). Thus
\[
 \sum_{e\in E(D)\setminus F}\delta_e+
 \sum_{e\in E(D)\cap F}d_e
 \le12kp+3\sum_Q\ell b_Q+k(4p+2)=O(k^{3/2}).
\]
Two edges \(e,f\) of a surviving triangle have distance at most
\((\delta_e+\delta_f)/\ell_e\) via their final clique.
Each edge occurs in at most \(2\ell_e\) such comparisons and
destroyed triangles contribute at most \(12kp\) more to the sum.
Hence only \(\widetilde O(k^{3/2})\) triangles cross the partition.

Call a surviving edge of \(D\) accurate if \(\delta_e<\ell_e/16\).
Deleted and inaccurate edges have total \(d_e\)-weight \(O(k^{3/2})\),
since \(d_e\le\ell_e+\delta_e\) on surviving edges. Inaccurate
edges have the same bound in \(\ell_e\)-weight. A part contains
accurate edges of at most one final clique. Distinct maximal cliques
have distance at least \(2/3\), whereas an accurate edge has distance
less than \(1/16\) from its clique and a part has diameter at most
\(1/8\).

Color the accurate edges of each \(Q\) by their parts and use one
extra color for all other edges of \(Q\). The numbers \(u_Q\) of
nonmonochromatic triangles sum to \(\widetilde O(k^{3/2})\), since
each crosses the partition or meets an inaccurate or missing edge.
A largest color misses \(O(u_Q/\ell)\) edges. To see this, at most
\(6u_Q\) ordered incident edge pairs have different colors.
Join any disjoint differently colored edges by a connecting edge.
One of the two consecutive pairs changes color, and for each such
pair and position the remaining edge has at most \(2\ell\) choices.
Hence if \(m_Q=\binom\ell2\) and \(s_Q\) is the largest color size,
\[
 m_Q(m_Q-s_Q)\le6(1+4\ell)u_Q.
\]
Assign \(Q\) to a largest accurate color if one attains the maximum,
and to a fresh class otherwise. No two cliques choose the same part.
In each part \(A\) call an edge exceptional unless it is accurate
for the clique choosing \(A\). The total \(d_e\)-weight of exceptional
edges is \(\widetilde O(k^{3/2})\). For accurate edges outside a
winning color this follows from the last inequality and
\(d_e\le17\ell_e/16\), also when the extra color wins.

We trim each part \(A\) to bound the number of endpoints.
Let \(z_A\) count exceptional edges of \(A\) and let
\(d_A=\max_{e\in A}d_e\). The diameter bound gives \(d_e\ge7d_A/8\)
in \(A\). Keep the \(4d_A\) highest-degree endpoints of \(A\), or
all if fewer. Make the edges on them a small class, giving each
remaining edge its own singleton class. The nonexceptional edges
use at most \(2d_A\) endpoints in one clique. Keeping those endpoints
instead would leave total degree at most \(2z_A\) outside, so our
choice separates at most \(2z_A\) edges, affecting at most
\(2z_A d_A\) triangles of \(D\). Since
\(\sum_A z_A d_A=\widetilde O(k^{3/2})\), the crossing bound persists.

At most \(2z_A\) retained endpoints are outside the associated clique,
accounting for at most \(8z_A d_A\) holes, also valid if no clique
chose \(A\). Inside that clique a hole is outside the winning color
or was lost at trimming. This proves the total hole bound.
After deleting \(F\), use each large class for \(Q_C\) and each
chosen part or fresh class for its assigned clique, reopening empty
classes if necessary. Only misplaced edges, edges of \(P\), exceptional
edges and separated edges can require moves. These estimates prove
the claimed bound.

\para{Ordering the vertices}
Finally number each simplicial class consecutively.
In the final cliques count incidences of all nonsimplicial vertices, deletion endpoints and one untouched representative of each simplicial class having any.
By Lemma~\ref{lem:diamond-order} there are \(O(k^2)\) such incidences.
Two or more
untouched members of a class remain adjacent twins, hence lie in
one maximal clique and in no other. Expand their representative to
the whole interval, excluding touched members at a cost of at most
one further interval per exclusion. Thus the final cliques use
\(O(k^2)\) intervals. Reversing each move or deletion changes only
constantly many endpoint memberships, proving the same bound for
the computed partition.
\end{proof}

By Lemma~\ref{lem:diamond-cliques}, a partition into cliques certifies diamond-freeness if it covers every triangle.
We count the triangles covered by the proposed cliques and use the partition of Lemma~\ref{lem:diamond-partition} to count all surviving triangles independently.

\begin{lemma}[Compact Verification for Diamond Deletion]\label{lem:diamond-deletion-test}
For diamond deletion, polynomial-time preprocessing gives an equivalent test with \(O(k^2L)\) stored bits and \(\widetilde O(k^{7/4})\) ordinary steps.
The test satisfies the matrix and selector bounds of Lemma~\ref{lem:matrices} with \(d=2\) and \(B=k^2L\).
\end{lemma}

\begin{proof}
Compute the edge partition and the set \(P\) of Lemma~\ref{lem:diamond-partition}. The verifier will count the triangles covered by the proposed final clique partition and, independently, all surviving triangles of the input graph. Equality will certify that the partition covers every triangle, as required by Lemma~\ref{lem:diamond-cliques}.

Store the intervals with prefix lengths, the class sizes and \(P\).
Within each class index the holes both by pair and by endpoint.
These \(O(k^2)\) words support queries for membership and degree
in a class and for an endpoint by rank in polylogarithmic time.
Guess at most \(k\) deletions \(F\)
and the moves of Lemma~\ref{lem:diamond-partition}, naming each
source class and, for a move, its destination. Check that each
named pair belongs to its source by testing both endpoints against
the intervals and the pair against the holes. Require all these
pairs to be distinct, so in particular no deleted edge is moved.
Apply all changes simultaneously. Sort signed degree changes by
class and vertex to update edge counts and, at crossings of degree
zero, endpoint counts. A class on \(n\) endpoints must have
\(\binom n2\) edges. Update the precomputed number of failing
classes and the sum of \(\binom n3\) by replacing only affected
contributions. Require no failures. The sum then counts triangles
covered by the new edge-disjoint cliques.

For the second count, compute the total number of triangles in \(G-F\) using the original edge partition, ignoring all moves. Start with the precomputed number
of triangles internal to large classes and update only classes
meeting \(F\). For such a class on \(n\) endpoints let \(M\)
consist of its holes and deleted edges. Inclusion--exclusion gives
\begin{equation}\label{eq:diamond-triangles}
 \binom n3-(n-2)|M|+\sum_v\binom{d_M(v)}2
       -\#\{\text{triangles in }M\}
\end{equation}
internal surviving triangles. To evaluate~\eqref{eq:diamond-triangles}, orient the pairs of \(M\) toward higher
degree, breaking ties by index. Outdegree is \(O(\sqrt{|M|})\)
by the degree sum, so testing pairs of outneighbors counts each
triangle at its unique source in \(\widetilde O(|M|^{3/2})\) steps.
The lists total \(O(k)\) pairs.

For external triangles avoiding \(P\), store the
\(\widetilde O(k^{3/2})\) exceptions of Lemma~\ref{lem:diamond-partition}
as triples. Scan them against \(F\) and update the precomputed count
within small classes. No triangle inside a small class meets \(P\),
since an edge of \(P\) outside the large classes has its own singleton
class. At each deleted edge of a small class enumerate the
\(O(\sqrt k)\) possible third vertices there. Test the other two
pairs against the holes and subtract each destroyed triangle only
at its first deleted edge in a fixed order.

Finally take one row for each \(uv\in P\), with common set
\(\{u,v\}\) and the tips of exactly its external triangles.
Activate this row when \(uv\notin F\). There are \(O(k)\) rows
with \(O(k^2)\) entries in total. Guess a list of \(O(k^{3/2})\)
surviving incidences, verify it by Lemma~\ref{lem:lists} with
\(d=2\), and sort to count each surviving triangle only once.

The verified partition consists of edge-disjoint cliques, so the first count is at most the second. Equality holds precisely when every surviving triangle lies in an assigned clique. Lemma~\ref{lem:diamond-cliques} therefore implies that \(G-F\) is diamond-free.
Conversely, if \(G-F\) is diamond-free, its maximal cliques give equality, with a certificate satisfying the bounds of Lemma~\ref{lem:diamond-partition}.
Outside the call to Lemma~\ref{lem:lists} the ordinary work is \(\widetilde O(k^{3/2})\).
The call itself takes \(\widetilde O(k^{3/2}b^2)\) ordinary steps,
within \(\widetilde O(k^{7/4})\).
The tables use \(O(k^2L)\) bits, and the matrix area and selector costs satisfy Lemma~\ref{lem:matrices} by Lemma~\ref{lem:lists}.
\end{proof}

\subsubsection{Diamond Editing via Common-Neighborhood Bounds}\label{sec:diamond-editing}
The preceding verifier relies on the fact that every surviving triangle was already present in the input graph. In diamond editing, insertions can create triangles, so we take a different approach. We first bound the common neighborhoods of pairs that can be changed. These bounds also let us identify sufficiently large cliques that must remain unchanged. We then restrict the possible insertions and store the information needed to verify the proposed edits.

Write \(C(x,y)=N_G(x)\cap N_G(y)\) and call \(|C(x,y)|\) the \emph{codegree} of \(xy\).
A maximal input clique is \emph{persistent} if it remains a maximal clique in every solution.

\begin{lemma}[Codegree Bounds and Persistent Cliques]\label{lem:diamond-codegrees}
In polynomial time we can decide a diamond editing instance or reduce it, without increasing \(k\), to an equivalent instance with the following properties.
Every pair changed by a solution has codegree at most \(3k\).
Every maximal clique of order at least \(3k+3\) is persistent.
For every edge of codegree greater than \(5k\) we can find such a clique containing the edge in polynomial time.
\end{lemma}

\begin{proof}
Insert a nonedge \(xy\) if
\(G[C(x,y)]\) contains a matching of size \(k+1\). Delete an edge
\(xy\) if the complement on \(C(x,y)\) contains such a matching.
The witnessing diamonds share only the pair \(xy\), so every
solution must change it. Decrease \(k\) by one and repeat.

Every changed pair now has codegree at most \(3k\). Removing the
endpoints of a maximum matching in the corresponding test leaves
a clique for a deletion and an independent set for an insertion.
If \(s\) vertices remain and \(j\) cease to be common neighbors,
all pairs among the other \(s-j\) must change. They must be
nonedges after the deletion, or edges after the insertion.
This requires at least \(1+j+\binom{s-j}2\ge s\) edits in total.
Thus \(s\le k\), and at most \(2k\) vertices were removed.

Every maximal clique of order at least \(3k+3\) therefore persists
as a maximal clique. Its edges cannot be deleted and an outsider
originally sees at most \(2k+1\) members by the insertion rule at
a missed member. Even \(k\) insertions cannot make it universal.
Every edge of codegree above \(5k\) belongs to a
computable persistent clique. Remove the endpoints of a maximum
matching of missing pairs in its common neighborhood and extend
the remaining clique with the edge greedily.
\end{proof}

We work with the instance of Lemma~\ref{lem:diamond-codegrees}.
Call the two degree-three vertices of a diamond its centers and
the other two its tips. A \emph{cross edge} joins the centers of
some input diamond.
We follow the classification of maximal cliques of Cao et al.~\cite{CRSY22} and Tian and Xiao~\cite{TX26}.
A maximal input clique has type I if it contains a cross edge and type II otherwise.
Equivalently, a type I clique shares an edge with another maximal clique.
An edge has type I if it belongs to a type I clique and type II otherwise.
Call an edge low if its codegree is at most \(5k\).
This classification enables us to restrict the possible insertions to a small set of candidate pairs. It also lets us treat separately the cliques whose edges are shared with other maximal cliques and those whose edges are not.

\begin{lemma}[Candidate Insertions for Diamond Editing]\label{lem:diamond-insertions}
In polynomial time we can reject or compute a set \(S\) of \(O(k^3)\) vertices spanning \(O(k^5)\) edges and a list \(\mathcal I\) of \(O(k^4)\) nonedges on \(S\) of codegree at most \(3k\).
In every solution that minimizes first the total number of changes and then the number of insertions, all insertions belong to \(\mathcal I\).
Each maximal final clique containing an insertion lies in \(S\), and its original edges are low and of type I.
\end{lemma}

\begin{proof}
An edge is a cross edge exactly when two of its common neighbors are nonadjacent, or equivalently when it belongs to several maximal cliques.
Thus all maximal cliques containing the same edge have the same type.
An outsider to a type II clique sees at most one member, since otherwise an edge of this clique would be a cross edge.
These types can be found in polynomial time since a noncross edge determines its unique maximal clique.

Fix a solution that minimizes first the total number of changes and then the number of insertions, and let \(U\) be a maximal final clique of order \(n\) containing an insertion. We may substitute any diamond-free graph
within \(U\), since no outsider sees two members and the triangles
of a diamond share an edge. Every \(z\in U\) has original degree
\(d>n/2\) in \(U\). Otherwise keep \(U-z\) complete and retain
just one original neighbor at \(z\) if possible. For \(d>0\)
this replaces \(n-1-d\) insertions by \(d-1\) deletions, and for
\(d=0\) it strictly saves edits. A type II clique meets \(U\) in
at most one vertex. Otherwise separating the intersection from
the rest saves at least one insertion per remaining vertex at the
cost of at most one deletion per vertex. The intersection cannot
be all of \(U\). Persistence shows that every original edge of \(U\)
is low, since distinct maximal final cliques share no edge.

\para{Locating the vertices}
Let \(S\) consist of all input centers and all tips with a low edge
to a center of their diamond. For a noncenter \(v\), \(G[N_G(v)]\)
is a disjoint union of cliques, since it has no induced three-vertex
path. Suppose \(v\in U\). Let \(A\) be any clique component among
its \(d\) original neighbors in \(U\), put \(a=|A|\), \(b=d-a\),
and let \(M\) be its \(c=n-1-d\) nonneighbors there.
Replacing \(U\) by two cliques on \(A\cup\{v\}\) and \(U\setminus A\)
meeting at \(v\) gives
\[
 2|E_G(A,M)|>a(b+c).
\]
Indeed there are no edges from \(A\) to the other \(b\) neighbors.
The cut must have more edges than missing pairs, since a tie saves
insertions and \(b+c=0\) would make \(G[U]\) complete.
Hence \(c>b\) and \(a>d-c\ge2\). Some vertex of \(M\) sees two
members of \(A\), giving a diamond with tip \(v\) and both sides
at \(v\) low. Thus \(U\subseteq S\). Moreover every original edge
\(vi\) in \(U\) passes the following test at \(v\). Either \(v\)
is a center, or such a witness exists with both centers in the
component of \(G[N_G(v)]\) containing \(i\).

Include in \(\mathcal I\) every nonedge \(uv\) on \(S\) of codegree
at most \(3k\) satisfying either of the following conditions.
\begin{enumerate}
\item Its common neighborhood contains an edge.
\item It has three independent common neighbors whose sides pass
the preceding test at \(u\) and \(v\). Each pair of the three has
a common neighbor seeing exactly one of \(u,v\).
\end{enumerate}
For an insertion \(uv\) failing the first condition, partition
\(U\setminus\{u,v\}\) into \(Z,B,W\) according as each vertex
originally sees both, one or neither of \(u,v\).
The degree inequalities give \(|Z|>|W|+2\). Each member of the
independent set \(Z\) sees more than
\(n/2-2-|W|>|B|/2\) members of \(B\). This gives the second condition.

\para{Counting the candidates}
To bound the number of vertices and pairs, let \(X\) be the edit
endpoints, \(Y\) the union of the original
common neighborhoods of edited pairs, and \(T=V(G)\setminus(X\cup Y)\).
Then \(|X|\le2k\), \(|Y|\le3k^2\). Each \(v\in T\) keeps its entire
closed neighborhood unchanged, including internal pairs, so is not
a center. For a diamond with tip \(v\in T\), other tip \(t\) and
centers \(a,b\), some side, say \(ta\), was deleted. Charge the
final clique of \(ab\) to this oriented deletion and \(b\in C(t,a)\).
There are \(O(k^2)\) charged cliques. For \(v\in S\cap T\), choose
a witness with a low side at \(v\). The charged clique containing
\(v\) has order at most \(5k+2\), since the neighborhood of \(v\)
did not change. This gives \(|S|=O(k^3)\).
Edges of \(G[S]\) meeting \(X\cup Y\) already fit the bound.
Count \(O(k^2)\) pairs within each chosen clique and \(O(k)\) final
edges between two such cliques, by the outsider property and their
intersection of size at most one. Edges within \(T\) did not change,
giving \(O(k^5)\) edges altogether.

Pairs of \(\mathcal I\) meeting \(X\) or inside \(Y\) number
\(O(k^4)\). For the others write \(v\in T\), \(u\notin X\).
The first condition would require a deletion at \(u\).
In the second, a common neighbor \(t\) of two of the three vertices
\(i,j\) seeing just one of \(u,v\) must see \(u\), since seeing
\(v\) would make \(v\) a center. The diamond on \(u,t,i,j\)
must lose \(ti\) or \(tj\), since \(ij\) cannot change inside
\(N_G(v)\). Covering the three pairs yields two vertices \(i,j\in X\)
each incident with a deletion having \(u\) as common neighbor.
Write \(d_i\) for the number of edits at \(i\). For fixed \(i,j\)
there are at most \(3k\min(d_i,d_j)\) choices of \(u\).

The test at \(v\) puts \(vi\) in a charged clique through \(i\),
since the witnessing centers and \(i\) lie in one unchanged clique
component of \(N_G(v)\). At most \(|X|+3kd_i\) charged cliques
contain \(i\). Those containing a second vertex of \(X\) use distinct
final edges at \(i\), and otherwise the charged deletion must meet
\(i\). Each clique has at most one neighbor of \(j\) since \(ij\)
remains absent. Using also the bound at \(j\) gives
\(O(k\min(d_i,d_j))\) choices for \(v\). The result follows from
\(\sum_{i,j\in X}\min(d_i,d_j)^2\le(\sum_i d_i)^2\le4k^2\).
\end{proof}

Lemma~\ref{lem:diamond-insertions} restricts the possible insertions.
For deletions we need two ways to name edges.
We use global vertex names for type I edges and local indices within cliques for type II edges.

\begin{lemma}[Compact Verification for Diamond Editing]\label{lem:diamond-editing-test}
For diamond editing, polynomial-time preprocessing gives an equivalent test with \(O(k^5L)\) stored bits and \(\widetilde O(k^3)\) ordinary steps.
It satisfies Lemma~\ref{lem:matrices} with \(d=5\) and \(B=k^5L\).
\end{lemma}

\begin{proof}
Apply Lemmas~\ref{lem:diamond-codegrees} and~\ref{lem:diamond-insertions}.
To establish the size bounds and completeness, assume a solution exists and fix one that minimizes first the total number of changes and then the number of insertions.
Reject whenever a required size bound fails.

\para{Type I edges}
There are \(O(k^3)\) cross edges. For each witnessing diamond,
a change either deletes the cross edge, deletes a side naming one
center with at most \(3k\) choices for the other, or inserts the
missing pair with \(O(k^2)\) choices of centers.
For each cross edge \(ab\) store an array containing \(a,b\) and
all their common neighbors if the edge is low. Otherwise use the
chosen persistent clique \(Q\) of \(ab\). Include all common
neighbors outside \(Q\) and the members of \(Q\) seen by outsiders
with at least two neighbors there. Retain \(a,b\) as well. An outsider with \(s\ge2\)
neighbors must lose at least \(s-1\) links, so there are at most
\(k\) such outsiders and at most \(2k\) listed members.
Any input clique containing \(ab\) and an edge of codegree at most
\(3k\) lies inside this array. In the trimmed case the clique must
contain an outsider to \(Q\), which sees all its members in \(Q\).

Store the graph on each array with edge types, cross edges and
codegree thresholds marked. This costs \(O(k^5)\) words.
An eligible type I edge is either a low cross edge or a noncross
type I edge of codegree at most \(3k\). For the former its own array
contains every common neighbor. For the latter its unique maximal
clique contains a cross edge and lies in that edge's array.
Store a pointer to one such array per eligible edge. Filtering
that array gives all original common neighbors and the graph they
induce. Every type I deletion is eligible, and so is every original
edge of an insertion clique in the chosen solution. Indeed, a
noncross edge of larger codegree lies in a persistent clique.

\para{Type II edges}
Store \(G[S]\) and \(\mathcal I\) with the common-neighbor list of
each listed pair. Mark the types of the edges of \(G[S]\) and of
both sides \(uw,vw\) at each \(uv\in\mathcal I\), \(w\in C(u,v)\).
Call a type II clique represented if it contains one of these
edges. Store its size if at most \(3k+2\) and otherwise mark it
persistent. Give local indices to the members of each
nonpersistent clique. For each represented edge record the clique
identifier and, if nonpersistent, the two local indices. No table
of all members of these cliques is needed. All these data fit in
\(O(k^5)\) words.

Every type II clique with internal deletions in the chosen solution
is represented.
To see this, suppose an unrepresented clique has a deletion. No
outsider can finally see two of its members. Indeed it originally
saw at most one. Two inserted links would put both members in \(S\),
and one inserted link with one original link gives a recorded side.
Restoring the clique would therefore be safe and save deletions.

\para{Verification}
Guess at most \(k\) distinct edits. Use global names for insertions
in \(\mathcal I\) and type I deletions of codegree at most \(3k\),
and local pairs in represented nonpersistent type II cliques for
other deletions. Every local pair denotes a real edge, and different
cliques of type II share no edge. Require a hit on all \(O(k^3)\)
representative diamonds of Lemma~\ref{lem:representatives}, using
all six pairs. All edges of an original diamond have type I, since
each lies in a triangle containing its cross edge.

At each deletion test for two original common neighbors with all
four links and their original mutual edge surviving. Reject such
a pair, which gives a diamond from a four-clique. For type II the
test is local to its clique. For type I all edges of the four-clique
have type I and the array suffices.

For each insertion find its final common neighbors among its original
ones and all insertion endpoints, using the recorded sides and \(G[S]\).
Require all to belong to \(S\). On every resulting triangle inspect
each edge. If original, require it to be of type I with the array
access described above. Retrieve its final common neighbors by the
same procedure, using the array for original neighbors of an original
edge. Both sides to any original common neighbor of a type I edge
have type I, since the triangle lies in a type I clique. Require
every further common neighbor to belong to \(S\) and to see the
opposite vertex in the final graph.

These checks pass for the chosen optimum by
Lemma~\ref{lem:diamond-insertions}. A diamond containing an insertion
fails on the shared edge of a triangle containing that insertion.
Without an insertion it comes from an unhit diamond or a four-clique
losing exactly one edge. Each edit costs \(\widetilde O(k^2)\) steps
and the representatives cost \(\widetilde O(k^3)\) altogether.
The tables use \(O(k^5)\) words, hence \(O(k^5L)\) bits, and the total work is \(\widetilde O(k^3)\).
\end{proof}

\subsubsection{Prison Deletion via Multipartite Structure}\label{sec:prison-deletion}
Recall that a prison consists of a four-clique and a fifth vertex seeing exactly two of its members. Call a five-vertex set \emph{dense} if it induces \(K_5\) or \(K_5\) minus one edge. Under edge deletions, any newly created prison must arise on a dense set of the original graph. Thus our verifier must check two conditions: every representative input prison is hit (using Lemma~\ref{lem:representatives}), and no dense set becomes a prison.

To make the latter check efficient, we first reduce the graph to \(O(k^4)\) vertices. We then exploit the structure of its prison-free subgraphs to store the relevant neighborhood information without storing the entire graph.

We begin with two packings. The first provides a small set of edges hitting all input prisons. For each edge of this set, the second bounds the size of a packing of prisons that share this edge but are otherwise edge-disjoint.

\begin{lemma}[Prison Packings and Hitting Edges]\label{lem:prison-packing}
In polynomial time we can decide a prison deletion instance or reduce it without increasing \(k\) to an equivalent instance with the following sets.
There is a set \(P\) of \(O(k)\) edges hitting every prison.
Its endpoint set \(S\) has size at most \(5k\).
For each \(e=ab\in E(G[S])\), there is a set \(W_e\subseteq Z=V(G)\setminus S\) of size \(O(k)\), empty for \(e\notin P\), such that \(G[(Z\setminus W_e)\cup\{a,b\}]\) is prison-free.
For \(e\in P\), at most \(7k\) prisons through \(e\) can be pairwise edge-disjoint outside \(e\).
\end{lemma}

\begin{proof}
Greedily construct a maximal packing of edge-disjoint prisons and reject if it has more than \(k\) members. Let \(P\) be the union of their edge sets, \(S\) the set of endpoints of \(P\), and \(Z=V(G)\setminus S\). By maximality, every input prison uses an edge of \(P\).
For each \(e\in P\) greedily pack prisons through \(e\) disjoint
on all other edges.
If we find \(k+1\), every solution must delete \(e\), so we delete it, decrease \(k\) and restart.
Otherwise let \(W_e\) consist of the vertices
in \(Z\) of this second packing. Put \(W_e=\varnothing\) for other
edges of \(G[S]\).
We have \(|S|\le5k\) and \(|W_e|=O(k)\).
Any packing through \(e\in P\) disjoint off \(e\) has size at most
\(7k\), since each member uses one of the other edges of the second
packing. For each \(e=ab\) in \(G[S]\), the graph on
\((Z\setminus W_e)\cup\{a,b\}\) is prison-free. A prison there
would have to use \(e\in P\) and another edge of the second packing,
which requires a vertex of \(W_e\).
\end{proof}

We use the sets \(P,S,Z,W_e\) of Lemma~\ref{lem:prison-packing} and write \(B_0=S\cup\bigcup_{e\in P}W_e\).
In a prison-free graph call a maximal induced complete multipartite subgraph with at least four parts a \emph{block}.
Take the blocks of \(G[Z]\) and of each \(G[Z\cup\{a\}]\), \(a\in S\).
Intersect their vertex sets with \(Z\) and discard duplicates.
For each resulting set \(J\), call \(a\in S\) an \emph{anchor} of \(J\) if it sees vertices in at least three different parts of \(J\).

The uniqueness of the block containing a four-clique and the restriction on its outside neighbors follow from Bel Houari-Durand, Eiben and Wahlstr\"om~\cite[Corollary~3 and Lemma~7]{BEW25}. We recall the argument and use it to relate the sets \(J\) and their anchors.

\begin{lemma}[Multipartite Block Structure and Anchor Uniqueness]\label{lem:prison-blocks}
In a prison-free graph each four-clique lies in a unique block.
The block can be found by repeatedly adjoining vertices seeing an edge of the current graph, and no vertex outside it sees an edge of the block.
The sets \(J\) defined above are pairwise edge-disjoint and have at least three parts each.
For every anchor \(a\) of \(J\), the set \(J\cup\{a\}\) is a block in \(G[Z\cup\{a\}]\).
For each \(a\in S\) and \(x\in Z\) with \(ax\in E(G)\), at most one \(J\) containing \(x\) has anchor \(a\).
\end{lemma}

\begin{proof}
Start with a four-clique and consider any vertex outside the current complete multipartite graph that sees one of its edges.
Such a vertex cannot miss vertices in two distinct parts.
Otherwise we could choose two neighbors and
two nonneighbors in four distinct parts, giving a prison. Hall's
condition holds since each type is offered by at least two parts
and their union has size at least four. If the vertex is mixed in
the one part it misses, it and a neighbor there with two members
of different other parts form a four-clique seen exactly twice by
the missed vertex. Thus the vertex sees every part or misses exactly
one whole part. Conversely, every possible additional member sees
an edge, proving uniqueness. No outsider sees an edge of the block.

Lemma~\ref{lem:prison-packing} implies that \(G[Z]\) and every \(G[Z\cup\{a\}]\) are prison-free.
Removing at most one vertex from a block leaves at least three parts.
Starting at any edge of \(J\), adjoining vertices seeing an edge inside \(Z\) recovers exactly
\(J\). The other parts enter first and then the rest of the first
two parts, and no outsider can enter. Thus distinct sets \(J\)
are edge-disjoint.

If \(a\) anchors \(J\), the block of \(a\) and a triangle of its neighbors in \(J\) is \(J\cup\{a\}\) by the same closure in \(Z\).
Thus an anchor misses at most one whole part and is
universal on a three-part \(J\). For fixed \(a,x\) with
\(x\in Z\) and \(ax\) an edge, there is at most one \(J\) containing
\(x\) with anchor \(a\). Every vertex of \(Z\) seeing \(ax\) lies
in the block, so two choices would share an edge at \(x\).
\end{proof}

Write \(Q_J\) for \(J\) together with its anchors. Call \(J\)
sealed if its anchors are independent, \(G[Q_J]\) is complete
multipartite and no outside vertex sees an edge of \(Q_J\).
Call it active otherwise.
We need to mark vertices only in active sets when treating prisons contained in \(Q_J\).

\begin{lemma}[Active-Set Bounds and Preservation of Sealed Blocks]\label{lem:prison-active}
In any induced subgraph of \(G\), no minimum solution deletes an edge within a sealed \(Q_J\).
There are \(O(k^2)\) active sets \(J\), each with an anchor.
For each ordered edge \(ab\) in \(G[S]\), at most \(14k+1\) sets \(J\) have anchor \(a\) and an edge seen by both \(a\) and \(b\).
\end{lemma}

\begin{proof}
Suppose a minimum solution deletes an edge within a sealed \(Q_J\).
Restore all such edges.
Any triangle containing a restored edge lies inside,
and the same holds for every triangle sharing an edge with it.
The edges of a prison are connected by triangles sharing edges,
whereas a complete multipartite graph contains no prison.
Thus restoration preserves feasibility and contradicts minimality.

We next count the active sets.
First, a set \(J\) with no anchor has at least four parts, since
a three-part set arose by removing an anchor from a block.
It is sealed, since every vertex of \(S\) seeing an edge of it
would be an anchor by the block property.

For an ordered edge \(ab\) in \(G[S]\) count the sets \(J\) with
anchor \(a\) and an edge \(x_Jy_J\) seen by both \(a,b\).
The sets \(N_G(a)\cap J\) are disjoint. For different choices
\(J,J'\), the vertex \(x_{J'}\) sees neither \(x_J\) nor \(y_J\),
by the outsider property for the block with \(a\). Pair the choices
disjointly. Each pair gives a prison on \(a,b,x_J,y_J,x_{J'}\),
and these prisons are disjoint off \(ab\). Thus there is at most
one choice if \(ab\notin P\), and at most \(14k+1\) otherwise.

This accounts for adjacent anchors, which see an edge in common.
It also accounts for a nonanchor \(b\in S\) seeing an edge of \(J\).
Then \(J\) must have three parts by the block property in
\(G[Z\cup\{b\}]\). Such a \(J\) has an anchor \(a\), and \(b\)
must see \(a\). Otherwise \(a\) with a triangle extending the edge
in \(J\) gives a prison with \(b\) using no packed edge.

In the remaining sets, independent anchors agree on any missed part.
Indeed for two nonadjacent anchors the graph on them and \(Z\) is
prison-free, so they lie in the same part of the block containing
\(J\) when \(J\) has at least four parts. For three parts both are
universal. Hence \(Q_J\) is complete multipartite. No outsider in
\(Z\) sees an edge of \(Q_J\). Activity now requires a nonanchor
\(b\in S\) seeing \(ax\) with \(a\) an anchor and \(x\in J\).
It sees only one part of \(J\). Choose neighbors \(y,z\) of \(a\)
in two other parts. Then \(a,b,x,y,z\) give a prison, so \(ab\in P\).
There are at most \(7k\) choices per ordered packed edge, by
disjointness of the sets \(N_G(a)\cap J\). Summing both counts
over the \(O(k)\) packed and \(O(k^2)\) remaining edges proves the
lemma.
\end{proof}

The packing and block structure now give a small set of vertices sufficient to preserve the answer. We retain all packed vertices and the vertices of the representative prisons. For each active set of Lemma~\ref{lem:prison-active}, we also retain representatives that can substitute for omitted vertices of a dense five-vertex set when lifting a solution.

\begin{lemma}[Quartic Order Reduction for Prison Deletion]\label{lem:prison-reduction}
After the packing rules, prison deletion reduces in polynomial time
to an induced subgraph on \(O(k^4)\) vertices with the same parameter.
\end{lemma}

\begin{proof}
By Lemma~\ref{lem:prison-packing}, \(|B_0|=O(k^2)\).
Mark \(B_0\) and the vertices of the \(O(k^4)\) representative prisons of Lemma~\ref{lem:representatives}.
Put \(r=2k+5\).
In the rules below, marking a set means keeping
\(r\) arbitrary vertices, or all if fewer. Marking by pattern
on a set means doing this separately for each neighborhood on
that set. Let \(K_0\) be the union of
all marks, including the ones below, and let \(F\) be a minimum
solution of size at most \(k\) on \(G[K_0]\), if one exists.
Call its endpoints touched. If a marked set has an omitted vertex
we may substitute a representative avoiding the at most \(2k\)
touched vertices and four other vertices of a proposed prison.
It remains to preserve the original adjacencies. We prove that every
dense five-set \(Q\) giving a prison in \(G-F\) would also give
one on marked vertices.

\para{Active sets}
We first mark vertices in the active sets. For an active \(J\)
with at most six parts, mark each part.
Otherwise call a part special if some anchor misses it or some
nonanchor in \(S\) has a neighbor in it. All other parts are
ordinary. Each member of \(S\) specifies at most one special part,
by the block property. Mark each special part and also mark
\(N_G(d)\cap J\) for each nonanchor \(d\in S\).
In each ordinary part \(I\) choose \(\min(r,|I|)\) candidates.
Mark all candidates if there are at most \(6r\) in total. Otherwise
call \(J\) large and mark any \(6r\) of the candidates. These rules
use \(O(k^2)\) marks per active set, hence \(O(k^4)\) altogether.

For a large \(J\), no deletion of \(F\) inside \(Q_J\) meets an
ordinary vertex. Indeed at least five ordinary parts have untouched
marks, since each supplies at most \(r\) candidates. Choose four
untouched marks in distinct ordinary parts. Their block in
\(G[K_0]-F\) is exactly \(Q_J\cap K_0\). Every other member sees
at least three of them and an outsider sees at most one already
in \(G\). Restore all internal deletions meeting ordinary vertices.
The block stays complete multipartite, keeping its final partition
on the other vertices and giving ordinary vertices their original
parts, complete to the others. No outsider sees a restored edge.
For outsiders in \(Z\) this follows from the block property for
\(J\) or \(J\) with one anchor, and nonanchors in \(S\) see no
ordinary vertex. No outsider saw a surviving edge of the block
either.
As for sealed sets in Lemma~\ref{lem:prison-active}, restoration is safe, contradicting minimality if any such edge was deleted.

Now suppose \(Q\subseteq Q_J\). A sealed set is impossible by the
restoration argument. In an active set all anchors are marked.
Substitute untouched marks in the same parts, except for ordinary
parts of large sets. In that case two vertices of \(Q\) cannot be
in one ordinary part. Their nonedge would be the only original
nonedge, so a deletion at one of them would be necessary to form
the prison. Hence we can substitute in distinct fresh ordinary
parts avoiding those already used, since five parts with untouched
marks are available. These substitutions preserve adjacencies to
all anchors.

\para{Other dense sets}
We index the remaining marks by the possible intersections of \(Q\) with \(S\).
For \(A\subseteq S\), \(|A|\le4\), put
\[
 W_A=\bigcup_{e\in P\cap\binom A2}W_e,\qquad Z_A=Z\setminus W_A.
\]
We have \(|W_A|=O(k)\). For any \(u,v\in A\cup W_A\) the graph
on \(Z_A\cup\{u,v\}\) is prison-free by the two packings.
For each edge \(uv\) there with \(u,v\in A\cup W_A\), the set
\(U_A(u,v)=N_G(u)\cap N_G(v)\cap Z_A\) is complete multipartite.
Indeed an edge and an isolated vertex in this set would give a
prison on \(uv\), and the absence of this induced triple means
nonadjacency is transitive. An independent set counts as one part.
If there are at least seven parts, closure from a four-clique in
the set places it in a single \(J\). Each of \(u,v\) belongs to
\(J\) if in \(Z\) or is an anchor if in \(S\).

Use \(A=Q\cap S\) in the argument, enumerating all possible indices
when marking. For \(|A|\le1\), closure in \(G[Z\cup A]\) from
a four-clique of \(Q\) puts \(Q\) in some \(Q_J\). The same holds
for two nonadjacent vertices of \(S\), since both see the entire
triangle on \(Q\setminus A\) and anchor the same \(J\). For
\(|A|=5\) all vertices are already marked.

For \(|A|=4\) with a packed edge in \(A\), mark \(Z\) by pattern
on \(A\). There are \(O(|P||S|^2)=O(k^3)\) choices.
For all other four-sets share the following marks. For every
\(uv\in E(G[S])\setminus P\) mark each part of
\(U=N_G(u)\cap N_G(v)\cap Z\) if there are at most six parts.
Indeed \(G[Z\cup A]\) is then prison-free. The unique vertex \(x\)
of \(Q\setminus A\) belongs to a four-clique \(xuvw\) of \(Q\).
Its block contains \(Q\) and all of \(U\), since those vertices
see \(uv\). Members of the same part of \(U\) have identical
adjacencies to \(A\), so the marks suffice. With at least seven
parts all of \(A\) see at least three parts of \(U\), hence
\(Q\subseteq Q_J\) for the corresponding \(J\).

For \(|A|\in\{2,3\}\) enumerate \(D=Q\cap W_A\) and put
\(M=A\cup D\). All of \(M\) is marked. For \(|M|=5\) we are done.
For \(|M|=4\) mark \(Z_A\) by pattern on \(M\). Nonempty \(D\)
requires a packed edge in \(A\), giving \(O(k)\) choices of a
two-set \(A\) with \(O(k^2)\) choices of \(D\), or \(O(k^2)\)
choices of a three-set \(A\) with \(O(k)\) choices of \(D\).

For \(|M|=3\) there are \(O(k^3)\) possible indices. For each
edge \(uv\) of \(M\) with \(U=U_A(u,v)\) of at most six parts,
mark each part of \(U\) by pattern on \(M\). The other two vertices
\(x,y\) of \(Q\) see a common edge \(uv\) of \(M\), since at most
one pair is missing. Thus \(x,y\in U\), and same-part substitutions
preserve their mutual pair and their adjacencies to \(M\).

If \(U\) has at least seven parts, let \(J\) be its set from closure
and \(d\) the third member of \(M\). At least one of \(u,v\) is
an anchor. If \(d\in Z\), both are anchors and \(d\) sees one of
them and a member of \(\{x,y\}\), so belongs to the block with that
anchor. If one of \(u,v\) is in \(Z\), all three \(Z\)-vertices
are in \(J\), and \(d\in S\) sees an edge among them by density,
making it an anchor. In both cases \(Q\subseteq Q_J\).
This leaves \(M\subseteq S\) with \(d\) a nonanchor. The adjacent
anchors \(u,v\) make \(J\) active. At least one of \(x,y\) sees
\(d\). Each that sees \(d\) can use the marks in \(N_G(d)\cap J\),
all in one special part. If one misses \(d\) it lies in another
part by density, and that entire part misses \(d\). Use a same-part
substitute or, for an ordinary part of a large \(J\), a fresh
ordinary part.

Finally let \(M=A=\{a,b\}\) with \(ab\) an edge. If \(U_A(a,b)\)
contains an edge, take the block through that edge and \(ab\) in
\(G[Z_A\cup A]\). Every common neighbor lies in this block,
so the choice of edge is immaterial. If the portion of the block
in \(Z_A\) has at most six parts, mark each part.
Indeed the other three vertices of \(Q\) contain an edge seen by
both \(a,b\), so the block exists and contains \(Q\). Same-part
substitutes preserve adjacency to \(a,b\). With at least seven
parts the restriction lies in some \(J\) by closure, with both
\(a,b\) anchors. This completes the cases.

All pattern sets have size at most four, and the further rules
use \(O(k^4)\) marks. Restriction preserves a solution in one
direction. Conversely \(F\) hits all representatives, hence all
original prisons. A new prison would arise on a dense set, and the
substitutions above would give a prison in \(G[K_0]-F\).
All packings, closures and marking rules take polynomial time.
\end{proof}

For the rest of this subsection write \(G\) for the graph of Lemma~\ref{lem:prison-reduction} and \(N=|V(G)|\).
The next step is to store the active sets and the common neighborhoods of edges of \(G[S]\).
In an active \(J\), call the vertices missed by every anchor \emph{hidden}.
For \(e=ab\in E(G[S])\), split the common neighborhood \(C(a,b)\) into
\[
 U_e=C(a,b)\cap(Z\setminus W_e),\qquad
 V_e=C(a,b)\cap(S\cup W_e).
\]
We describe the neighbors of \(v\in V_e\) in \(U_e\) by a reference set and at most \(4k\) exceptions.
The reference set is \(\varnothing\), \(U_e\) or \(U_e\) minus one whole part.

\begin{lemma}[Compact Representation of Common Neighborhoods]\label{lem:prison-storage}
In polynomial time we can store the following information in \(O(kN+k^4)\) words.
\begin{enumerate}
\item For each active \(J\), we store the part sizes, anchors and part labels of its vertices, omitting the labels of hidden vertices if there are more than \(2k+5\) of them.
No minimum solution deletes an edge of \(G[J]\) incident with such an omitted vertex.
\item For every \(e\in E(G[S])\), \(U_e\) is complete multipartite.
We can test membership, retrieve part labels and sizes in \(U_e\), and list \(V_e\).
\item For each \(v\in V_e\) we store the description above or mark it unavailable.
In any solution preserving \(e\), the description is available for every \(v\in V_e\) that remains a common neighbor.
If the final common neighborhood contains an edge, it is also available for every \(v\in V_e\) retaining exactly one endpoint of \(e\) as a neighbor.
\end{enumerate}
\end{lemma}

\begin{proof}
The two packings remain maximal since every packed vertex was marked.
Recompute the blocks, active sets and representatives in this graph.
Store \(S,P,W_e\), the representatives and adjacency on \(S\times V(G)\) and \(B_0\times B_0\).

\para{Hidden vertices}
By Lemmas~\ref{lem:prison-blocks} and~\ref{lem:prison-active}, in an active \(J\) the vertices missed by every anchor, if any,
form one part, called hidden. This requires at least four parts.
If there are more than \(2k+5\) hidden vertices, a minimum solution
never deletes an edge inside \(J\) incident with one of them.
To prove this restore all such edges. In a new prison using a
restored edge \(hx\) with \(h\) hidden, every neighbor of \(h\)
in the prison lies in \(J\). Indeed the neighborhood of any vertex
of a prison is connected. Along a path in that neighborhood starting
at \(x\), each next vertex sees an edge of \(J\) incident with \(h\).
No outsider in \(Z\) sees that edge and any vertex in \(S\) seeing
it would be an anchor seeing \(h\). Each nonneighbor of \(h\) in
the prison sees two adjacent neighbors of \(h\), so belongs to \(J\)
or is an anchor. The prison thus lies in \(Q_J\). Replacing its
hidden vertices by unused untouched hidden vertices gives the same
prison before restoration, a contradiction.

Store such a large hidden part only by size. For all other vertices
of \(J\) record their names and part labels. Visible vertices cost
\(O(kN)\) words, charging each occurrence to an edge \(ax\) with
anchor \(a\) seeing \(x\), unique to \(J\). Small hidden parts
cost \(O(k^3)\) words. Record the anchors and their missed parts,
part sizes and, for each \(J\), the numbers of parts of each size
with sizes capped at five. For three-part \(J\), record also the
numbers of neighbors and nonneighbors in each part for every
\(b\in S\).

\para{Common neighborhoods}
For each \(e=ab\in E(G[S])\), Lemma~\ref{lem:prison-packing} implies that \(U_e\) is complete multipartite, since an edge and an isolated vertex in \(U_e\) would induce a prison with \(a,b\).
Store the size and number of parts of \(U_e\) and the list of \(O(k)\) members of \(V_e\).
Membership in \(U_e\) follows from the existing tables.
For \(e\in P\) store all part labels and sizes in \(U_e\), in
\(O(kN)\) words. For other edges an independent \(U_e\) needs
no further labels.

Suppose \(e\notin P\) and \(U_e\) contains an edge. In the
prison-free graph on \(Z\cup\{a,b\}\) the block through \(ab\)
and that edge contains all common neighbors in \(Z\). Its portion
\(D\) in \(Z\) is determined by \(a,x\) for any \(x\in U_e\).
Indeed every vertex of \(Z\) seeing \(ax\) is in the block and
there is at least one, giving an edge at \(x\) shared by any two
choices of \(D\). If \(D\) has at least three parts, closure from
this edge inside \(Z\) recovers it. A bipartite \(D\) cannot share
this edge with a three-part or larger set, since no triangle in
\(Z\) contains that edge. In the bipartite case \(a,b\) are universal
on \(D\), the side opposite \(x\) consists precisely of the vertices
of \(Z\) seeing \(ax\), and any vertex of that side recovers the
other in the same way. Since \(U_e\) consists of whole parts of
\(D\), consistent part labels and sizes indexed by \(a,x\) suffice
in \(O(kN)\) words.

\para{Exceptions}
For each \(v\in V_e\), put \(U=U_e\) and try all permitted reference sets.
Store the exceptions and the label and size of any excluded part.
If no reference set gives at most \(4k\) exceptions, mark the description unavailable.
Store a sample of \(5k+1\) vertices of \(U\), or all if fewer. This takes \(O(k^4)\)
words over all \(e,v\).

To see when these descriptions suffice, fix a surviving \(e\) and
let \(U^*,V^*\) denote its remaining common neighbors in \(U_e,V_e\).
In any prison-free answer the common neighborhood is complete
multipartite. At most \(k\) members of \(U\) are lost and the
remaining original parts can only merge. At most \(2k\) vertices
are in nontrivial mergers since each loses an edge.
A vertex \(v\in V^*\) is adjacent to all of \(U^*\) or misses just
one merged class. In the latter case take as reference \(U\) minus
one constituent part. Outside the lost vertices and nontrivial
mergers this fits the final row. With at most \(k\) deletions at
\(v\), its original row differs in at most \(k+2k+k=4k\)
positions. Consequently every \(v\in V^*\) has an available
description. If the final
common neighborhood contains an edge, it is connected. A vertex
seeing just one endpoint of \(e\) must see all or none of this
neighborhood, since distinguishing an adjacent pair gives a prison.
Thus a member of \(V_e\) retaining exactly one endpoint also has
a description in this case.
\end{proof}

We now combine the order reduction of Lemma~\ref{lem:prison-reduction} with the neighborhood representation of Lemma~\ref{lem:prison-storage}. After checking that the proposed deletions hit every representative input prison, we rule out new prisons by examining the common neighborhoods of surviving edges of \(G[S]\) and searching the active sets for prisons whose four-cliques meet \(S\) at most once.

\begin{lemma}[Compact Verification for Prison Deletion]\label{lem:prison-deletion-test}
For prison deletion, polynomial-time preprocessing gives an equivalent test with \(O(k^5L)\) stored bits and \(\widetilde O(k^4)\) ordinary steps.
It satisfies Lemma~\ref{lem:matrices} with \(d=5\) and \(B=k^5L\).
\end{lemma}

\begin{proof}
Apply Lemmas~\ref{lem:prison-packing},~\ref{lem:prison-reduction} and~\ref{lem:prison-storage}.
Call the endpoints of the proposed deletion set \(F\) touched.
For a surviving edge \(e\) in \(G[S]\), write \(U^*,V^*\) for the remaining common neighbors in \(U_e,V_e\), respectively.

\para{Checking deletions}
Guess at most \(k\) distinct edges \(F\) and require hits on the
\(O(k^4)\) representatives. For each edge in the explicit adjacency
tables or the representatives, store a flag forbidding the two
kinds of deletions excluded by restoration, inside sealed extensions
and at large hidden parts within \(J\). Each other deletion \(xy\)
has \(x,y\in Z\). Require one of the following witnesses.
\begin{enumerate}
\item The two vertices are explicitly stored in different parts
of an active \(J\).
\item For some surviving \(e\in E(G[S])\), both are original common
neighbors of \(e\). Check their adjacency by part labels in \(U_e\),
an available description for a vertex in \(V_e\), or the explicit
table on \(B_0\).
\end{enumerate}
These certify actual edges. The first cannot witness a forbidden
deletion by edge-disjointness of the sets \(J\). In the second,
both endpoints of \(e\) see \(xy\). This is impossible in a sealed
extension since its anchors are independent and no outsider sees an
edge. It is also impossible at a hidden vertex since seeing that
edge would make each endpoint an anchor.

A minimum solution supplies the witnesses. Restoring an unlisted
deletion \(xy\) must produce a prison, necessarily on a dense set
since all representatives are still hit. If \(x,y\) lie in its
four-clique, that clique either meets \(S\) at most once, identifying
an active \(J\) by closure, or has a surviving edge of \(G[S]\)
with both \(x,y\) retaining their links. Otherwise let \(x\) be
the fifth vertex, with neighbors \(y,z\) in the restored four-clique.
It originally saw another member \(p\). The original four-clique
\(x,y,z,p\) identifies an active \(J\) unless \(z,p\in S\).
In these closure cases both \(x,y\) are stored, by the restoration
rules. In the last case \(zp\) survives, \(y\) retains both links
and \(x\) retains exactly one. The opposite edge of the restored
four-clique survives in the common neighborhood of \(zp\). Hence
any necessary description in the second witness is available.

\para{Edges within \(S\)}
We next test the common neighborhood of each surviving edge of \(G[S]\).
For each such \(e=ab\) compute the losses from
\(U_e,V_e\) by scanning \(F\). In \(U^*\) merge the remaining
original parts along the deletions between them, taking connected
components on part labels. Check that the number of deletions
inside \(U^*\) equals
\[
 \sum_{\text{merged classes }D}\;
 \sum_{\{I,I'\}\in\binom D2}|I|\,|I'|,
\]
where \(I,I'\) are the remaining original parts. All deletions
are within merged classes, so equality certifies every required
missing edge. Only \(O(k)\) part labels have changed size or merged.
Update the number of nonempty parts from the stored total, using
only these labels.

For each \(v\in V^*\) require a description and count its final
nonneighbors in \(U^*\) by adjusting the reference for exceptions,
losses and deletions. If the count is positive find one part
containing a nonneighbor. For the empty reference use the stored
sample, since at most \(4k\) exceptions and \(k\) losses can prevent
a choice. For a full reference scan the adjustments. For a reference
missing one part, first test that part's adjusted count, then scan
the adjustments outside it. Require both the size of the merged
class found and its nonneighbor count to equal the total nonneighbor
count. These counts use only \(O(k)\) changed labels and adjustments,
hence \(\widetilde O(k)\) steps per vertex. Give \(v\) that class
label, or mark it universal to \(U^*\) if the total is zero.

Among the universal vertices take components of the nonedge graph
and give each a fresh label. Check every pair of \(V^*\) for
adjacency exactly when labels differ. This tests complete
multipartiteness of the whole final neighborhood in
\(\widetilde O(k^2)\) steps.

If this neighborhood contains an edge, inspect each touched vertex
\(y\ne a,b\) outside it. When \(y\) sees just one endpoint and
either belongs to \(S\) or originally saw both, require all or no
neighbors in the final neighborhood. Count its neighbors in \(U^*\)
using its part in \(U_e\), an available description in \(V_e\), or
a stored original total for \(y\in S\), adjusting for losses and
deletions. Scan \(V^*\) directly.

When \(y\in S\) sees neither endpoint, require its remaining neighbors
there to be independent, since an adjacent pair would give a prison.
For each \(e,y\) store a sample of \(2k+1\) original neighbors
in \(U_e\), or all if fewer. Store their total number and a
description of the count in any named part. For at
most three parts give counts explicitly. Otherwise the block property
in \(G[U_e\cup\{y\}]\) gives all parts, all but one, or a subset
of one. The sample finds a surviving neighbor if any, since at most
\(k\) common neighbors are lost and at most \(k\) edges at \(y\)
deleted. Compare the adjusted count in its merged class with the
adjusted total and check that neighbors in \(V^*\) have that same
label, using the first label there if none survives in \(U^*\).
These tables use \(O(k^4)\) words. Each outsider costs
\(\widetilde O(k)\) steps, so the tests over all surviving edges
take \(\widetilde O(k^4)\) steps.

\para{Dense sets}
It remains to test every dense five-set with an original four-clique meeting
\(S\) at most once. With at most one vertex of \(S\) the set lies
in a single \(Q_J\) by closure. With two vertices \(a,b\in S\)
we can order them so that \(a\) sees an original triangle in \(J\)
and \(b\) sees at least two vertices of that triangle. This makes
\(a\) an anchor, and \(b\) is an anchor unless \(J\) has three
parts. Only active sets matter by the sealed rule and the outsider
property. The three positions in \(J\) in the second case occupy
distinct parts.

Enumerate a deletion on the five-set. For the remaining positions
try vertices in \(S\), touched explicitly stored vertices in \(J\)
and unspecified untouched members of \(J\), respecting the cases
above. For fixed \(J\) and fixed roles in \(S\), remove touched
explicit members from the part sizes and size counts once in
\(\widetilde O(k)\) steps. Large hidden parts may be counted as
untouched, since no internal deletion meets them and no anchor
sees them. For a nonanchor \(b\) in the three-part case update
also the neighbor and nonneighbor counts per part.

Each assignment now needs only constantly many lookups. Enumerate
the possible equalities between the parts of unspecified vertices
and with named parts, including parts missed by anchors. Check capacities
in named parts and temporarily subtract them from the size counts.
For the remaining demands on at most five positions try each
possible size category, checking that enough distinct parts exist.
In the three-part case with a nonanchor use its two counts per
part, since the positions occupy distinct parts. Test specified
pairs by their actual adjacencies and \(F\). Thus every realized
assignment gives a genuine five-set and we can reject precisely
when one induces a prison.

We bound the number of trials per deletion.
\begin{itemize}
\item With at most one vertex in \(S\), the deletion determines
at most one \(J\) by edge-disjointness or the anchor incidence
property. A scan of \(O(k^2)\) sets and \(O(k^3)\) assignments
suffice.
\item With two vertices in \(S\), a deletion inside \(Z\) determines
\(J\) and leaves \(O(k^2)\) choices of \(a,b\) and \(O(k)\) choices
for the last position. A deletion from \(S\) to \(Z\) leaves
\(O(k)\) choices of the other vertex of \(S\). Then \(a\) and the
\(Z\)-endpoint determine \(J\), leaving \(O(k^2)\) choices.
\item For a deletion \(ab\) inside \(S\), at most \(14k+1\) sets
\(J\) per ordering qualify by Lemma~\ref{lem:prison-active}.
Indeed \(a\) is an anchor and
\(a,b\) both see an edge of the original triangle in \(J\).
Store the qualifying sets for each ordered edge in preprocessing.
If \(t_J\) touched members of \(J\)
originally see \(a\), then \(\sum_J t_J\le2k\) by the anchor
incidence property. All three positions must see \(a\), so the
number of assignments is \(O(\sum_J(1+t_J)^3)=O(k^3)\).
\end{itemize}
Including all adjustments, this takes \(\widetilde O(k^4)\) steps
over the deletions.

\para{Correctness}
Every minimum solution passes all the tests. Conversely suppose a prison
remains with four-clique \(D\) and fifth vertex \(y\). Its five-set
was dense, so \(y\) lost a link and is touched. By the last test
\(|D\cap S|\ge2\). If \(y\) sees two members of \(D\cap S\),
their common neighborhood contains an edge and an isolated vertex
on the other three vertices, violating multipartiteness.
If it sees just one, take that member and a missed member of
\(D\cap S\). It distinguishes the other two adjacent vertices of
\(D\). The outsider test rejects if \(y\in S\) or a missed member
can be chosen among its original neighbors. Otherwise density
forces \(|D\cap S|=2\) and \(y\) originally saw both members of
\(D\cap Z\), giving an original four-clique meeting \(S\) once.
Finally if \(y\) misses all of \(D\cap S\), its two neighbors
in \(Z\) are adjacent. This violates the independence test for
\(y\in S\), and otherwise an original link to \(S\) again gives
a tested four-clique. This proves equivalence.
The storage is \(O(kN+k^4)=O(k^5)\) words, hence \(O(k^5L)\) bits, and all tests together take \(\widetilde O(k^4)\) steps.
\end{proof}

\subsection{Linear Vertex Kernels for the Paw via Component Structure}\label{sec:paw}

For the paw, we aim for a verifier with \(B=k^2\) in Lemma~\ref{lem:matrices}, which will yield a linear vertex kernel. Rather than checking individual induced paws, we exploit the fact that a paw-free graph has a particularly simple structure within each connected component. The main difficulty is to identify the vertices that can belong to a component containing a triangle after the changes.

We call a vertex of a paw-free graph \emph{active} if its component contains a triangle, and \emph{inactive} otherwise. The following characterization, due to Olariu~\cite{Olariu88}, allows us to verify the two types of components separately.

\begin{lemma}[Paw-Free Component Structure]\label{lem:paw-components}
A graph is paw-free if and only if each component is triangle-free or complete multipartite.
No minimum solution to paw editing inserts an edge between vertices that are inactive in the resulting graph.
\end{lemma}

\begin{proof}
In a paw-free graph, extend a triangle to a maximal induced complete multipartite subgraph \(C\).
Suppose \(v\notin C\) has a neighbor in \(C\). If it misses two entire
parts, a vertex from each of them and this neighbor form a triangle
to which \(v\) is pendant. Thus \(v\) sees at least two parts.
If it sees one part only partially, a neighbor there and one in a
second part form a triangle with \(v\), and a missed vertex of the
first part completes a paw. Hence \(v\) can be added to the part it
misses, or as a new part if it sees all of \(C\), contradicting
maximality. Conversely, both complete multipartite graphs and triangle-free graphs are paw-free.
Undoing an insertion between two inactive vertices preserves triangle-freeness on the inactive side and leaves all active components unchanged.
This proves the second assertion.
\end{proof}

Our construction proceeds in five stages. We first reduce the input to \(O(k^2)\) vertices and then find an approximate solution that provides an initial classification into active and inactive vertices. The classification may differ from that of an optimum, so we next locate a region containing all potentially active vertices. This allows us to retain the relevant graph and represent it using \(\widetilde O(k^{3/2})\) bits apart from a dense matrix on \(O(k)\) vertices. Finally, we use this representation and matrix constraints to verify the complete multipartite components and the absence of triangles among the inactive vertices.

\subsubsection{Order Reduction via Forced Inactivity}

We first exploit Lemma~\ref{lem:paw-components} to identify vertices that must remain inactive. A minimum-cut computation then allows us to discard vertices while preserving an optimum whenever the instance admits a solution.

\begin{lemma}[Quadratic Order Reduction for Paw Deletion and Editing]\label{lem:paw-order}
For paw deletion and editing we can decide the instance or reduce it
in polynomial time to \(O(k^2)\) vertices without increasing \(k\).
\end{lemma}

\begin{proof}
Use \(k\) for the remaining parameter. Discard paw-free components,
which can be restored unchanged. Put \(a=2k+1\) and \(q=2k+2a\).
Trim each class of false twins to \(a\) members. In any solution on the restriction
one retained member is untouched. Restoring the others as its false
twins is safe since the paw has no false twins.

Greedily pack induced paws sharing no pair, including nonedges.
Reject above \(k\) paws. Let \(S\) and \(P\) be the unions of their
vertex sets and pair sets, respectively. Then \(|S|\le4k\),
\(|P|\le6k\), and every paw contains a pair in \(P\). Thus \(G-S\)
is paw-free even with any one vertex of \(S\) restored. Write \(B\)
for the union of its triangle-free components and \(D\) for the
remaining vertices of \(G-S\).

A vertex with more than \(q\) neighbors in \(B\) cannot be active
in a solution. Otherwise more than \(2a\) untouched neighbors in
\(B\) lie in its component, in at most two parts by triangle-freeness.
More than \(a\) are then false twins already in \(G\). Hence an edge
with more than \(q\) common neighbors in \(B\) must be deleted, since
an untouched common neighbor would otherwise force activity. Delete
the edge and decrease \(k\) by one. In editing, a later reversal can
be cancelled when lifting the solution.

For a component \(C\) of \(G[D]\), let \(S_C\) be its nonempty
neighborhood in \(S\). Restoring \(s\in S_C\) alone shows that it
sees all of \(C\) except possibly one whole part and has no neighbor
in another component of \(G-S\). Indeed such a neighbor would be in
the same multipartite component and miss all of \(C\). The \(S_C\)
are disjoint and each part of \(C\) consists of at most \(a\) false
twins in \(G\). Call parts seen by all of \(S_C\) ordinary. If they
contain more than \(4a+2k\) vertices in total, remove one ordinary
part. A paw created by restoration contains just one restored vertex.
Avoiding its part, the at most three other parts represented on the
paw and all changed endpoints leaves an untouched ordinary vertex
to replace it, a contradiction.

Restart after each reduction. The order or parameter decreases,
and we may assume \(k<|E(G)|\), so this takes polynomial time.
At termination \(|D|\le\sum_C(a|S_C|+4a+2k)=O(k^2)\).

Let \(Z\) consist of the vertices of \(B\) on triangles of \(G\), and
put \(R_0=\{s\in S:|N_G(s)\cap B|\le q\}\).
If \(s\in S\) lies on a triangle with two vertices of \(B\), its
component in \(G[B\cup\{s\}]\) is complete multipartite and loses all
triangles upon removal of \(s\). It has three parts, one equal to
\(\{s\}\). Each other part has size at most \(q\) by the common
neighbor rule applied to an edge from \(s\) to the opposite part.
Count all these neighbors and all \(B\)-neighbors of \(R_0\), at
most \(2q|S|\) vertices.

Any uncounted \(x\in Z\) forms a triangle with \(s,t\in S\).
There is a neighbor \(y\) of \(s\) in \(B\) missing \(t\), since
\(s\notin R_0\) and \(st\) has at most \(q\) common neighbors there.
Also \(xy\) is absent, or \(sxy\) would have been counted.
Consequently \(stxy\) induces a paw and \(st\) is its only possible
pair in \(P\). This gives \(|Z|\le 2q|S|+q|P|=O(k^2)\).

\para{Bounding the active set}
We use a minimum cut to find a set containing all active vertices
of \(B\) in some minimum solution, if a solution exists.
Write \(e(A,C)\) for the number of edges between disjoint sets.
Choose \(U\subseteq B\) minimizing
\[
 f(U)=e(R_0,B\setminus U)+e(U,B\setminus U)+\tfrac12|U\setminus Z|.
\]
Give each \(x\in B\) a source arc of capacity \(2|N_G(x)\cap R_0|\),
each edge in \(B\) two opposite arcs of capacity two, and each
\(x\in B\setminus Z\) a unit sink arc. The cut with \(U\) on the
source side has capacity \(2f(U)\). Since \(f(U)\le f(\varnothing)
\le q|R_0|\), both \(|U|\) and \(e(R_0\cup U,B\setminus U)\)
are \(O(k^2)\).

Among minimum solutions of cost at most \(k\), minimize the number
of active vertices. Let \(X\) be the active vertices in \(B\).
Every \(x\in X\setminus Z\) is incident with an insertion. Otherwise
its final neighbors were independent in the input. Undoing all
insertions among them leaves its component complete bipartite between
its part and its neighborhood, saving at least one change.
For nonempty \(Y\subseteq X\), restore the original graph on \(Y\)
and its original links to \(B\setminus X\), removing all other links
from \(Y\). Active components only lose vertices, and any triangle
through \(Y\) would lie in \(G[B]\) since the inactive side has no
insertions. We recover the deleted links to \(B\setminus X\) and at
least \(|Y\setminus Z|/2\) insertions. New costs arise only on edges
to other active vertices, which in \(S\) belong to \(R_0\).
By the tie breaking,
\[
 e(Y,B\setminus X)+\tfrac12|Y\setminus Z|
 < e(Y,X\setminus Y)+e(Y,R_0).
\]
For \(Y=X\setminus U\ne\varnothing\) the difference
\(f(U\cup X)-f(U)\) equals
\(e(Y,B\setminus(U\cup X))+\tfrac12|Y\setminus Z|-e(Y,U)-e(Y,R_0)<0\).
Thus \(X\subseteq U\).

\para{Retaining vertices}
We now restrict the graph while preserving the minimum cut.
Keep \(S\cup D\cup U\cup Z\) and all neighbors of \(R_0\cup U\)
in \(B\setminus U\). For each \(s\in S\setminus R_0\) keep \(q+1\)
neighbors in \(B\), with union \(W\). Whenever two vertices of \(W\)
have different open neighborhoods but agree on the retained set, keep
a distinguishing vertex. Each step increases the number of distinct
restricted rows of \(W\), so at most \(|W|\) steps suffice. At most
\(a\) members of \(W\) can now be false twins in any enlargement.
The argument excluding activity of \(S\setminus R_0\) still applies.

Take an integral maximum flow minimizing total arc flow, using unit
arc costs. Keep every used vertex. Each used \(x\in B\setminus Z\)
saturates its sink arc, since there are no flow cycles and otherwise
a unit path through \(x\) could end there at smaller cost. At most
\(2q|R_0|\) used vertices lie outside \(Z\) in \(B\).
The retained graph has order \(O(k^2)\). On restricting the network,
the flow remains feasible and the cut capacity cannot increase, so
\(U\) remains a minimizer. The preceding argument applies with the
same \(R_0,Z\), since \(Z\) still contains all vertices of \(B\)
on input triangles. Thus a minimum solution of minimum activity on
the restriction has active vertices only in \(D\cup R_0\cup U\).
They have no omitted neighbor. Restoring the omitted vertices creates
no inactive triangle either, since they were off all original triangles
and there are no inactive insertions. The reverse implication follows
by restriction.
\end{proof}

\subsubsection{LP-Based Approximation of Component Types}

Apply Lemma~\ref{lem:paw-order} and again discard paw-free components.
Write \(n=|V(G)|=O(k^2)\).
We now construct an approximate paw-free graph that separates the input vertices into two sets according to the types of components in Lemma~\ref{lem:paw-components}. This initial separation will guide the subsequent preprocessing; it need not coincide with the separation in an optimum.

\begin{lemma}[Linear-Cost Paw-Free Approximation]\label{lem:paw-approx}
In polynomial time we can reject or construct a graph \(A\) differing
from \(G\) in \(O(k)\) pairs. It has a triangle-free part \(T\) and
a union \(D\) of complete multipartite components with at least three
parts each, with no edges between \(T\) and \(D\).
The number of components in \(A[D]\) is \(O(k)\).
\end{lemma}

\begin{proof}
We allow both kinds of changes in the approximation, even for deletion.
When checking the solution, we allow only the prescribed type of modification.
Use variables in \([0,1]\) for activity \(x_u\), changes \(m_{uv}\)
with \(\sum_{\{u,v\}}m_{uv}\le k\), and two semimetrics \(d,p\)
(symmetric, with zero diagonal and triangle inequalities). In a
solution, \(d\) is zero within each active component and within the
inactive set, and one elsewhere. The zero classes of \(p\) refine
active components into parts and keep the inactive set together.
Impose in both orders
\[
 \begin{aligned}
 uv\in E(G)&\ \Longrightarrow\
 d_{uv}\le m_{uv},\quad |x_u-x_v|\le m_{uv},\quad p_{uv}\ge x_u-m_{uv},\\
 uv\notin E(G)&\ \Longrightarrow\ p_{uv}\le d_{uv}+m_{uv}.
 \end{aligned}
\]
For each input triangle \(uvw\) impose \(m_{uv}+m_{vw}+m_{wu}\ge1-x_u\)
at each vertex. These constraints hold in the integral interpretation.
Solve the linear program, rejecting on infeasibility.

Choose a threshold in \([1/2,3/4]\) cutting at most \(4k\) edges
between high and low values of \(x\). This follows by averaging and
trying the intervals between successive values. Delete these edges.
On the low side remove edges with \(m_{uv}\ge1/12\), destroying
all triangles at cost at most \(12k\).

We partition the high side into sets of \(d\)-diameter at most
\(1/10\) with \(O(k)\) crossing edges. Call a pair costly if
\(m_{uv}\ge\rho=1/200\). On the remaining high vertices let \(F\)
consist of the original edges that are not costly, with degrees
\(d_u\). If \(F\) is empty take singletons. Otherwise each edge
\(uv\in F\), ordered by vertex number, offers the closed \(d\)-ball
of radius \(1/20\) about \(u\). A choice removes the ball and
every pair meeting it.

If \(wz\in F\) crosses this ball, all distances between the two
edges lie in \([1/20-2\rho,1/20+2\rho]\). Thus they are disjoint.
A cross pair that is not costly must be a nonedge with \(p\)-distance
at most \(1/20+3\rho\). No vertex has two such cross pairs, as the
opposite edge has \(p\)-distance at least \(1/2-\rho\). The costly
cross pairs contain a perfect matching, say \(uw,vz\) after renaming.
Charge \(uw\) the amount \(\sqrt{d_vd_z/(d_ud_w)}\) and \(vz\)
its reciprocal. Their sum is at least two, so these charges cover
the crossing. For a fixed costly pair
\(uw\) of positive degrees, the sum over all choices is at most
\[
 2\frac{\sum_{v\in N_F(u)}\sqrt{d_v}}{\sqrt{d_u}}\,
   \frac{\sum_{z\in N_F(w)}\sqrt{d_z}}{\sqrt{d_w}}
 \le 2\sqrt{A_uA_w}\le A_u+A_w,\qquad
 A_u=\sum_{v\in N_F(u)}d_v .
\]
The factor two allows either edge to define the ball. At least
\(A_u/2\) choices remove \(u\), since any edge incident with a
neighbor of \(u\) has its center within \(2\rho\) of \(u\).
The same holds for \(w\), so the charge is at most four times the
number of choices removing the pair. Hence some choice cuts at most
four times as many edges of \(F\) as the number of costly pairs it
removes. Find one by enumeration and repeat. Each costly pair is
removed once, giving the crossing bound even counting the costly
edges themselves.

Inside each set, a triple spanning only \(uv\) satisfies
\(1/2-m_{uv}\le p_{uv}\le p_{uw}+p_{wv}\le1/5+m_{uw}+m_{wv}\),
so its \(m\)-mass is at least \(3/10\). Form a part from a pivot and
all its remaining nonneighbors. Delete internal edges and insert
missing pairs to the rest of the set. This costs exactly the number
of such triples containing the pivot. Summing over possible pivots
counts each triple three times. The sum of the masses removed by the
choices counts the mass of each triple at least once. Indeed, for
each pair of a triple the opposite pivot removes at least one endpoint,
and the pivot and pair specify the triple. Some pivot thus costs at
most ten times the removed mass. Repeating with such pivots costs
at most \(10k\). Move sets with fewer than three parts to \(T\).

Let \(S\) be the set of endpoints of the \(O(k)\) differences between \(A\) and \(G\).
Every component of \(A[D]\) meets \(S\), since otherwise we would have discarded it as a paw-free component of \(G\).
Thus \(A[D]\) has \(O(k)\) components.
\end{proof}

\subsubsection{Locating Potentially Active Vertices}

Let \(A,T,D\) be as in Lemma~\ref{lem:paw-approx} and let \(S\) be the set of endpoints of the differences between \(A\) and \(G\).
We use the part of \(G[T]\) that the approximation keeps.
Put
\[
 H_0=G[T]\cap A[T],\qquad E_0=E(G[T])\setminus E(H_0),\qquad
 b_u=d_G(u)-d_{H_0}(u)\quad(u\in T).
\]
For \(uv\in E_0\) call \(C_{uv}=N_{H_0}(u)\cap N_{H_0}(v)\) its set of tips.
We write \(uv\in H_0\) for \(uv\in E(H_0)\).

The next lemma uses the structure of the triangle-free graph \(H_0\) to constrain the changes from the approximate separation. It identifies a region \(U\) containing every vertex of \(T\) that can be active in an optimum of cost at most \(k\), as well as a small exceptional set \(Z\). A further bound on a set \(W\) of pairs intersecting the induced four-vertex paths in a prescribed way will allow us to represent the neighborhoods in \(H_0[U]\) compactly.

\begin{lemma}[Localization of Potentially Active Vertices]\label{lem:paw-locate}
Put \(M=k^{3/2}L\). In polynomial time we can reject or find
\(U,Z\subseteq T\) and \(W\subseteq\binom U2\) such that
\(S\cap T\subseteq Z\), \(|Z|=O(k)\), \(|W|=O(M)\), and only
\(O(M)\) edges of \(H_0\) cross \(U\).
The following properties hold.
\begin{enumerate}
\item For every induced path \(a,b,c,d\) in \(H_0[U]\), either \(W\) contains at least one of \(ab,bc,cd,ad\) or both \(ac,bd\in W\).
\item In every optimum of cost at most \(k\), all active vertices of \(T\) lie in \(U\), and no vertex of \(T\setminus(U\cup Z)\) loses an \(H_0\)-edge to another inactive vertex.
\end{enumerate}
\end{lemma}

\begin{proof}
The graph \(H_0\) is triangle-free since it is a subgraph of \(A[T]\).
Each pair counted in \(E_0\) or by some \(b_u\) is a difference between \(G\) and \(A\) and contributes to at most two degrees.
Hence \(|E_0|+|S|+\sum_{u\in T} b_u=O(k)\).

\para{A relaxation}
We formulate a linear relaxation of the conditions satisfied by every optimum of cost at most \(k\). Unless otherwise specified, the variables lie in \([0,1]\). Let \(x_u\) indicate activity
in \(T\), and \(p_{uv}\) joint activity on \(uv\in H_0\), with
\(x_u+x_v-1\le p_{uv}\le\min(x_u,x_v)\). On pairs of \(T\), let
\(d_{uv}\le\min(x_u,x_v)\) indicate joint activity with final
adjacency different from \(H_0\). Put
\[
 P_{uv}=d_{uv}+
 \begin{cases}x_u+x_v-2p_{uv}&uv\in H_0,\\0&uv\notin H_0.\end{cases}
\]
For every induced path \(a,b,c,d\) of \(H_0\), every vertex \(z\)
on it and \(q\in\{ac,bd\}\), require
\[
 P_{ab}+P_{bc}+P_{cd}+P_{ad}+P_q\ge x_z .
\]
Indeed a path with both statuses has a crossing edge. If all are
active and the first four pairs are unchanged, \(a,d\) are in the
same part, forcing both chords.

Let \(h_e\) indicate survival of \(e\in E_0\) with inactive endpoints,
\(\ell_{tu}\) deletion of \(tu\in H_0\) between inactive vertices,
and \(j_t\) inactivity with at least one such deletion at \(t\in T\setminus S\).
Impose \(x_t+j_t\le1\), \(\sum_{tu\in H_0}\ell_{tu}\le k\) and,
for \(uv\in E_0\),
\[
 \begin{aligned}
 h_{uv}&\le x_t+j_t &&(t\in C_{uv}\setminus S),\\
 h_{uv}&\le x_t+\ell_{tu}+\ell_{tv} &&(t\in C_{uv}),\\
 \sum_{t\in C_{uv}\setminus S}(h_{uv}-x_t)_+
 &\le (d_{E_0}(u)+d_{E_0}(v))h_{uv}.
 \end{aligned}
\]
Use a nonnegative variable at least the argument for each positive
part. To see the last inequality, suppose \(uv\) survives inactive.
Each inactive tip loses a link to \(u\) or \(v\). Restore all lost
links from such tips outside \(S\) to \(u\), deleting all surviving
inactive edges of \(E_0\) at \(u\). Both edges at the tip of a new
triangle would belong to \(H_0\), since the tip lies outside \(S\)
and the inactive side has no additions. As \(H_0\) is triangle-free,
its third edge would be one of the deleted edges of \(E_0\).
Optimality bounds the restored links
by \(d_{E_0}(u)\). Apply the same argument at \(v\).

\para{Releasing active vertices}
The next inequality accounts for the cost of making active vertices
inactive. Take arbitrary nonnegative weights \(w_t\) on \(T\), \(z_e\) on
\(E_0\), and \(a_{tu}\) on both orientations of \(H_0\), with
\(z_{uv}+a_{tu}+a_{tv}\ge w_t\) for \(uv\in E_0,\ t\in C_{uv}\).
Require
\begin{equation}\label{eq:paw-release}
\begin{aligned}
 &\sum_{uv\in H_0}
 [(x_u-p_{uv})w_u+(x_v-p_{uv})w_v-p_{uv}|w_u-w_v|]
 +\sum_{uv\in\binom T2}d_{uv}\min(w_u,w_v)\\
 &\hspace{20mm}\le
 2\sum_{u\in T}b_ux_uw_u+3\sum_{e\in E_0}h_ez_e
 +3\sum_{(t,u)}x_ta_{tu}.
\end{aligned}
\end{equation}
For \(s>0\) release all active \(t\in T\) with \(w_t\ge s\).
Restore \(H_0\) among them and between them and the previously
inactive vertices of \(T\), removing their other incident edges.
The remaining active components only lose vertices. Relative to
\(H_0\) we save the cuts to inactive vertices and the internal
differences, paying at most for edges to unreleased active vertices.
Comparing costs relative to \(G\) instead costs at most two per
incident edge of \(E_0\). Removing links to \(D\) costs at most one
per original link. These costs fit the first term on the right
after integration over \(s\).

A new inactive triangle must use a single released tip \(t\) and
a surviving inactive edge \(uv\in E_0\). Delete such edges with
\(3z_{uv}\ge s\), and omit a restored link \(tu\) from a released
vertex to a previously inactive vertex if \(3a_{tu}\ge s\).
The weight constraint ensures that one of these actions blocks the
triangle. Each directed pair costs at most once at this level,
regardless of how many triangles it blocks. This is feasible also
for deletion since \(H_0\subseteq G\). Optimality and integration
give~\eqref{eq:paw-release}, since two active vertices are separated
for length \(|w_u-w_v|\) and released together for length
\(\min(w_u,w_v)\).

For nonnegative \(w_t\) on \(T\setminus S\) and \(z_e\) on \(E_0\)
with \(z_e\ge w_t\) for \(t\in C_e\setminus S\), require
\begin{equation}\label{eq:paw-restore}
 \tfrac12\sum_{t\in T\setminus S}j_tw_t\le\sum_{e\in E_0}h_ez_e .
\end{equation}
For each \(s>0\) restore the deleted inactive \(H_0\)-edges incident
with any \(t\) satisfying \(j_t=1\) and \(w_t\ge s\). Each such
vertex saves at least one deletion, and each saving is counted
at most twice. A new triangle through a restored edge has both links at its tip
in \(H_0\), so deleting surviving inactive \(e\) with \(z_e\ge s\)
suffices. Integrate as before.

Both universal inequalities have polynomial linear formulations.
By homogeneity restrict weights to \([0,1]\) and maximize left minus
right over the weights. Replace absolute values by variables above
both signed differences and minima by variables below both arguments.
The objective signs make these replacements exact. The constraint
matrix and right hand side are fixed and objective coefficients
are linear in the proposed solution. By linear programming duality
it suffices to require a feasible dual solution with objective value
at most zero.

\para{Finding \(U\) and \(Z\)}
Repeatedly fix an \(x\) or \(j\) coordinate to zero if its maximum
is strictly below one, rejecting on infeasibility. All integral
optima survive. Let \(U,I\) be the remaining supports of \(x,j\).
Average one maximizer per remaining coordinate and give equal
weight to this average and the analogous average for \(x_t\)
with \(t\in U\cap S\). Omit empty averages, taking the zero solution
if both are empty. Thus positive \(x,j\) are at least
\(\eta=1/(4n)\), and \(x_t=\Omega(1/k)\) on \(U\cap S\).

For \(t\in T\setminus S\) put \(y_t=x_t+j_t\). In~\eqref{eq:paw-restore}
use \(w_t=1/y_t\) for positive \(y_t\), zero otherwise, and the
smallest admissible \(z_e\). Then \(h_ez_e\le1\) since \(h_e\le y_t\)
at each such tip. Thus \(\sum_{y_t>0}j_t/y_t\le2|E_0|\), and
\(I_0=\{t\in T\setminus S:j_t>x_t\}\) has size \(O(k)\).
Set \(Z=(S\cap T)\cup(I\setminus U)\), using \(I\setminus U\subseteq I_0\).
This proves the assertions about optima.

\para{Marking pairs}
To bound the number of crossing edges and marked pairs, we choose
the following weights in~\eqref{eq:paw-release}.
\[
 w_t=w(x_t),\qquad
 w(x)=\frac{1+\ln(1+x/\eta)}{x+\eta},\qquad g(x)=xw(x).
\]
Then \(w\) is nonincreasing, \(g'(x)\ge1/(x+\eta)\) and \(g(x)=O(L)\).
For \(x_u\ge x_v\) the edge summand equals
\(g(x_u)-g(x_v)+2(x_v-p_{uv})w_v\), at least
\((x_u+x_v-2p_{uv})/(x_u+\eta)\). Also \(d_{uv}\) has coefficient
at least \(1/(x_u+\eta)\). The first term on the right is \(O(kL)\).

Initialize the auxiliary weights to zero. Whenever using an orientation
\(tu\), set \(a_{tu}=w_t\) once for all edges needing it. For \(x_t=0\)
use either outgoing orientation at zero cost. For each \(e\) cover the
positive tips with \(x_t\ge h_e/2\) by raising \(z_e\) to their maximum
weight. This costs \(h_ez_e=O(L)\). For the remaining occurrences
\(0<x_t<h_e/2\) put \(r=\lceil\sqrt k\rceil\).

If \(h_e>1/r\) then \(\ell_{tu}+\ell_{tv}>1/(2r)\) for \(e=uv\).
Use a link with \(\ell>1/(4r)\). There are at most \(8kr\)
orientations in all since \(\sum\ell\le k\).
If \(h_e\le1/r\) and \(t\in S\), raise \(z_e\) to cover these tips
as well. Their positive \(x_t\) give extra cost \(O(kL/r)\) per edge.
The remaining tips lie in \(I_0\) since \(j_t\ge h_e-x_t>x_t\).
If an endpoint \(u\) has \(E_0\)-degree above \(r\), use \(tu\).
There are \(O(k/r)\) such endpoints and \(O(k)\) possible tips.
Otherwise the positive-part constraint gives at most \(4r\) such
tips per edge. Use one orientation for each.

Each used orientation costs \(x_tw_t=O(L)\). We have proved
\[
 \sum_{uv\in\binom T2}\frac{P_{uv}}{\max(x_u,x_v)+\eta}=O(M).
\]
Every \(H_0\)-edge crossing \(U\) contributes at least \(1/2\).
Mark in \(W\) all pairs within \(U\) with \(P_{uv}\ge\max(x_u,x_v)/5\),
each contributing at least \(1/10\). On a path in \(H_0[U]\) use
the path inequalities at a vertex of maximum \(x\). If none of the
four common terms is marked, both chords must be marked.
\end{proof}

\subsubsection{Compressing the Retained Graph}

The two properties of Lemma~\ref{lem:paw-locate} serve different purposes. The restrictions on optima determine which vertices and edges we need to retain, whereas the condition on induced paths lets us bound the space needed to represent the retained graph. We establish these two claims in turn.

Put \(A_0=U\cup D\).
Retain \(A_0\cup Z\) and all \(H_0\)-neighbors of \(U\).
On these vertices let \(J_0\) contain every original edge incident with \(A_0\) and all edges within \(Z\).
Flag \(uv\in E_0\) if \(C_{uv}\) meets \(T\setminus(U\cup Z)\).

\begin{lemma}[Equivalent Restriction to the Retained Graph]\label{lem:paw-restrict}
The instance admits a solution if and only if at most \(k\) permitted changes to \(J_0\) yield a paw-free graph satisfying the following conditions.
All active vertices lie in \(A_0\), every insertion has active endpoints and no flagged edge survives with inactive endpoints.
\end{lemma}

\begin{proof}
Every edge of \(G\) incident with \(A_0\) is retained, since an edge incident with \(T\) outside \(H_0\) meets \(T\) only in \(S\), and \(S\cap T\subseteq Z\).
Suppose a solution exists and restrict a minimum solution to \(J_0\).
By Lemma~\ref{lem:paw-locate} its active vertices all lie in \(A_0\), so their components are retained in full.
By Lemma~\ref{lem:paw-components} all insertions have active endpoints, and the inactive side remains triangle-free.
A tip witnessing a flag is inactive and, by Lemma~\ref{lem:paw-locate}, keeps both links if the endpoints are inactive.
Hence no flagged edge can survive between inactive vertices.

Conversely, restore omitted vertices and edges unchanged. No omitted
edge meets an active vertex. A new triangle must lie in \(T\), use
an edge of \(E_0\), and meet \(T\setminus(U\cup Z)\). Its vertex
there is a common \(H_0\)-neighbor of the endpoints of the edge of
\(E_0\), contrary to the flag test.
Thus all active components remain unchanged and the inactive side is triangle-free.
Lemma~\ref{lem:paw-components} completes the proof.
\end{proof}

We store \(J_0[Z]\) as a bit matrix.
To represent the remaining adjacencies we order the rows of \(H_0[U]\) so that consecutive rows differ in few positions in total.

\begin{lemma}[Compact Representation of the Retained Graph]\label{lem:paw-storage}
In polynomial time we can represent \(J_0\) and the flags of Lemma~\ref{lem:paw-restrict} using \(\widetilde O(k^{3/2})\) bits in addition to the adjacency matrix of \(J_0[Z]\).
The representation supports adjacency queries in polylogarithmic time.
In particular, with \(Z_0=Z\setminus U\), the neighborhoods of the retained vertices of \(T\) within \(T\), after removing the edges inside \(Z_0\), use \(O(M)\) intervals in total when equal rows are stored with multiplicities.
\end{lemma}

\begin{proof}
We first describe how to store the edges of \(H_0\) that we retain.
In \(U\) distinguish members of \(S\), endpoints of \(W\), and vertices
with an \(H_0\)-neighbor outside \(U\), in total \(O(M)\) vertices.
Undistinguished vertices sharing a neighbor in \(H_0[U]\) have equal
open neighborhoods. A distinguishing vertex and a common neighbor
would give an induced four-vertex path by triangle-freeness. Its three
edges, outer pair and chord between the two undistinguished vertices
would all be unmarked. This contradicts Lemma~\ref{lem:paw-locate}.
There are no additional input adjacencies at these vertices.

Keep a representative with multiplicity for each equal class of
undistinguished rows and keep distinguished vertices separately.
Each vertex sees at most one undistinguished class, so these classes
induce a matching with isolates. At most \(O(M)\) meet distinguished
neighborhoods and at most that many more are matched to them.
Any remaining class or matched pair would have given triangle-free
components of \(G\), already discarded. The resulting induced
subgraph \(Q\) of \(H_0[U]\) has \(O(M)\) vertices and inherits
the marked path property.

Restrict \(W\) to \(Q\) and let \(d_x\) be the degree of \(x\) in
\(W\). Call a one in column \(z\) of row \(x\) clean if \(xz\notin W\).
Starting at the zero row, process rows of \(Q\) by nondecreasing
\(d_x\). Attach each to an earlier row within Hamming distance
\(3d_x\) if possible. Otherwise attach it to zero and call it expensive.
If expensive rows \(x,y\), with \(x\) earlier, share a clean one
at \(z\), their distance exceeds \(3d_y\). More than \(d_y\)
distinguishing columns \(u\) avoid marked positions in both rows.
Each gives the induced path \(u,x,z,y\) or \(u,y,z,x\).
All three edges and the pair of ends are unmarked, forcing
\(xy,uz\in W\). Hence \(d_z>d_y\). The expensive rows sharing
a clean one at \(z\) form a clique in \(W\), and if there are at
least two, the last has degree less than \(d_z\). Thus at most \(1+d_z\)
such rows occur. Summing gives \(O(M)\) clean ones in expensive rows.
Their remaining ones cost at most \(2|W|\) and other attachments
at most \(6|W|\). Doubling this tree and shortcutting gives an
order with total row variation \(O(M)\) including the returns to
zero. Hence the total number of intervals of ones in the columns,
and by symmetry the rows, is \(O(M)\).

Store these intervals and multiplicities. Only \(O(M)\) retained
vertices of \(T\) lie outside \(U\). Store the crossing edges of
\(H_0\) and the edges of \(E_0\) explicitly, and \(J_0[Z]\) as a
bit matrix.
Record the flags on \(E_0\).
Removing all edges inside
\(Z_0\) leaves a graph on the retained part of \(T\) representable
by \(O(M)\) intervals, since all extra edges are in the explicit lists.

For each component of \(A[D]\) store the parts meeting \(S\) by their
sizes and distinguished members, and all other parts by a histogram
of sizes. A component with \(a\) different sizes has at least
\(a(a+1)/2\) vertices. Cauchy--Schwarz over \(O(k)\) components gives
\(O(\sqrt{kn})=O(k^{3/2})\) histogram entries. Store the \(O(k)\)
differences on \(D\) and links across \(T,D\) explicitly.
Number vertices consecutively within each class or part and order
ordinary parts by size. Prefix sums and binary search translate
between vertex numbers and positions in groups in polylogarithmic
time, without storing a word per vertex. The same time suffices for
adjacency queries. Outside the bit matrix all data so far use
\(\widetilde O(k^{3/2})\) bits.
\end{proof}

\subsubsection{Verifying Multipartite and Triangle-Free Components}

By Lemma~\ref{lem:paw-restrict}, verifying changes in the retained graph \(J_0\) suffices. The representation in Lemma~\ref{lem:paw-storage} allows us to check the two conditions of Lemma~\ref{lem:paw-components} efficiently: first, we identify the components that must be complete multipartite and verify their structure; then, we use matrix constraints to test whether the remaining vertices induce a triangle-free graph. We also check the additional conditions imposed by Lemma~\ref{lem:paw-restrict}.

\begin{lemma}[Compact Verification for Paw Deletion and Editing]\label{lem:paw-test}
For paw deletion and editing, polynomial-time preprocessing gives an equivalent test with \(O(k^2)\) stored bits and \(\widetilde O(k^{7/4})\) ordinary steps.
The test satisfies the matrix and selector bounds of Lemma~\ref{lem:matrices} with \(d=2\) and \(B=k^2\).
\end{lemma}

\begin{proof}
Apply Lemmas~\ref{lem:paw-order},~\ref{lem:paw-approx} and~\ref{lem:paw-locate} and construct the representation of Lemma~\ref{lem:paw-storage}.
Guess a set \(F\) of at most \(k\) changes, allowing
insertions only inside \(A_0\) and only for editing. Write \(F_-\)
for the deletions and \(J'=J_0\triangle F\). To identify the active
components temporarily remove all edges of \(J'[Z_0]\). Take all
complete multipartite components with at least three parts in the
result, checking that they lie in \(A_0\) and contain all insertion
endpoints. On a valid certificate this finds exactly the active
vertices, since removing edges preserves triangle-freeness on the
inactive side. Conversely restoring the edges within \(Z_0\) cannot
affect any component passing the test. All triangle tests below
refer to \(J'\).

\para{Active components}
On \(T\) split every endpoint of \(F\) from its class and retain
one representative of each nonempty remainder. On \(D\) distinguish
all vertices of \(S\) and endpoints of \(F\). Keep them and one
further member if available of each part they meet. Per component
of \(A[D]\) take one member of each of up to three additional parts,
taking three whenever possible, by subtracting touched parts from
the histograms. This leaves \(O(M)\) vertices, including \(O(k)\)
from \(D\).

Duplicating a false twin preserves the test. Isolates remain isolates,
and in a nontrivial component the twins belong to the same part
whenever the component is complete multipartite. If whole parts
were omitted, three untouched parts remain, forming a triangle.
Every other retained vertex of the original multipartite component
sees all three, and every outsider misses all three. The component
of this triangle can therefore pass the test only in the absence
of outsiders, in which case all omitted parts can be added as new
parts. Conversely their removal preserves connectivity and the
triangle, and preserves the multipartite property when present.
Thus statuses of suppressed vertices are obtained from their twins
or the retained triangle, with identical eligibility.

Expand intervals by the prefix sums of retained multiplicities,
keeping split members consecutive. Build each static row once.
On \(D\) a row starts as its component interval minus its part.
Patch all explicit differences and changes by singleton assignments.
Represent rows by persistent binary trees on positions padded to a
power of two. Give each leaf bit a fixed identifier and assign a
common identifier to each equal ordered pair of child identifiers
at each height using a dictionary. Sharing uniform subtrees makes
each interval assignment take polylogarithmic time. Equal rows
now have identical identifiers and conversely.

Group equal open neighborhoods into classes \(C\), with common
row \(N_C\). Obtain an identifier for \(Y_C=C\cup N_C\) by setting
the member bits, using linearly many assignments in all. For each
common value \(Y\) sum the sizes of classes giving \(Y\). These are
disjoint subsets of \(Y\), so equality with \(|Y|\), available from
subtree counts, means they partition \(Y\). Each member then sees
exactly the other classes there and nothing else. Conversely the
parts of every complete multipartite component with at least three
parts give just such a group. Keep the groups with equality and at
least three classes. This uses \(\widetilde O(k^{3/2})\) work and
supports status queries in polylogarithmic time.

\para{Inactive triangles}
Put \(X=E(J_0)\setminus E(A)\), of size \(O(k)\) with endpoints
in \(S\). Select each surviving edge of \(X\) with inactive endpoints,
rejecting if flagged. An inactive triangle avoiding \(X\) lies in
\(D\), since there are no inactive insertions. It suffices to test
the inactive representatives there. Untouched members of a part are
interchangeable and at most one occurs in such a triangle. Moreover
a component with omitted parts retains its triangle, which either
forces activity or itself witnesses failure of the inactive test.

Let \(P\) be the graph induced in \(A\) by these inactive representatives
and \(Q_0\) its \(O(k)\) missing edges in \(J'\). Count triangles
of \(P-Q_0\) by inclusion-exclusion. Start with the sum of products
of triples of distinct part sizes in each component, maintaining
elementary symmetric sums through degree three. For each missing
edge subtract the component size less the sizes of its two parts.
At each center add the number of pairs of missing neighbors in distinct
parts, subtracting within-part counts from the total. Finally subtract
the number of triangles in \(Q_0\). Orient edges toward larger degree,
breaking ties by index. Every outdegree is \(O(\sqrt k)\), since
only \(O(\sqrt k)\) vertices have larger degree than \(\sqrt k\).
Testing pairs of outgoing neighbors lists all triangles once in
\(\widetilde O(k^{3/2})\) steps. Require the resulting count to vanish.

Each selected \(uv\in X\) must have no common neighbor in \(J_0\)
whose two links survive. Such a neighbor is necessarily inactive by
isolation. We first rule out tips outside \(Z\).
Precompute the number \(c_{uv}\) of common neighbors in
\(J_0\) outside \(Z\), for every edge of \(X\). Set
\(D_u=\{t\notin Z:ut\in F_-\}\). For each selected edge require
\[
 c_{uv}-|D_u\cap N_{J_0}(v)|-|D_v\cap N_{J_0}(u)|+|D_u\cap D_v|=0.
\]
This counts the surviving tips outside \(Z\). Obtain the last terms
by listing triangles of \(F_-\cup X\) as above, checking the base
and the two deletions.

For \(d_X(u)\le k^{3/4}\) scan \(D_u\) against each opposite
row. Since \(\sum_u|D_u|\le2k\), this costs
\(\widetilde O(k^{7/4})\) work. For each of the \(O(k^{1/4})\)
other endpoints mark \(D_u\) and build prefix counts in representative
order on \(T\), counting marked members per class. Query the intervals
of each opposite endpoint, distinguished since it lies in \(S\).
Edges within \(Z_0\) are immaterial as \(D_u\) misses \(Z\).
On \(D\) use marked totals by component and part, correcting explicit
differences and cross edges by membership tests. For fixed \(u\)
the opposite rows have total interval and correction length \(O(M)\).
The total work is again \(\widetilde O(k^{7/4})\).

For tips in \(Z\) we use matrices.
Assign each edge of \(X\) to one of its endpoints of \(X\)-degree
above \(\sqrt k\) if possible. For each such endpoint \(u\) make
a matrix with one row per assigned edge \(uv\). Pool the unassigned
edges in one more matrix. The columns are \(t\in Z\), with a one
if \(ut,vt\in E(J_0)\). Use the row selections above. In the matrix
of \(u\) select \(t\) when \(ut\notin F_-\). Select all columns in
the pooled matrix. There are \(O(\sqrt k)\) matrices, so all these
column decisions take \(\widetilde O(k^{3/2})\) ordinary steps.

On a valid certificate every doubly selected one has a deleted link
at an endpoint untested by the column. A low-degree endpoint occurs
in at most \(\sqrt k\) rows. An endpoint of higher degree is untested
only in rows with a different high-degree endpoint, of which there
are \(O(\sqrt k)\). Counting both orientations per deletion gives
\(O(k^{3/2})\) doubly selected ones.

Tile by \(b\)-squares as in Lemma~\ref{lem:matrices}, padding with
zeros. The total area is \(O((k+b\sqrt k)(k+b))=O(k^2)\).
Keep an ordinary bit copy as well. Guess at most \(O(k^{3/2})\)
distinct squares and inspect their cells in this copy, rejecting any
selected row with a one whose two links survive. On every other
square prohibit doubly selected ones, gating each row selector by
the negated square flag. As in Lemma~\ref{lem:lists}, merging the
guessed indices with the square numbers and copying the selectors
takes \(\widetilde O(k^2/b)\) additional gates. A valid certificate
can name all squares containing doubly selected ones. Conversely
a surviving tip is detected either in the scan or by a prohibition.
The scan costs \(\widetilde O(k^{3/2}b^2)\) steps. The total ordinary
work is \(\widetilde O(k^{7/4})\) and the storage is \(O(k^2)\) bits.
The tests enforce exactly the conditions of Lemma~\ref{lem:paw-restrict}, proving equivalence.
\end{proof}

\subsection{Kernels for \texorpdfstring{\(P_4\)}{P4}-Free Modification via Cograph Decomposition}\label{sec:paths}

The encoding of Lemma~\ref{lem:matrices} relies on an edge common to all maximum cliques of \(H\) and requires clique number at least three; it therefore does not apply to \(P_4\). Here we develop a separate construction that exploits the recursive structure of \ifSubfilesClassLoaded{\emph{cographs} (graphs with no induced \(P_4\))}{cographs} both to describe and verify candidate solutions and to encode the verification in a smaller graph. We begin with the characterization of cographs by disjoint unions and complete joins~\cite{CLB81}.

\begin{lemma}[Recursive Characterization of Cographs]\label{lem:path-decomposition}
A nonempty graph is a cograph if and only if it can be obtained from single vertices by disjoint unions and complete joins.
\end{lemma}

\begin{proof}
Neither operation creates an induced four-vertex path across the two sides since both \(P_4\) and its complement are connected.
For the converse it suffices to show that a connected cograph of order at least two has disconnected complement.
This is immediate for a graph on two vertices. For the induction step, remove a leaf \(v\) of a spanning tree.
The remaining graph is connected, so its complement has at least two components.
If the full complement is connected, \(v\) misses a vertex of each component and has a neighbor in some component.
A complement path there gives a neighbor \(x\) and a nonneighbor \(y\) of \(v\) with \(xy\) absent.
With a missed vertex \(z\) of another component, \(v,x,z,y\) induce a path, a contradiction.
\end{proof}

A \emph{cotree} represents a recursive construction of a cograph, with the vertices of the graph at the leaves and with internal nodes labeled zero for disjoint union and one for complete join. Two vertices are adjacent exactly when their least common ancestor has label one. We use both binary and reduced cotrees.
In a reduced cotree, adjacent internal nodes have different labels and each internal node has at least two children.

The first ingredient of our construction is a compact description of the input. A \emph{sequence} consists of ordered vertices with alternating signs in \(\{0,1\}\). For two vertices in the sequence, the earlier sign determines their adjacency: they are adjacent if and only if this sign is one. Each exterior vertex is adjacent to all positions, to none, or to exactly the positions of sign one.

We first reduce the input to \(O(k)\) sequences of total length \(O(k^{3/2})\). We then show that a solution can be described by a partition of the sequences into consecutive blocks, with a bound on the number of relevant block boundaries deep inside long sequences. This yields a verifier that uses a small circuit and relatively few indexed reads. In the final steps, we replace these reads by constrained choices of stored records and encode the circuit and choices in a graph for which a cograph can be obtained within a prescribed cost exactly when the verifier accepts.

\subsubsection{Module Reduction and Sequence Compression}

We use positive integer vertex weights (initially one), so that changing a pair \(xy\) costs \(w_xw_y\). Write \(w(X)=\sum_{x\in X}w_x\). A list of weighted graphs is feasible if the sum of their optimum modification costs is at most the remaining parameter \(b\le k\).

The reduction uses the recursive structure of cographs to separate modules and uses induced paths to identify pairs that every feasible solution must change. We then exploit the sequence structure to shorten long sequences while preserving feasibility.

\begin{lemma}[Module Decomposition and Forced Modifications]\label{lem:path-rules}
For deletion and editing the following rules preserve feasibility and can be applied in polynomial time.
\begin{enumerate}
\item For a proper module \(M\) of size at least two in a list member \(G\), replace \(G\) by \(G[M]\) and the graph obtained by contracting \(M\) to a vertex of weight \(w(M)\).
\item For a pair \(xy\), form the graph on the remaining vertices with an edge \(uv\) whenever \(x,y,u,v\) induce a \(P_4\).
If this graph has a matching of size \(b+1\), change \(xy\) and deduct \(w_xw_y\) from \(b\).
Reject if the change is prohibited or its cost exceeds \(b\).
\end{enumerate}
\end{lemma}

\begin{proof}
For the first rule we prove equality of the optima before and after the split.
In a corrected graph take a member of \(M\) minimizing its cost to the exterior divided by its weight.
Restricting to this member and reweighting it gives a corrected quotient of cut cost at most the original cut cost by averaging.
Conversely, substitute a corrected interior in a corrected quotient by replacing the contracted leaf of its cotree with the cotree of the interior.
The result is a cograph by Lemma~\ref{lem:path-decomposition}.
Every input exterior row is constant on \(M\), so both directions work for deletion.
To find a module, close each pair under adding any vertex distinguishing the current set.
Every module containing the pair contains the closure.

For the second rule, any pair other than \(xy\) hits at most one of the paths given by the matching.
Thus every correction of cost at most \(b\) must change \(xy\).
We find the matching by a maximum matching algorithm.
When lifting an editing solution we can cancel a later reversal of \(xy\).
\end{proof}

The next rule shortens a sequence \(T\). Write \(B\) for the vertices
that see \(T\) by its signs. The length threshold depends on the
cost of making \(T\cup B\) a module while keeping the rows of \(T\).

\begin{lemma}[Feasibility-Preserving Sequence Shortening]\label{lem:path-shorten}
Suppose one graph is partitioned into \(A\), a nonempty set \(B\)
and a sequence \(T=(v_1,\ldots,v_\ell)\) with common row \(p\)
on \(A\), each position seeing all of \(B\) by its sign.
Let \(t\) be the cost of making all rows of \(B\) on \(A\) equal
to \(p\). In deletion take \(t=\infty\) if this requires an
insertion. Put \(s=\lceil\sqrt{b+1}\rceil\) and \(r=200(t+s)\).
If \(\ell>r\), replacing \(T\) by an alternating sequence of length \(r\) with the same first sign and total weight of each sign preserves feasibility.
The new sequence uses the same rule for adjacencies to \(A\) and \(B\).
\end{lemma}

\begin{proof}
Give the new positions weight one and place the surplus of each
sign on its first position. To prove both directions, start from
a minimum correction of cost at most \(b\) on either sequence, of
length \(\ell\ge r\). Let \(J_0\) be its cograph. For a row \(q\)
on \(A\) let \(d(q)\) be its distance from \(p\) weighted by the
column weights. Minimize over rows defining cograph one-vertex
extensions of \(J_0[A]\), requiring \(q\subseteq p\) in deletion.
Every corrected sequence row \(q_i\) qualifies, so the minimum
\(d\) satisfies \(w(T)d\le b\).

Put \(X=T\cup B\). Keep \(J_0[A],J_0[B]\), restore input pairs
within \(X\) incident with \(T\), and give every member of \(X\)
the same minimizing row. Indeed, starting from \(J_0[B]\) and
adding the sequence in reverse order by unions and joins gives a
cograph on \(X\). Substituting it into the minimizing one-vertex
extension costs at most \(w(X)d+t\) on the affected pairs. In
deletion the new row is contained in \(p\), which in turn is
contained in each original row of \(B\) on \(A\). Denote by \(I\) the
cost paid by \(J_0\) within \(X\) on pairs incident with \(T\) and set
\(E_1=\sum_i w_{v_i}(d(q_i)-d)\). In editing the cut between
\(B\) and \(A\) costs at least \(w(B)d-t\) by the triangle
inequality, giving \(I+E_1\le2t\).

In deletion let \(W\) be the weight of members of \(B\) retaining
an edge to a zero of \(p\). The other corrected rows qualify, so
\(I+E_1\le t+Wd\). Take \(a=\lfloor\ell/5\rfloor\) ones in the
first half and \(a\) zeros in the second. All but at most \(b/a\)
of these ones retain a neighbor among those zeros. Such a one must
lose its edge to every counted \(z\in B\). Otherwise the retained
neighbor of \(z\) at a zero of \(p\), followed by \(z\), the one
and its chosen zero neighbor, induce a path. Hence
\(I\ge(a-b/a)W\ge2dW\) since \(\ell\ge200s\) and \(d\le b/\ell\).
Again \(I+E_1\le2t\).

At most \(2I+E_1\le4t\) positions have an internal change in \(X\)
or pay above \(d\) per unit on \(A\). From the disjoint consecutive
pairs starting at position one keep
\(m=\lfloor\ell/2\rfloor-4t\ge100s\) pairs avoiding those positions.
Their signs still alternate. Each vertex of \(A\) sees these
positions by their signs up to its first disagreement, after which
all later bits are equal. Indeed, if the disagreeing sign is one,
that position sees all later positions and the next misses every
subsequent one. Distinguishing the next position from a still later
one gives a path on these three vertices and the exterior vertex.
Complement for sign zero.

Put \(m'=\lfloor m/2\rfloor\). A vertex nonconstant on the last
\(m'\) pairs must have followed the signs throughout the first
\(m'\) pairs, since a disagreement there would make the last
\(m'\) pairs constant. It therefore pays at least \(m'\) against
its constant input bit.
Its successive two-bit words change at most twice. Thus the
combined rows on the last \(m'\) pairs have at most
\(1+2b/m'<m'/3\) runs, since \(m'\ge50s\).
Four successive pairs therefore agree. Copy their two exterior
rows by sign onto the other sequence, using its input bits internally
and to \(B\). The cost on pairs incident with this sequence is
\(w(T)d\), at most the corresponding cost in \(J_0\).
Any induced path would map
back by placing its sequence vertices in order, one per template
pair with the required sign. This proves the replacement in both
directions.
\end{proof}

Together the two reduction lemmas bound both the order of the instance and the number of sequences needed to describe it.
The proof first uses a cotree of an unknown solution to bound the number of sequences and then finds a partition directly from the input.

\begin{lemma}[Weighted-Sequence Reduction to \(O(k^{3/2})\) Vertices]\label{lem:path-order}
For \(P_4\)-free edge deletion and editing we can in polynomial time decide the instance or obtain an equivalent list of weighted graphs of total order \(O(k^{3/2})\).
The vertex weights are at most \(k+1\), and the algorithm supplies a partition of the list members into \(O(k)\) sequences in total.
\end{lemma}

\begin{proof}
If \(k\ge |E(G)|\), deleting all edges suffices.
Otherwise start with \(G\) and \(b=k\).
Discard cographs, decide \(b=0\) directly and apply the rules of Lemma~\ref{lem:path-rules} whenever possible.
Write \(s=\lceil\sqrt{b+1}\rceil\).
Apply Lemma~\ref{lem:path-shorten} when no proper nonsingleton
module remains. Enumerate the first two positions and their signs.
The remaining vertices seeing these equally are exactly \(A\).
At each next position require row \(p\) and universality or isolation
in the remaining suffix according to its sign. Two candidates would
form a module. Try all stopping points leaving a nonempty bottom
\(B\). This is polynomial. A split preserves \(\sum_i(|V_i|-1)\)
and increases the number of graphs. A shortening or nontrivial
removal decreases this sum, and forced changes decrease \(b\).
Hence the number of operations is polynomial. The weight in any
one graph sums to at most the original order. At the end cap weights
at \(k+1\), since no incident change at larger weight is affordable.

Consider a feasible correction before capping. In the reduced
corrected cotree of each graph mark the endpoints of its \(p_i\)
changed pairs. An unmarked subtree with at least two leaves would
be a proper input module, as would two unmarked leaf children of
a node. Keep the paths to marked leaves. There are at most \(2p_i\)
leaves, fewer branching nodes and at most \(4p_i\) runs of nodes
now unary. Each unary node originally had one unmarked leaf child.
The children of each run form a sequence \(T\) as in
Lemma~\ref{lem:path-shorten}, with bottom the continuing subtree.
Only changed pairs between the bottom and exterior contribute to
\(t_T\), the cost \(t\) of that lemma. In deletion these are
extra input edges.

For such a changed pair \(az\), with \(z\) below the run, suppose
the corrected bit is zero. Then \(az\) is an input edge. A sign-one
leaf of the run followed by a sign-zero leaf completes \(a,z\) to
an input path in that order. For corrected bit one use the complement.
A run of length \(\ell_T\ge8\) supplies at least \(\ell_T/4\)
disjoint witnesses, using distinct leaves across runs on either
side of the pair. Since the forcing rule fails,
\[
 \sum_{T:\,az\text{ crosses }T,\ \ell_T\ge8}\ell_T\le4b,\qquad
 \sum_{T:\,\ell_T\ge8}\ell_Tt_T\le4b^2,
\]
where the second inequality weights and sums the first over changed
pairs. Runs with \(t_T<s\) have length at most \(400s\) by shortening,
and the other long runs have total length at most \(4b^2/s\).
Since \(\sum_i p_i\le b\), reject above \(2000(b+1)s\) vertices.
Taking singletons for marked leaves and unmarked leaf children of
branching nodes gives an existential partition into at most \(8k\)
sequences.

To find a partition, enumerate all valid sequences of length \(17\).
For the center (position nine), the two positions at offsets
\(\pm2\) are exactly the vertices distinguished from it by just
one other vertex.
Equal signs at distance \(2a\) have \(a\) distinguishers. An opposite
sign later by \(j\) has at least \(\lfloor j/2\rfloor+8-j\ge4\),
an earlier one has all eight later positions, and an exterior vertex
has at least four on the earlier or later side according to its type.
Thus the two unique distinguishers are the immediate neighbors,
independent of the chosen sequence centered there. Let each center
propose these neighbors and retain mutual proposals.

Break each cycle of the resulting graph of maximum degree two once.
On each path minimize the number of valid consecutive segments by
dynamic programming over prefixes, trying both directions and first
signs. Trimming eight positions at either end of each existential
sequence leaves a subpath or part of a cycle, since consecutive
sublists remain valid. The trimmed vertices can be singletons.
This uses at most \(17\cdot8k\) pieces before breaking cycles, and
each cut splits at most one piece. Reject above \(272k\) sequences.
\end{proof}

\subsubsection{Bounding Block Boundaries in Long Sequences}

We henceforth work on the disjoint union of the graphs of Lemma~\ref{lem:path-order}, with changes between distinct list members prohibited. We describe a solution using blocks of consecutive sequence positions and use prefix sums to compute its cost. The number of reads is crucial for the subsequent encoding: the next lemma shows that an optimum can be chosen so that few relevant block boundaries occur far from the ends of long sequences.
In a sequence of length \(\ell\), the \emph{scale} of position \(i\ge1\) is the largest power of two at most \(\min(i,\ell+1-i)\).
Position zero has a fixed prefix record.

\begin{lemma}[Block Normal Form and Boundary Bounds]\label{lem:path-blocks}
If the list is feasible, some optimum admits a partition of its sequences into \(O(k)\) consecutive blocks with the following properties.
\begin{enumerate}
\item Between distinct blocks the final adjacency of two vertices depends only on their blocks and signs.
\item Within a block, pairs of equal signs keep their input bits.
Pairs of opposite signs either all keep their input bits or all receive the same bit.
\item Among blocks \([i,j]\) incident with changes, the boundary indices \(i-1,j\) have total multiplicity \(O(k/r)\) at each scale \(r\).
\end{enumerate}
\end{lemma}

\begin{proof}
Among the optima, choose one that lexicographically minimizes the costs on unordered pairs of sequences in a fixed order, including each sequence paired with itself. Write \(e\) for the cost incident with a given sequence, counting its internal changes once, so that \(\sum e\le2k\).
Fix a binary cotree of the corrected graph. The proof first isolates a few short stretches of each sequence and then uses the ordering in the cotree to partition the intervening segments.

\para{Anchors}
For each dyadic \(r\) with \(4096\le r\le\ell/8\) and
\(e\le r^2/10^8\), take the positions \(r,\ldots,2r-1\) and
their reflection from the other end as two windows. In sequence
order consecutive window sizes differ by at most a factor two.
Put \(d_r=\lfloor1000e/r\rfloor\). Choose in each window four
positions in increasing order, called anchors, with alternating
signs. Each has at most \(d_r\) incident changes. No pair among
the four or to the preceding four anchors changes. Require their
span to have length \(O(1+d_r)\), and length four if \(d_r=0\).

Indeed at most \(2r/1000\) positions exceed the incidence bound
and at most \(8000e/r\) more are excluded by the previous anchors.
Fewer than \(r/100\) positions are excluded. For \(d_r=0\) take
four consecutive survivors. Otherwise use full intervals of length
\(128(d_r+1)\le r/2\) and a remainder. Some full interval has at
most a sixteenth excluded. Each quarter has enough positions of
the required sign even after discarding these exclusions and at most
\(3d_r\) changed neighbors of earlier choices. For now use singletons
on the anchor spans and uncovered ends.

\para{Slots in the cotree}
Consider a nonempty segment \(I\) between consecutive anchor spans
\(u_1,\ldots,u_4\) and \(v_1,\ldots,v_4\). Let \(r\) be the smaller
window size and \(d=d_r\). For any vertex except \(y=v_4\), call
its least common ancestor with \(y\) its \emph{slot}. Slots are
ordered by increasing depth along the root-to-\(y\) path. A slot
label is the bit to \(y\), and the bit between vertices in distinct
slots is the label of the shallower slot. Each group of
anchor slots, omitting \(y\), strictly increases since successive
signs differ and their mutual bit is the earlier sign. The slot of
\(u_2\) precedes that of \(v_2\), since one of \(u_3,u_4\) differs
in sign from \(v_1\) and must precede it.

All but \(8d\) positions of \(I\) keep every anchor bit. Call such
positions regular and the others exceptional. A regular position
has slot label its sign and slot strictly between those of \(u_2\)
and \(v_2\). It sees \(u_2,u_3\) by different signs, excluding an
earlier slot or the slot of \(u_2\). It sees \(v_1,v_2,y\) equally,
excluding the slot of \(v_2\) and later slots.

Mark slots in this open interval containing any vertex other than
regular positions of \(I\). There are \(O(1+d)\) marked slots.
Indeed the two spans contain \(O(1+d)\) vertices, at most \(8d\)
vertices have changes to the anchors, and every other exterior
vertex sees the anchors constantly or by signs. The first type
lies before \(u_2\) by comparison with \(u_1,u_2,y\), the second
after \(v_2\) by comparison with \(v_2,v_3\). Call each maximal
interval of unmarked slots a gap. Each marked slot and each gap
forms one zone. Within a gap regular positions keep their mutual
input bits. Indeed replacing those branches along the path to \(y\)
by the positions in source order with their original signs restores
these bits without affecting any other pair. Optimality proves
the assertion.

If \(d=0\), the entire segment is unchanged, including its incident
pairs. The anchors are consecutive in each group and untouched.
Exterior vertices before or after the span from \(u_1\) to \(v_4\),
or from other sequences, see the anchors constantly or by signs.
The former type lies before all interior slots and the latter after
them. Each constant vertex sees the sign-following vertices by its
constant bit. Keep the two exterior induced graphs, restore the
span in order above the sign-following graph, then substitute this
cograph for a span vertex among the constant vertices. This preserves
all exterior and crossing bits and restores the interior, so optimality
gives the assertion.

\para{Ordering regular positions}
For \(d>0\) we use the order of the regular positions in the cotree.
We may move a regular leaf to another regular leaf of
the same sign in \(I\), making them twins with mutual bit their sign.
This is cotree substitution. Keep the original path to \(y\), allowing
empty branches as placeholders. Among configurations reachable by
legal such moves preserving the whole cost list, minimize the vector
of regular slots in source order lexicographically, then the adjacency
matrix in fixed row-major order. These moves preserve the anchor
bits of regular vertices.

Suppose regular \(i<j\) of sign \(\sigma\) have inverted slots.
Then some exceptional position of opposite sign between them in the sequence must occupy \(j\)'s slot.
Suppose otherwise.
Only intervening positions of opposite sign have different input
bits to \(i,j\), namely \((\sigma,1-\sigma)\). None occupies
\(j\)'s slot, since a regular position there would have sign
\(\sigma\). Before \(j\)'s slot or after \(i\)'s slot the two
final bits agree. From just after \(j\)'s slot through \(i\)'s
slot the bit to \(j\) is \(\sigma\). Thus whenever the final bits
also differ, they reverse the input bits. In deletion a reversal
is impossible, so the two final bits are both zero whenever the
input bits differ. In particular both directions of copying are legal.

Let \(\Delta_i,\Delta_j\) be the cost changes from moving \(i\)
to \(j\) and conversely. Then
\[
 \Delta_i/w_i+\Delta_j/w_j\le0 .
\]
For a third vertex the two unit changes cancel if its input or final
bits agree, and otherwise improve agreement. The mutual pair can
only save cost. The same inequality holds coordinate by coordinate
for the cost list. Optimality forces both total changes to vanish,
and lexicographic minimality then forces both changes to vanish
successively in each coordinate.
Moving \(i\) to \(j\) contradicts the slot minimum.

Regular positions of the same sign and slot with no intervening
exception are twins with the correct mutual bit. Every intervening
opposite sign is regular in another slot and sees both equally.
The same calculation permits both moves and forces the mutual bit.
If their rows differ elsewhere, copy the row with zero at the
earliest differing third vertex to the other. The first changed
matrix entry decreases, contradicting the final tie break.

\para{Forming the blocks}
For each sign read the zones of its regular positions in source
order, contracting consecutive repetitions into visits. If a larger
zone was visited since the last visit to the current zone, apply
the preceding argument for inverted slots to that larger zone and the current position.
It gives an exception between the two visits to the current zone,
in the slot of the current position. Such witnesses are distinct
by disjoint intervening stretches for a fixed zone and different
slots for different zones. To count all visits maintain
a decreasing stack. Pop smaller zones and push the current one
unless it is already on top. Each push is a first visit or a revisit
after a larger zone. Each visit without a push requires a pop.
Thus there are \(O(1+d)\) visits per sign. Isolate exceptions and
cut before each change of zone on either sign's list. In each block
a sign uses only one zone. In marked slots use the twin property,
in a common gap use source order, and for different zones use the
earlier label. This gives the required internal bits and uniform
bits per sign to each exterior vertex, since blocks in a common
gap are ordered in the source.

Choose all windows and regular sets initially and process the
positive-\(d\) segments successively. Relative to another segment,
both leaves involved in a move are exterior. The moved leaf takes
the slot of the other, so no new slot needs to be marked. The
anchors and regular positions of the other segment stay in place,
and the bound on marked slots continues to hold even if some
exterior incidences to its anchors change. Copying also preserves
uniformity on the sign classes of earlier blocks. It preserves the
unchanged incidences of zero-\(d\) segments and untouched anchor
spans, since the two leaves have the same sign in another sequence
or lie on the same side of the untouched region. Thus the choices
hold simultaneously.

\para{Counting boundaries}
Merge consecutive unchanged regions.
They retain source order and uniform exterior bits per sign.
Zero-\(d_r\) windows, if present,
form a consecutive middle range. Positive-\(d_r\) spans and adjacent
segments use \(O(e/r)\) blocks per window size. Their nonzero
boundary indices have scales within constant factors of \(r\),
including the middle segment since the largest window exceeds
\(\ell/16\). The uncovered ends, or the entire sequence without
windows, have length \(O(1+\sqrt e)\) by the window conditions.
They have \(O(r)\) boundary occurrences per scale per sequence,
and above a fixed constant these occur only for \(e=\Omega(r^2)\).
Summing with \(\sum e\le2k\) gives \(O(k/r)\) occurrences per scale,
using the \(O(k)\) sequences for bounded scales. Geometric summation,
including at most one merged middle region per sequence, gives
\(O(k)\) blocks.
\end{proof}

\subsubsection{Compact Cotree Verification with Two Arrays}

Lemma~\ref{lem:path-blocks} yields a verifier that stores the prefix sums in two arrays. We distinguish positions close to the ends of a sequence from positions deeper inside: the former are stored in the smaller array, which may be read more often, whereas the number of reads in the larger array is bounded using the lemma. To verify that the proposed corrected graph is a cograph, we check a cotree on a small sample from each block.

\begin{lemma}[Compact Cotree Verification with Two Arrays]\label{lem:arrays}
Given an instance of \(P_4\)-free edge deletion or editing, we can construct in polynomial time two arrays of \(O(L)\)-bit records and an existential circuit of \(O(kL^2)\) gates.
The circuit has an accepting computation if and only if the instance has a solution.
The circuit makes \(O(k)\) reads in the first array of \(O(k^{4/3})\) records and \(O(k^{2/3})\) reads in the second array of \(O(k^{3/2})\) records.
\end{lemma}

\begin{proof}
The verifier describes a correction on the whole input by blocks
and checks the cograph property on a sample of \(O(k)\) vertices.
Guess the consecutive partition of Lemma~\ref{lem:path-blocks},
the internal rule for each block, the blocks incident with changes,
and a duplicate-free list of changed pairs of nonempty sign classes
in distinct blocks. There are at most \(k\) such pairs by positive
costs. Require unmarked blocks to retain the input rule internally.
Check that all listed changes involve only marked blocks and never
cross between list members. Between blocks of a sequence the input uses
the earlier sign. Between sequences each pair of signs has a constant
input bit by applying the sequence condition on both sides. We
explain how to read these latter bits below.

\para{Cost of the changes}
Store three prefix sums \(P,Z,C\) per sequence
for weights of ones, weights of zeros and products of weights of
one-before-zero pairs, respectively.
Within \([i,j]\) the latter sum is
\[
 C(j)-C(i-1)-P(i-1)(Z(j)-Z(i-1)).
\]
Its complement in the product of the two interval weights gives
the sum for zero-before-one pairs. This computes the cost of either
constant bit and detects additions.
Across blocks a flip costs the product of the class weights.
Check that all modifications are permitted and their total cost is at most \(b\), reading prefixes only at boundaries of marked blocks.
All numbers use \(O(L)\) bits by the weight and order bounds.
Each sequence contributes at most \(2r\) prefix records of scale
\(r\), hence \(O(kr)\) in all. Put scales
\(r\le k^{1/3}\) in the first array and larger scales in the second.
By Lemmas~\ref{lem:path-order} and~\ref{lem:path-blocks} and geometric
summation this uses the stated storage and reads. Store sequence
lengths, initial signs, list identifiers and offsets for the two end
ranges and middle range as \(O(k)\) fixed words. Thus address
translation takes constant word work.

\para{Sampling the blocks}
Select the first eight positions of each block or all if shorter.
Any induced four-vertex path can be mapped to the selection by
placing its vertices in order with the same signs in each block,
using four alternating pairs when needed. All adjacencies are
preserved by the two block rules. Compute the flips on selected
vertices, at most \(64\) per listed pair and \(28\) per block
internally. Guess a binary cotree \(X\) on these vertices. Check a
depth-first push and pop transcript, with two children per internal
node, unique identifiers upon entry and a bijection at the leaves.
This supplies leaf ranges and a postorder.

\para{Ordering the representatives}
Take as a class each sign of a \emph{whole sequence}. Its first
occurrence, necessarily selected, is its representative. We order
the input rows on representatives so as to have \(O(kL)\) changes
between consecutive rows. Call a change in column \(j\) from row
\(i-1\) to row \(i\) an event \((i,j)\), starting from the zero row
and using zero diagonal.

To justify the bound, in a binary cotree follow larger children
to a leaf. The smaller subtrees passed in order and the final
singleton give blocks each of size at most half the total. Each
block sees all later ones by its split label. Give the singleton
either label. Order the blocks first by label, then by original
index, recursing inside each. Rows from blocks \(i<j\) of the same
label agree outside blocks \(i,\ldots,j\) in original order.
Successive such ranges overlap at most twice per label. Thus
inter-block transitions cost at most five times the order per
level, including the one transition between labels. Internal
transitions recurse, giving \(O(kL)\) events on the corrected
representatives. Each flip increases the count by at most four.
On the input rows use a minimum spanning tree in Hamming distance,
doubled and shortcut. This gives at most twice the optimum consecutive
distance, with a further linear cost for the first row. Reject if
the resulting bound fails.

Store the events \(A\) sorted by column then row, with prefix parities
reset per column, in the first array. There is room since
\(|A|=O(kL)=O(k^{4/3})\). Supply the representative order and
\(|A|\) as fixed input words. Two reads at guessed adjacent
indices checked for bracketing, with sentinels, give event membership
or the input bit by parity, using zero before the first event of a
column. This supplies the cross-sequence input tests as well.

\para{Checking adjacencies}
To verify all adjacencies in \(X\), it suffices to check its
representative submatrix and the full row differences between
consecutive selected positions of each class in source order.
Starting at two representatives,
move along one class and then by symmetry the other to recover
any entry. Before changes a difference list consists of the
intervening selected opposite signs of the sequence and the two
endpoints if their sign is one. These lists have linear total
length. Each flip toggles at most four entries. Sort and cancel,
test the listed differences in \(X\) and check their cardinalities.

For the cardinalities use two leaf masses, counting all selected
vertices or only representatives. Compute subtree masses \(M\)
and distances \(D\) from the root, giving each parent-child edge
length the sibling mass times the parent label. Thus \(D(u)\)
counts neighbors of a leaf \(u\) with the given mass. For distinct
\(u,v\) certify a guessed least common ancestor \(z\) by membership
in opposite child ranges \(a,b'\). Within \(a\) the row distance
is \(D(u)-D(a)\) if \(z\) has label zero and
\(M(a)-(D(u)-D(a))\) otherwise. Add the symmetric term within \(b'\).
Exterior columns agree. Each distance or adjacency thus takes
constant certified word work.

On representatives compute the total number \(|A_X|\) of events
of \(X\) from the first degree and successive row distances.
Each oriented representative flip toggles its own event and the
one immediately below if present. Sort and cancel these toggles
to get \(\Delta\). Check each of its \(O(k)\) keys for membership
in \(A\triangle A_X\) by array reads and cotree tests. Require
\[
 |A|+|A_X|-2|A\cap A_X|=|\Delta|.
\]
Together with \(\Delta\subseteq A\triangle A_X\) this gives equality
of the two sets. To compute the intersection, hardwire the keys
of \(A\) into the circuit. This avoids \(O(kL)\) additional indexed
reads. We assign labels to the leaves of \(X\) so that each key
needs only \(O(L)\) gates.

Use the larger-child decomposition on \(X\) again, in original
split order. At a stage of size \(W\), a block of size \(w\) preceded
by \(p\) leaves gets the first \(1+\lceil\log_2(W/w)\rceil\)
binary digits after the point of \((p+w/2)/W\), by flooring.
Its dyadic interval lies in \([p/W,(p+w)/W)\), so codes are ordered
and prefix-free. Concatenate the successive codes of a leaf, with
a parallel string repeating the split bit throughout each code.
By telescoping and halving the length is \(O(L)\). Pad to equal
length. At the first differing bit use the parallel bit on the
zero side, which gives the earlier block's split label. Identical
names give zero. This takes linear gates in the width by a prefix
scan. One traversal constructs the labels, carrying \(W,p\) and
the prefix. A smaller child starts a new stage, and the continuing
child increases \(p\), coding the final singleton separately.
Bit lengths and a shift comparison determine the code length.
Expose the representative labels in fixed order. Two comparisons
per fixed event, using zero for row zero, and summing the indicators
compute the intersection in \(O(kL^2)\) gates.

\para{Circuit size}
All remaining work takes \(O(k)\) word steps and constantly many
sorts of \(O(k)\) records. Guess sort permutations and check adjacent
order. A permutation network on \(n\) padded positions uses
\(O(n\log n)\) switches. Indeed, pair inputs and outputs and
alternate colors on the cycles of their degree-two bipartite
incidence graph to route half the items through each recursive
network. Each switch costs \(O(L)\) gates. For memory accesses
sort the guessed trace by address and time and check initialization
and successive values, including the fixed input words. Arithmetic,
shifts, multiplication and long division take \(O(L^2)\) gates per
step. Check all length and read bounds, padding unused slots with
sentinels. This proves the gate bound.

An accepting computation gives a permitted correction of cost at most \(b\) whose sample realizes the guessed cotree.
Every induced \(P_4\) in the corrected graph would occur in the sample, so the correction is feasible.
Conversely, the optimum of Lemma~\ref{lem:path-blocks} and a cotree of its sample provide accepting guesses within the stated bounds.
\end{proof}

\subsubsection{Encoding Indexed Reads as Row Choices}

The remaining task is to encode this verifier as a \(P_4\)-free edge modification instance. As an intermediate step, we replace the indexed reads of Lemma~\ref{lem:arrays} by choices of words, one from each row of a table. Each offered word occupies a distinct column of its row. The crucial restriction is that no two columns occur together in more than one row; this will enable us to control the score of a cograph in the graph encoding below.

\begin{lemma}[Encoding Indexed Reads as Restricted Row Choices]\label{lem:path-rows}
In polynomial time we can replace the two arrays and circuit of Lemma~\ref{lem:arrays} by a table with \(O(k)\) rows and \(O(k)\) columns and a circuit of \(O(kL^2)\) gates.
Each row offers \(O(\sqrt k)\) words of common width \(w=O(L)\) in distinct columns, including an inactive word.
Any two columns occur together in at most one row.
The original circuit accepts if and only if the new circuit accepts some choice of one offered word per row.
\end{lemma}

\begin{proof}
For the first array, use the expander of Bauwens and Zimand~\cite[Theorem~1.1]{BZ26}.
For a request limit \(Q=O(k)\) it gives \(O(Q)\) buckets, left degree
\(L^{O(1)}\), and at least \(a\) neighbors for every set of \(a\le Q\)
addresses. Place each keyed record in every neighboring bucket.
Hall's theorem assigns distinct requested keys to distinct buckets.
Require identical answers on repeated keys and equality of the
sorted distinct keyed requests and sorted active supplies.
This uses \(O(k^{4/3}L^{O(1)})\) entries. If the array is smaller
than the limit, use one bucket per entry.

For the second array use the polynomial evaluations of
Section~\ref{sec:read-check}, with one record per coefficient.
For \(Q=\Theta(k^{2/3})\) reads, use an even degree \(D=k^{o(1)}\)
and \(Qk^{o(1)}\) buckets with expansion at least \(aD/2\) up to
\(a=Q\) groups (see Lu, Oliveira and Zimand~\cite{LOZ22} and Bauwens and Zimand~\cite[Theorem~4.6]{BZ26}). Use a padded left universe
of polynomial size in \(k\) and a binary field with \(O(L)\)-bit
elements accommodating the records and \(D\) points.
Group \(D/2\) records as coefficients, padding the last group.
Send to each neighbor a packet giving the group, point index and
evaluation. This costs at most twice the number of records plus
\(D\) packets. Hall's theorem matches \(D/2\) copies of each
requested group to distinct buckets. Guess the coefficients and
\(D/2\) distinct point indices for each distinct requested group.
Evaluate and compare the sorted packet multiset with all active
supplies. Interpolation forces the coefficients. Check each read
against the appropriate coefficient, ensuring consistent guesses
throughout the group. This also verifies adaptive traces. The
\(O(QD^2)\) field operations take \(k^{2/3+o(1)}\) gates.

Split every bucket into rows of at most \(\lceil\sqrt k\rceil\)
entries plus inactivity. This preserves completeness, and every
active supply still has a valid key and value. There are \(O(k)\)
buckets and \(O(k^{3/2})\) entries in total, hence \(O(k)\) rows.
The sorts on their supplies fit the \(O(kL^2)\) gate bound.
For \(r\) rows of maximum length \(s\), let \(q\) be the least
power of two at least \(\max\{2,s,\sqrt r\}\). Over the field
of order \(q\), assign each row a distinct line \(y=ax+b\) and
its choices distinct points on the line. The \(q^2=O(k)\) points
are the global columns. Two columns occur together in at most one
row, since two points determine a unique line.
\end{proof}

\subsubsection{Score Bounds for Cograph Encodings}

For an input graph \(G\) and a cograph \(J\) on the same vertices
define the score to be
\[
 |E(G)\cap E(J)|-|E(J)\setminus E(G)|.
\]
The cost of the changes equals \(|E(G)|\) minus the score. Thus we can encode acceptance by requiring a cograph of sufficiently large score. To build a graph encoding the circuit and table of Lemma~\ref{lem:path-rows}, we establish two bounds. The first relates the score of the part representing the circuit to a domination number; the second bounds the score that can be gained by connecting vertices representing choices to multiple columns.

\begin{lemma}[Cograph Score via Domination in \(C_4\)-Free Bipartite Graphs]\label{lem:star-forest}
If \(G\) is bipartite without a four-cycle, the maximum score for
deletion and for editing equals \(|V(G)|-\gamma(G)\), where
\(\gamma(G)\) is the domination number. A spanning star forest,
allowing isolates, attains this score by deletions.
\end{lemma}

\begin{proof}
A maximum spanning star forest has \(|V(G)|-\gamma(G)\) edges,
by taking its centers as dominators or assigning each noncenter
to a neighboring dominator. We prove by induction that the retained edges contain a spanning star forest whose number of edges is at least the score. Disconnected cographs split into components. Otherwise take
a join split \(A,B\), treating order at most one directly. If no
crossing edge is retained, recurse inside the shores.

Choose a nontrivial component of the retained crossing edges with
shores \(A',B'\) of sizes \(a,b\) and \(e\) edges. Each shore is
independent in \(G\) by connectivity and bipartiteness. A vertex
in \(A\setminus A'\) has at most \(b\) neighbors in \(A'\), since
their nonempty neighborhoods in \(B'\) are disjoint by four-cycle
exclusion. Discard these edges against the \(b\) additions from
that vertex to \(B'\), and symmetrically on the other side.
Within the component \(ab-e\) crossing edges were added, so its
crossing edges contribute \(2e-ab\) to the score. For
\(a=1\) take the whole star. Otherwise any two \(A'\)-degrees into
\(B'\) sum to at most \(b+1\), giving \(2e\le a(b+1)\) by summing.
One incident edge per member of \(A'\) gives a star forest with
\(a\ge2e-ab\) edges. Recurse on the remaining vertices. All charged
additions are distinct.
\end{proof}

The second estimate concerns the columns of the table.
We represent a column by a vertex and a bit value by a vertex called a token.
The quantity \(g_v\) below is the contribution of the pairs between a token \(v\) and the columns to the score.
We bound the total positive contribution from tokens adjacent to several columns.

\begin{lemma}[Bounding Token Gains from Multiple Columns]\label{lem:path-offers}
In a cograph distinguish \(m\) vertices as columns and some other
vertices as tokens. Give each token \(v\) an offer set \(I_v\)
of columns, with any two columns offered together to at most \(p\)
tokens. Let \(S_v\) be its column neighbors and
\(g_v=2|I_v\cap S_v|-|S_v|\). Then
\[
 \sum_{v:\,|S_v|\ge2,\ g_v\ge1}g_v\le36pm .
\]
\end{lemma}

\begin{proof}
Order the columns from left to right in a binary cotree. List \(S_v\)
by ascending from \(v\) and concatenating the nonempty sibling
column lists at joins, each in column order. At most \(18m\)
different unordered pairs ever occur one or two positions apart
in these concatenations. Within a sibling list they are that close
globally, giving at most \(2m\). For the other pairs keep the root
paths to columns. At a branching node specify the node and the side
supplying the list, at most \(2m-2\) choices for \(m>0\). At a unary
node specify its nonempty column set, at most \(2m-1\) choices by
suppressing unary nodes. Equal sets lie on a chain with no intervening
column branches. Either specification fixes the list and its
continuation above that node. The last two entries and first two
of the continuation give at most four crossing pairs per specification.

Among \(s=|S_v|\) entries mark the \(a\) offered ones. Counting runs
gives at least \(2a-s-1\) consecutive marked pairs. If \(2a-s=1\)
and \(s\ge2\), the average gap of marks is at most
\((s-1)/(a-1)=2\). Thus each positive summand is at most twice
the number of short marked pairs in its list. Sum using their
multiplicity bound \(p\).
\end{proof}

\subsubsection{Graph Encoding of Row Choices and Circuits}

Take the circuit and table of Lemma~\ref{lem:path-rows}, with \(r\) rows and common word width \(w\ge1\).
We represent a chosen word by its column and use two vertices per bit to communicate the word's value to the circuit. The construction is designed so that the target score is attainable exactly when each row chooses one offered word and the resulting choices satisfy the circuit. The two score bounds established above are used to exclude unintended ways of attaining the target.

Introduce a variable for each bit of each row. Convert the circuit
to clauses of width at most three using a variable per gate and
requiring acceptance. Remove tautologies and repeated literals,
rejecting empty clauses. For each row bit \(z\) create
two vertices \(t_{z,0},t_{z,1}\), called tokens. Add two clauses
\[
 z\lor\operatorname{free}(t_{z,1}),\qquad
 \neg z\lor\operatorname{free}(t_{z,0}).
\]
Each such clause has one ordinary literal and a link to its token.
The graph will determine which tokens are free. Discard variables
that occur in no clause.

For a variable with \(a\) ordinary literal occurrences use a cycle
of length \(6a\), with a separate six-position segment per occurrence.
Join each clause vertex to its own port at offset zero for a positive
literal and four for a negative one, counting from zero. Let \(F\)
be the graph of cycles and clauses excluding tokens, \(n=|V(F)|\),
and \(D_0\) one third of the number of cycle vertices.

Put \(c=16\), \(P=8\), and \(\lambda=c+P-1=23\).
Use independent groups of false twins and complete joins for the
following adjacencies. Each column \(j\) has a complete bipartite
graph on shores \(A_j,B_j\) of sizes \(H_1,c\), respectively.
The column graphs are pairwise anticomplete. Each row has \(P\)
vertices called parents, seeing \(B_j\) at every column offered
to the row. A token sees those \(B_j\) where the word offered to
its row has its value at the given bit. Each token also sees all
parents of its row, its clause vertex and \(\lambda\) private leaves.
There are no other edges.
Put \(p=P+2w\) and \(H_1=10^6(P+w+p+1)\).

Let \(A_*\) count all edges within the column graphs.
The following score bound combines the estimates of Lemmas~\ref{lem:star-forest} and~\ref{lem:path-offers}.
The equality case will recover a choice of words accepted by the circuit.

\begin{lemma}[Score Bound and Acceptance Equivalence]\label{lem:path-score}
For the graph constructed above, the score of any cograph obtained by deletion or editing is at most
\[
 T=A_*+n-D_0+r(Pc+2w\lambda+w).
\]
For either type of modification, equality is attainable if and only if the circuit accepts a choice of one offered word per row.
\end{lemma}

\begin{proof}
Given legal choices satisfying the circuit, put the parents of
each row and one matching token per bit on the \(A_j\) side of
the chosen column. Keep their links to \(B_j\) and the edges from
the placed tokens to their parents. The enlarged \(A_j\) side now
induces disjoint complete bipartite graphs and isolates. Joining
it to \(B_j\) preserves the cograph property. Isolate the private
leaves of placed tokens. All other tokens are free.

On \(F\), free tokens and their leaves take a spanning star forest.
Its centers are the free tokens and the cycle positions congruent
to zero modulo three for true variables and one for false variables.
Each clause is dominated by a true port or a free
neighbor. In particular, the clause of the placed token for a
bit \(z\) has a true ordinary literal, while its other clause sees
the free token. Assign each noncenter to an adjacent center. This earns \(n-D_0\)
plus \(\lambda\) per free token. Placed tokens earn
\(c+P=\lambda+1\) each, giving \(T\) by deletions.

Conversely, in an optimum synchronize each of the disjoint false-twin
groups (the shores, parent groups and private leaf sets), retaining
independence and uniform exterior adjacencies.
The averaging argument of Lemma~\ref{lem:path-rules} permits this, and later synchronizations preserve earlier ones.
Call a token free if it retains its private leaf edges.
Otherwise all these edges are lost. Let \(f,a\) count free and
nonfree tokens, respectively. We bound the score by counting
retained edges and subtracting the cost of specific additions.
Any additions left uncounted only decrease the score.

\para{Formula}
First omit the clause of each nonfree token and restrict to the remaining
formula, free tokens and two leaves per free token. This input is
bipartite without four-cycles. Ports and tokens can lie on the same
side, each clause meets each cycle at most once, and no two clauses
share a port. Cycle positions of residue two modulo three have
pairwise disjoint closed neighborhoods within the cycles and no
external neighbors. Each free star requires a dominator in itself.
Thus the domination number is at least \(D_0+f\) on \(n-a+3f\)
vertices. Lemma~\ref{lem:star-forest} bounds the score on this
restriction by \(n-a-D_0+2f\). The remaining \(\lambda-2\)
leaves per free token add at most \(f(\lambda-2)\), giving
\(n-a-D_0+f\lambda\).

An omitted clause \(v\) has just its port \(x\) and token \(t\)
as input neighbors. If both links survive and \(t\) sees any \(B_j\),
the path \(x,v,t,B_j\), using a representative of the shore, forces
an addition on \(xt,xB_j\) or \(vB_j\). These are distinct across
clauses by their private ports, and all lie outside the restriction.
Thus the \(a\) omitted clauses bring the bound to
\(n-D_0+f\lambda\), plus at most one extra unit for each nonfree
token seeing no \(B_j\). We count these extra units with the
nonfree tokens. Further leaf charges use only the \(\lambda-2\)
leaves outside the restriction.

\para{Columns}
Directly mark columns incident with any altered relation between
shores involving an \(A\)-shore, including within a column. Each
such change costs at least \(cH_1\) and marks at most two columns.
Two unmarked \(B\)-shores cannot see each other by the path through
their \(A\)-shores. A directly marked \(B_i\) sees at most one
directly unmarked \(B_j\), since two such \(B_j,B_l\) would give
the path \(A_j,B_j,B_i,B_l\). Mark these additional columns too.
With \(m\) marked columns the score among shores is at most
\(A_*-cH_1m/4\). Each remaining column is intact and isolated from
the other columns. Call it clean. An individual seeing just one
shore of a clean column can see no other column, by the path through
its two shores and that other neighbor. Seeing both shores costs
at least \(H_1-c\) on this column.

Apply Lemma~\ref{lem:path-offers} on representatives of the marked
\(B\)-shores, including individual parents as tokens.
By Lemma~\ref{lem:path-rows}, two columns occur together in at most one row, so at most \(P+2w=p\) individuals are offered both columns.
The scores
to these shores are \(cg_v\). Set aside the positive such scores
with at least two marked neighbors. This costs at most \(36cpm\)
in total and leaves column score at most \(c\) per individual.
In particular, seeing any \(A\)-shore leaves score at most
\(2c-H_1\), since every further clean column seen must then
have both shores adjacent.

\para{Free tokens}
An addition from a free token's leaves to a shore costs at least
\((\lambda-2)c\) outside the restriction, covering its possible
\(c+P\) gain. Assign each remaining free token seeing a marked
\(B_j\) to one such column. For \(l\) assigned there the net gain
is at most
\[
 (c+P)l-(\lambda-2)\binom l2\le 2(c+P).
\]
Indeed two nonadjacent tokens sharing that shore require a cross
addition by the path from a leaf through its token and the shore
to the other token. For adjacent tokens use their two leaves as
ends. Since the leaves of each star are twins, either case requires
at least \(\lambda-2\) additions outside the restriction between the
two stars. Distinct pairs of stars therefore pay independently.
No remaining free token can see just a clean \(B\)-shore, by the path
from a leaf through the token and both shores. Seeing any \(A\)-shore
costs more than all its possible gains.

A free token seeing no column but retaining its parents either pays
for these edges by a leaf-to-parent addition or its parents see no
\(B\)-shore, by the path from a leaf through the token and a parent
to that shore. In the latter case the same pairwise argument at a
common parent gives \(Pl-(\lambda-2)\binom l2\le P\) per row.

\para{Nonfree tokens and parents}
For each nonfree token we allow \(\lambda\) units.
Call it rewarded if it retains its parents and its column neighbors
are precisely the vertices of one offered shore \(B_j\).
It earns \(\lambda+1\). Otherwise, after the marked allowance,
its column score is nonpositive or at most \(c\) with parent edges
lost. Indeed an \(A\)-shore is prohibitive and positive remaining
score requires a single offered \(B\)-shore. A nonrewarded token
has a strict deficit even counting the possible extra clause unit,
since \(\max\{P,c\}+1<\lambda\).

It remains to account for the parents and the extra unit earned by
each rewarded token. After the marked allowance the parents earn
at most \(Pc\) per row,
strictly less when they see no \(B\)-shore even with the free-token
allowance \(P\). Seeing any \(A\)-shore leaves at most \(2c-H_1\)
per parent, absorbing even \(2w\) bonuses strictly. In other rows
allow one bonus per bit. If both tokens are rewarded they use
different columns. If the parents miss one of the two shores,
the path from that shore through its token and a parent to the
opposite token forces the token-to-token addition, paying the excess.
Otherwise both columns must be marked. Assign the excess to one
such column \(j\), naming its token.

Order the rows. At each \(j\) the first assigning row costs at most
\(w\) extra. Choose in it the opposite token \(t'\) of an assigned
bit, rewarded elsewhere. For any later assignment with named token
\(t\), take a first-row parent \(u\). The path \(t',u,B_j,t\)
forces an addition \(ut\) or \(t't\). These cross-row additions
are distinct since the later endpoint identifies its assignment,
and disjoint from within-bit, formula and leaf charges.
Since \(f+a=2wr\), the score is at most
\[
 T-\bigl(cH_1/4-36cp-2(c+P)-w\bigr)m .
\]
The coefficient is positive by the choice of \(H_1\).

\para{Equality}
Suppose now that the score is \(T\). All columns are clean and each parent
group sees just one offered shore \(B_j\). A rewarded token cannot
use another column, since the two shores with the token and a parent
would induce a path. Thus at most one token per bit is rewarded.
Equality requires one such token per bit, of the chosen value.
The other is free by the strict deficit. A surviving link from a
rewarded token to its clause forces at least \(c\) additions from
the clause to a shore, by the path through both shores of the
column. The clause calculation charged at most one. Thus no such
link survives.

Apply Lemma~\ref{lem:star-forest} again with all formula vertices,
free tokens and two leaves each. Equality requires a dominating
set of size \(D_0+f\). The disjoint cycle and star requirements
leave no selected clause. Each free star selects its center, and
domination internally on each cycle forces all gaps exactly three.
Phases zero and one give true and false. Phase two supplies no
selected port and permits either value. All ordinary clauses hold.
The clauses of the rewarded tokens force the bits of the chosen
words, proving acceptance.
\end{proof}

It remains to translate the score threshold into the output parameter and count the vertices.

\begin{lemma}[Near-Linear Vertex Kernels for \(P_4\)-Free Edge Deletion and Editing]\label{lem:path-kernel}
Both \(P_4\)-free edge deletion and \(P_4\)-free edge editing admit kernels on \(O(kL^2)\) vertices.
\end{lemma}

\begin{proof}
Apply Lemmas~\ref{lem:arrays} and~\ref{lem:path-rows} and construct the graph \(J\) of Lemma~\ref{lem:path-score}.
Set \(K=|E(J)|-T\), returning a fixed no-instance if \(K<0\).
A correction of \(J\) costs at most \(K\) precisely when its score is at least \(T\).
By Lemma~\ref{lem:path-score} this is possible exactly when the circuit accepts a choice of one offered word per row, which in turn is equivalent to feasibility of the input.

There are \(O(k)\) rows and columns and \(w,H_1=O(L)\).
Thus the column graphs, parents, tokens and their private leaves use \(O(kL)\) vertices.
The circuit has \(O(kL^2)\) gates, so the clauses and variable cycles together use \(O(kL^2)\) vertices.
All steps take polynomial time.
\end{proof}

\subsection{Proof of the Upper-Bound Meta-Theorem}\label{sec:upper-combine}
\begin{proof}[Proof of Theorem~\paperref{thm:intro-upper}{1}]
First consider the general case in which \(t\ge3\) and some edge belongs to every maximum clique of \(H\).
If \(h\ge4\) and the optimum equals \(\tau_H(G)\) for every input graph \(G\), Lemma~\ref{lem:hitting-kernel} gives \(O(k^{(h-1)/2}\sqrt L)\) vertices.
For \(K_t\) this equality holds for deletion and editing, since each clique must lose an edge and deletions cannot create cliques.
For \(h=3\) we have \(H=K_3\), and Lemma~\ref{lem:triangle-kernel} gives \(6k\) vertices.

The only connected noncomplete graphs on at most four vertices containing a triangle are the paw and the diamond.
The paw has a unique maximum clique, and the two maximum cliques of the diamond share an edge.
For paw deletion and editing, Lemmas~\ref{lem:paw-test} and~\ref{lem:matrices} with \(B=k^2\) give \(O(k)\) vertices.
For diamond deletion, Lemmas~\ref{lem:diamond-deletion-test} and~\ref{lem:matrices} with \(B=k^2L\) give \(O(k\sqrt L)\) vertices.

For diamond editing and prison deletion, Lemmas~\ref{lem:diamond-editing-test} and~\ref{lem:prison-deletion-test} give \(B=k^5L\).
Since the prison has a unique maximum clique, Lemma~\ref{lem:matrices} applies to both tests and gives \(O(k^{5/2}\sqrt L)\) vertices.

Lemma~\ref{lem:path-kernel} gives \(O(kL^2)\) vertices for \(P_4\)-free edge deletion and editing.
By self-complementarity of \(P_4\), the deletion bound also holds for completion.
\end{proof}
\ifSubfilesClassLoaded{\paperreferences}{}
\end{document}

\documentclass[main.tex]{subfiles}
\begin{document}
\ifSubfilesClassLoaded{\setcounter{section}{3}}{}
\section{Lower Bounds}\label{sec:lower}
We prove Theorem~\paperref{thm:intro-lower}{2} using the table-lookup approach outlined in Section~\paperref{sec:techniques}{1.3}. Section~\ref{sec:lookups} establishes a general lower bound in terms of the number of allowed tables. We adapt the collision argument of Fomin and Golovach~\cite{FG26} to restricted table families, using canonical descriptions of affine hulls to obtain polynomially verifiable certificates of circuit unsatisfiability. The remaining task is to construct graph encodings supporting large table families at a prescribed modification budget.

Section~\ref{sec:lower-app} gives a general construction exploiting the vertices common to all maximum cliques of \(H\). Section~\ref{sec:diamond-lower} obtains stronger lower bounds for the diamond by encoding information in the costs of deletions and in the choices of inserted edges, respectively. Section~\ref{sec:module-lower} gives a different construction for \(P_4\), which extends to any \(H\) containing a module inducing \(P_4\). Finally, Section~\ref{sec:lower-combine} combines the reductions with the general lower-bound argument.
\ifSubfilesClassLoaded{Here \(\log\) denotes the base-two logarithm.
Write \(t=\omega(H)\), let \(s\) be the number of
vertices common to all maximum cliques of \(H\), and put
\(q=\max\{3,s\}\), \(L=\log_2(k+2)\) and \(R=(\log_2 L)/L\). A diamond is \(K_4\) minus an edge. False twins have identical open neighborhoods.
\moduledef\ We allow \(M=V(H)\).}{}

\subsection{Lower Bounds via Table Lookups and Kernel Collisions}\label{sec:lookups}
Let \(T\in\{0,1\}^n\) be a Boolean table with entries indexed from zero. A Boolean circuit \(C\) has free inputs, a success bit, and \(a=\lceil\log n\rceil\) address bits. An input is successful if the success bit is one. Write \(E(C)\) for the set of addresses emitted on successful inputs, interpreting the address bits as a binary integer modulo \(n\). A \emph{lookup reduction} maps \(C,T\) to an instance \((G,k)\) satisfying
\[
 (G,k)\text{ admits a solution}
 \quad\Longleftrightarrow\quad
 T_i=1\text{ for some }i\in E(C).
\]

We measure the size of the lookup construction by a scale \(m\), with table length \(n=m^{\Theta(1)}\). We allow all circuits of fan-in at most two with at most \(m^\delta\) inputs and gates in total, for some fixed \(\delta>0\). The allowed tables form a polynomial-time recognizable family \(\mathcal T_m\) independent of \(C\). Given any sufficiently large \(x\), we can find a scale \(m\in[x,x^{O(1)}]\) and its construction parameters in time polynomial in \(x\).

The amount of information encoded by such a reduction is measured by \(\log|\mathcal T_m|\), rather than by the table length alone. These quantities agree when all binary tables are allowed, but restricting the table family can be useful for imposing structural properties on the constructed graph. The following lemma summarizes the guarantees of our graph constructions; it is proved in Section~\ref{sec:lower-combine}.

\begin{lemma}[Lookup Reductions and Information Bounds]\label{lem:reductions}
For each row below and each indicated type of modification, there is a deterministic polynomial-time lookup reduction as above.
As \(m\) grows, \(k\to\infty\) and \(\log|\mathcal T_m|=\Omega(F(k))\)
uniformly over all allowed pairs \(C,T\).
\begin{center}
\normalfont
\begin{tabular*}{\linewidth}{@{\extracolsep{\fill}}lll@{}}
\toprule
Condition on \(H\) & Modification & \(F(k)\)\\
\midrule
\(t\ge3\) and \(s\ge2\) & Deletion, editing & \(k^{q-1}R^{2(q-3)}\)\\
Diamond & Deletion & \(k^2L\)\\
Diamond & Editing & \(k^4\exp(-2c\sqrt L)\)\\
A module inducing \(P_4\) & Deletion, editing, completion & \(kL\)\\
\bottomrule
\end{tabular*}
\end{center}
\noindent
Here \(c>0\) is an absolute constant. The first three rows allow all binary tables of the specified length, while the last row uses a restricted family of tables.
\end{lemma}

Before constructing these reductions, we explain how a collision between kernel outputs yields information about a circuit. Fix an allowed circuit \(C\). If the number of possible kernel outputs is smaller than \(|\mathcal T_m|\), two distinct allowed tables have identical kernel outputs and therefore yield the same yes/no answer. In particular, if \(E(C)=\{i\}\), the two tables must agree at \(i\). Any address at which they differ can thus be excluded as the unique successful address. The collision need not be found deterministically: it is enough to guess two tables and verify their common output in polynomial time.

The following lemma turns these exclusions into a pruning procedure. A generator is a Boolean circuit with a success bit and \(D\) output bits. A string is a successful output if the generator produces it on some input with the success bit set.

\begin{lemma}[Unique-Output Preservation in Certified Lists]\label{lem:prefix}
Fix a sufficiently large scale \(m\).
Suppose there is a verifier running in time polynomial in \(m\) with the following properties.
For every allowed circuit \(C\), it accepts a certificate for at least one pair of distinct allowed tables.
If \(E(C)=\{i\}\), every pair it accepts agrees at \(i\).

Let a generator be given for which truncating the output to any prefix and applying any affine map to \(a\) bits gives an allowed address circuit.
In time polynomial in \(m\) and the generator size, we can guess and verify a list of at most \(2^{2a}\) strings of length \(D\).
Some list always passes verification.
If the generator has a unique successful output, every list passing verification contains it.
\end{lemma}

\begin{proof}
We construct a list of candidate outputs one bit at a time, starting with the empty prefix and extending each retained prefix by both bits. To keep the list small, whenever it contains at least \(2^{2a}+1\) prefixes of length \(j\), guess an affine map from \(\mathbb F_2^j\) to \(\mathbb F_2^a\) and check that their images cover the codomain. This ensures that a difference between two allowed tables corresponds to a prefix that can be removed. Such a map always exists: the images of distinct prefixes under a random
affine map are pairwise independent and uniform. For each target the
variance of its number of preimages in the list is at most the mean.
By Chebyshev's inequality the probability of missing it is at most
\(2^a/(2^{2a}+1)\).
Summing over all targets gives a bound below one.

Compose the generator, the truncation to length \(j\), and the affine map to obtain \(C\), preserving the success bit. Verify a certificate for two distinct allowed tables and remove a candidate prefix whose image modulo \(n\) is an address at which they differ. Surjectivity on the candidates guarantees such a prefix even when \(n\) is not a power of two. If the generator has a unique successful output, \(E(C)\) consists of the image of its prefix modulo \(n\). By the verifier's guarantee, the two tables agree at this address, so that prefix is never removed. Repeating with a fresh map at each deletion leaves at most \(2^{2a}\) candidates at each length.
There are at most \(2^{2a+1}\) prefixes after each extension, so
this also bounds the number of deletions per length. A valid
transcript exists even when the generator has no successful output
or has several. The generator itself is fixed before pruning and
does not receive the list of candidates.
\end{proof}

The pruning procedure guarantees retention only when a generator has a unique successful output; an arbitrary circuit can have many satisfying assignments. We overcome this difficulty by constructing generators whose outputs describe affine spaces. For a nonempty set of satisfying assignments, the affine hull is uniquely determined; after adding a leading coordinate equal to one, we obtain a canonical description through a reduced row echelon matrix. Applying Lemma~\ref{lem:prefix} to these generators lets us retain this description even when the given circuit has many satisfying assignments. We use it to successively decrease their affine dimension while preserving nonemptiness.

\begin{lemma}[Vertex Kernel Lower Bounds from Lookup Reductions]\label{lem:lookup-bound}
Suppose a fixed \(H\)-free edge modification problem admits a deterministic polynomial-time lookup reduction with the scales, circuits and table families specified above.
Suppose \(k\to\infty\) and \(\log|\mathcal T_m|=\Omega(F(k))\) uniformly over the allowed pairs \(C,T\), where \(F(k)\to\infty\).
Unless \(\NP=\coNP\), the problem admits no kernel on \(o(\sqrt{F(k)})\) vertices.
\end{lemma}

\begin{proof}
\para{Obtaining verifiable collisions}
Suppose a kernel has \(v=o(\sqrt{F(k)})\) vertices. Using the encoding convention for kernels, number its output vertices consecutively and cap its output parameter \(K\) at \(\binom v2\). The upper triangle of the adjacency matrix, the order and the output parameter take \(\binom v2+O(\log(v+2))=o(F(k))\) bits. This is \(o(\log|\mathcal T_m|)\) uniformly over \(C,T\), even if the input parameter \(k\) depends on both. Thus, at every sufficiently large scale and for every allowed \(C\), there are fewer possible outputs than allowed tables.

We can guess two distinct allowed tables with identical outputs and verify the collision by running the construction and the kernel on both tables. If \(E(C)=\{i\}\), the two tables must agree at \(i\), since the answers to the two instances are exactly their bits at \(i\).

\para{Retaining the affine hull}
Thus two distinct tables and their common kernel output give the certificate required in Lemma~\ref{lem:prefix}. We use the resulting lists to certify circuit unsatisfiability, maintaining the invariant that the added constraints preserve at least one satisfying assignment if any exist.

Given a circuit on \(d\) variables, we run \(d+1\) rounds. In each round let \(X\subseteq\mathbb F_2^d\) consist of the satisfying assignments obeying all parity equations imposed so far. For each
\(1\le i\le d+1\), use a generator that guesses \(i\) rows
\((1,x)\), checks \(x\in X\) for each row and tests linear
independence. On success it outputs their reduced row echelon form.
If \(X\ne\varnothing\), one of the generators uses as \(i\) the rank of \(\{(1,x):x\in X\}\). Every successful choice for this generator is a basis of the same linear space, so its reduced row echelon form is unique. The section of its row space at first coordinate one is precisely \(\{(1,x):x\in\operatorname{aff}(X)\}\), where \(\operatorname{aff}(X)\) is the affine hull of \(X\); the coefficients of such a linear combination sum to one.

Apply Lemma~\ref{lem:prefix} to each generator. Retain only full-rank
reduced row echelon matrices with nonzero first column. Intersect
their row spaces with the hyperplane of first coordinate one and
drop that coordinate. This gives at most \(M=(d+1)2^{2a}\) nonempty
affine spaces, including the affine hull of \(X\) if \(X\ne\varnothing\).

\para{Reducing the affine dimension}
We now either detect a satisfying assignment or impose a parity constraint that decreases the affine dimension of \(X\). For each candidate space of dimension at most \(\lceil\log M\rceil+1\), enumerate its at most \(4M\) points and reject if any belongs to \(X\). Guess a linear functional nonconstant on every remaining space and check this on a basis of each direction space. A random functional is
constant on a space of dimension \(b\) with probability \(2^{-b}\),
so the union bound guarantees a suitable choice. Add the parity
equation requiring this functional to vanish. If \(X\ne\varnothing\)
and the round has not rejected, its affine hull is among the remaining
spaces. The functional takes both values on \(X\), since constancy
would extend to its affine hull. Consequently the new set remains nonempty and its affine dimension strictly decreases.

A satisfiable circuit cannot finish \(d+1\) rounds, since its initial affine dimension is at most \(d\) and a nonempty affine space cannot have negative dimension. An unsatisfiable circuit admits a transcript completing all rounds: the pruning and the choice of each functional can always be carried out, and no candidate point can trigger rejection. 
\para{Polynomial verification}
Checking the original circuit, the parity equations and row reduction takes
polynomially many gates in the input length, and \(D\le(d+1)^2\).
The affine map adds \(O(aD+a)\) gates. For input length \(N\), choose
one scale \(m\in[N^\eta,N^{O(\eta)}]\) for all rounds. Since \(a=O(\log m)\),
a sufficiently large fixed \(\eta\) ensures that every address circuit
fits the size bound \(m^\delta\). The lists, tables and
transcripts still have polynomial length since \(2^a<2n\). Handle
finitely many small input lengths by exhaustive search.
This puts circuit unsatisfiability in \(\NP\) and hence implies \(\NP=\coNP\).
\end{proof}

\subsection{General Lookup Construction via Clique Covers}\label{sec:lower-app}

Throughout this subsection assume \(t\ge3\) and \(s\ge2\), where \(t,s,q\) are as in Section~\paperref{sec:consequences}{1.2}. We encode a table lookup as a vertex selection problem: the selected vertices must hit certain cliques of a graph. We then exploit the vertices common to all maximum cliques of \(H\) to translate the vertex selections into edge modifications. The following lemma gives the resulting lookup reduction, establishing the first row of Lemma~\ref{lem:reductions}.

\begin{lemma}[General Lookup Reduction via Clique Covers]\label{lem:common-lookup}
Suppose \(t\ge3\) and \(s\ge2\).
For \(H\)-free edge deletion and editing there is a deterministic polynomial-time lookup reduction with \(k=\Theta(m)\) and
\[
 n=\Theta\bigl(k^{q-1}R^{2(q-3)}\bigr).
\]
It allows all binary tables of length \(n\) and circuits of size at most \(\sqrt m\).
\end{lemma}

Put \(D=q-1\) and call a set of vertices hitting every \(D\)-clique a \emph{cover}. We first show how to use such covers to construct edge modification instances. For completeness, a successful lookup must give a cover of all \(D\)-cliques; for soundness, it suffices to recover a set hitting a specified subset of those cliques. This distinction gives us flexibility in the subsequent graph constructions.

\begin{lemma}[Encoding Clique-Cover Constraints by Edge Modification]\label{lem:clique-cover-lower}
Let \(B\) be a \(K_q\)-free graph. Designate some of its \(D\)-cliques
and assign each a distinct edge of that clique. In polynomial time we
can construct a graph \(G\) with the following properties.
\begin{itemize}
\item If \(B\) has a cover of size at most \(k\), then at most \(k\)
edge deletions suffice to make \(G\) induced-\(H\)-free.
\item If at most \(k\) edits suffice to make \(G\) induced-\(H\)-free, then
at most \(k\) vertices hit all designated cliques of \(B\).
\end{itemize}
\end{lemma}

\begin{proof}
The construction attaches copies of \(H\) to the designated cliques and uses a common edge of the maximum cliques to control the surviving copies. Let \(S\) be the intersection of all maximum cliques of \(H\), and choose an edge \(e\) in \(S\). If \(s\ge3\), let \(T_0=S\). Otherwise
extend \(e\) to a triangle \(T_0\) in a maximum clique. Thus
\(|T_0|=q\), and every \(t\)-clique of \(H\) containing an edge of
\(T_0\) other than \(e\) contains all of \(T_0\). Indeed, it already
contains \(S\), and for \(s=2\) the edge supplies the third vertex.

Add a universal vertex \(z\) to \(B\). Each designated \(D\)-clique together with \(z\) forms a \(q\)-clique; extend it to an induced copy of \(H\), identifying these \(q\) vertices with \(T_0\) and the assigned edge with \(e\). Use fresh vertices for each extension and add no other edges.

For a cover \(X\) of \(B\), delete \(zx\) for each \(x\in X\). We next show that these deletions also exclude induced copies of \(H\) using vertices from different extensions. No \(q\)-clique remains on \(V(B)\cup\{z\}\), since each such clique
consisted of \(z\) and a \(D\)-clique of \(B\). Since \(t\ge q\),
each surviving \(t\)-clique contains a fresh vertex and hence lies in
a single extension. Its only possible edge on \(V(B)\cup\{z\}\) is
the assigned edge, since any other such edge would force the whole
\(T_0\) to survive. The assigned edges are distinct, so two
\(t\)-cliques sharing an edge lie in the same extension. All maximum
cliques of an induced \(H\) would therefore lie in one extension.
Yet each extension has fewer \(t\)-cliques than \(H\), since it lost
at least one containing \(T_0\) and gained none.

Conversely, every designated copy must contain a changed pair. We recover a vertex selection by choosing, for each changed pair within \(V(B)\cup\{z\}\), an endpoint other than \(z\).
A changed pair with a fresh endpoint belongs to at most one designated
copy, in which case choose any vertex of its designated clique. These
vertices hit all designated cliques.
\end{proof}

We now construct the graph to which Lemma~\ref{lem:clique-cover-lower} will be applied. For \(q=3\), a cover is simply a vertex cover. In this case, ordinary Boolean constraints can be encoded by a standard independent set construction, and each zero entry of the table can be represented by a single edge. We then transform the graph into a triangle-free graph while preserving the vertex-cover decision.

\begin{lemma}[Lookup Reduction via Vertex Cover]\label{lem:vertex-cover-lookup}
Suppose \(q=3\) and \(m\) is a sufficiently large power of two.
For \(H\)-free edge deletion and editing there is a polynomial-time lookup reduction with \(k=\Theta(m)\) for all \(m\times m\) tables and circuits of size at most \(\sqrt m\).
\end{lemma}

\begin{proof}
Require success of the circuit and decode each of the two indices by a binary tree of prefix tests. Each node computes the
conjunction of its parent and the next bit or its negation. This gives
\(m\) row and \(m\) column indicators, each with its own variable.
Throughout the reductions we express circuits of fan-in at most two
by clauses of width at most three, excluding each inconsistent
assignment at each gate and requiring acceptance by a unit clause. Here the circuit, including
the two trees, gives \(O(m)\) variables and clauses.

Construct a graph \(A\) with two adjacent value vertices per variable and a clique on the literal occurrences of each clause. Join each occurrence to the value falsifying it. For each zero entry, add an edge between the true vertices of its row and column indicators. These edges prevent an independent set attaining the prescribed variable and clause bounds from selecting a zero entry. An
independent set takes at most one vertex per variable and per clause.
It attains the sum \(a_0\) of these bounds precisely when some
successful input selects a one. Indeed, the selected values must
satisfy the selected literals, and the additional edges rule out
exactly the zero entries. Thus the required vertex cover size in \(A\)
is at most \(|V(A)|-a_0\) exactly in this case.

To make the graph suitable for Lemma~\ref{lem:clique-cover-lower}, replace each vertex \(u\) by a path \(u_L,c_u,u_R\) and each edge \(uv\), with \(u<v\) in a fixed order, by \(u_Lv_R\). The resulting graph \(B\) is triangle-free: the path endpoints induce a bipartite graph, and the neighbors of each \(c_u\) are nonadjacent. A vertex cover takes at
least one vertex per path, with equality only for the middle vertex.
The paths costing at least two give a vertex cover of \(A\).
Conversely, take both ends on the paths of a vertex cover of \(A\)
and the middle vertices elsewhere.
Designate every edge of \(B\), assigning it to itself, and apply
Lemma~\ref{lem:clique-cover-lower} with \(k=2|V(A)|-a_0=\Theta(m)\).
This gives \(n=m^2=\Theta(k^2)\) bits.
\end{proof}

\subsubsection{Geometric Construction of Induced Matchings}

For the rest of this subsection let \(q\ge4\) and \(b=q-3=D-2\). The simple vertex-cover construction encodes only a quadratic number of table entries. To exploit the larger value of \(q\), we need substantially more row and column indices while keeping the selection budget at \(O(m)\).

On each side, we represent an index by a tuple with one point in each of \(b+1\) disjoint sets of size \(m\). We organize the tuples into induced matchings, called \emph{layers}: the tuples in one layer are pairwise disjoint, and no tuple of another layer lies entirely on their points. Consequently, we can isolate one layer by selecting the points outside it. The geometric construction below supplies many such layers and allows an indexed tuple to be recovered by a small circuit.

Let \(p=4^u\) tend to infinity, and set
\(\Delta=2^{30}\), \(J=2(b+1)\Delta\) and \(h_0=\Delta\sqrt p\).
Let \(Z_0,Z_1\) be the sets of integer points in the centered
\(p\)-dimensional balls of squared radii \(p^3\) and
\(p^3+(2J+\Delta^2)p^2\), respectively. Put
\[
 M=|Z_1|,\qquad \lambda=(2J+4)p,\qquad m=\lambda^b M,\qquad
 B_0=2^{\lfloor(\log m)/2\rfloor}.
\]

Let \(M_0\) be the largest power of two at most \(|Z_0|/2\).
Take \(b+1\) copies of \(\{0,\ldots,\lambda-1\}^b\times Z_1\), indexed from zero.
A layer is specified by \(b\) directions \(v_1,\ldots,v_b\), with repetitions allowed.
Write \(A_i=(p e_i,v_i)\), where \(e_i\) is the \(i\)th unit vector in dimension \(b\).
For each \(z\in Z_0\) with \(|\langle z,v_i\rangle|\le Jp^2\) for every \(i\), put
\[
 a_i=(J+1)p-\left\lfloor\langle z,v_i\rangle/p\right\rfloor,\qquad
 x=(a,z).
\]
Include the tuple \((x,x+A_1,\ldots,x+A_b)\) in the layer.
Order the tuples lexicographically by \(z\).

\begin{lemma}[Efficiently Addressable Families of Induced Matchings]\label{lem:layers}
We have \(M=p^{\Theta(p)}\) and \(M_0=\Theta(M)\).
In time polynomial in \(m\) we can choose \(B_0\) directions in \(\{0,\ldots,h_0-1\}^p\) with the following properties.
\begin{enumerate}
\item Each layer contains at least \(M_0\) tuples.
All tuples in a layer are pairwise disjoint, and no tuple from another layer lies entirely on their points.
\item Membership in the set of directions can be tested by a circuit of size \(O(p\log^2 p)\).
Given the \(b\) direction indices and a rank among the first \(M_0\) tuples, a circuit of size \(o(m)\) recovers the corresponding tuple.
Both circuits can be constructed in time polynomial in \(m\).
\end{enumerate}
\end{lemma}

\begin{proof}
We have \(|Z_0|=\Omega(M)\). Indeed, centered unit cubes about the
points of \(Z_0\) cover the smaller ball with its radius decreased by
\(\sqrt p/2\), and those about \(Z_1\) lie in the larger ball with its
radius increased by \(\sqrt p/2\). The ratio of the adjusted radii is \(1+O(1/p)\), giving the asserted bound on \(M_0\).
Also
\((2p+1)^p\le M\le(16p)^p\) for large \(p\). The smaller ball
contains \([-p,p]^p\), and on \(Z_1\) the function
\(\exp(p-\|z\|^2/(4p^2))\) is at least one. Its sum on the integer
lattice is at most \((\mathrm e(1+2\sqrt{\pi}p))^p\) by the Gaussian
integral.

\para{Separated directions}
To ensure the induced-matching property of the layers, we need a large set of well-separated directions of equal norm. Specifically, we construct \(B_0=\Theta(\sqrt m)\) vectors in \(\{0,\ldots,h_0-1\}^p\) of equal squared norm and mutual squared distance greater than \(2p\). In addition to their cardinality and separation, it is important that membership can be tested by a small circuit. Set the lowest sixteen bits of each coordinate to
zero. For each bit position \(i\ge16\) below \(\log h_0\), impose
\(m_i=\lceil p/2^i\rceil\) parity checks on the \(p\) bits at that
position so that no nonzero word of weight at most \(2p/4^i\) passes.

To obtain the checks, assign each coordinate independently to six
check positions chosen uniformly with replacement, counting
multiplicities. A passing support of size \(j\) uses at most \(3j\)
positions. For \(1\le j\le 2p/4^i\) we have \(3j\le m_i\), and the
probability that such a support exists is at most
\[
 \binom pj\binom{m_i}{3j}(3j/m_i)^{6j}
 \le (27\mathrm e^4 p j^2/m_i^3)^j
 \le (108\mathrm e^4\,2^{-i})^j .
\]
The sum over \(j\) is below one. Find the checks for each \(i\)
separately by exhaustive search in \(p^{O(p)}\) time. At the lowest
bit position where two vectors differ, each differing coordinate
contributes at least \(4^i\) to squared distance. The checks therefore
give the desired separation.

The total codimension, including the zero bits, is at most \(18p\).
A largest norm class contains at least
\(h_0^p/(2^{18p}(1+ph_0^2))\ge B_0\) vectors for large \(p\).
Take its first \(B_0\) in lexicographic order. Using the sparse checks,
squaring and summing the coordinates, and comparing with a fixed
cutoff tests membership in \(O(p\log^2 p)\) gates.

\para{Induced-matching property}
All tuple points fit in the prescribed sets since
\(p\le a_i\le(2J+1)p\) and
\(\|z+v_i\|^2\le p^3+(2J+\Delta^2)p^2\).
For uniform \(z\in Z_0\) the mixed second moments vanish by symmetry
and each coordinate has second moment at most \(p^2\). Thus
\(\operatorname{Var}\langle z,v_i\rangle\le\Delta^2p^4\).
Chebyshev's inequality and a union bound leave at least half of \(Z_0\)
in every layer.

Thus every layer contains at least \(M_0\) tuples.
They are disjoint by translation. Suppose a tuple
with shifts \(A'_i\) lies on their points. Write its first point as
\(x\) and its \(i\)th shifted point as \(x_i+A_i\), where \(x_i\) is
another first point of the layer, possibly \(x\) itself. All first
points satisfy \(\lfloor\langle x,A_i\rangle/p\rfloor=(J+1)p\).
Thus the dot products of \(x\) and \(x_i\) with \(A_i\) differ
by less than \(p\). Since \(A'_i=A_i+x_i-x\) and
\(\|A'_i\|=\|A_i\|\), we obtain
\[
 \|A'_i-A_i\|^2=2\langle A_i,x-x_i\rangle<2p .
\]
Separation forces \(A'_i=A_i\) for all \(i\), as required.

\para{Decoding tuples}
Finally, we need to recover the points of an addressed tuple without storing a separate explicit description of every tuple in the verification circuit. A circuit looks up the directions with \(O(B_0\log m)\) gates and decodes the rank within the corresponding layer using the following dynamic program.
Given these directions, tabulate the number of feasible suffixes of
\(z\) by length, remaining squared norm bound and the \(b\) partial
dot products. For an empty suffix check the inequalities directly.
Otherwise sum the counts for each possible next coordinate, updating
the bound and dot products. The ranges are polynomial in \(p\) for
fixed \(b\), and counts have \(O(\log m)\) bits. Subtracting counts
for skipped coordinates in order decodes any given rank in
\(p^{O(1)}\) additional gates, even by full scans.
The total size is \(o(m)\), and enumerating all directions and layers takes \(p^{O(p)}=m^{O(1)}\) time.
\end{proof}

\subsubsection{Table Encoding via \texorpdfstring{\(D\)}{D}-Cliques}

We now turn the large family of tuples into a graph encoding the table. Use one copy of the construction of Lemma~\ref{lem:layers} for the rows and one for the columns. We keep all tuples but use only the first \(M_0\) tuples of each layer as indices. Thus each half of an address specifies a layer by its \(b\) direction indices and a tuple within that layer by its rank, all in binary.
Both \(B_0\) and \(M_0\) are powers of two.
The table has \(n=B_0^{2b}M_0^2\) entries.

Group each point set into \(M\) blocks according to the last vector \(z'\in Z_1\).
Call the blocks of set zero \emph{first blocks}.
For a fixed address, on each side select all points outside the addressed layer and additionally select the first point of the addressed tuple. We use this point selection to distinguish the addressed tuple from the other tuples in its layer. To enforce these choices later, we introduce an auxiliary charge: one unit for each selected tuple vertex and one unit for each first block in which all points are selected.

\begin{lemma}[Encoding Zero Entries as \(D\)-Cliques]\label{lem:table-cliques}
In polynomial time we can construct a \(D\)-partite graph on the points, one vertex per tuple and \(b\) sets of \(B_0^2\) guards.
Its \(D\)-cliques are exactly the following.
\begin{enumerate}
\item Each tuple vertex forms a clique with its \(b+1\) points.
\item Each zero entry gives a clique consisting of its two tuple vertices and one guard per set, determined by the two layers.
\end{enumerate}
For each address we can extend the prescribed point choices to a selection of guards and tuple vertices that misses precisely the clique of the addressed entry if it is zero and hits all \(D\)-cliques otherwise.
The total charge is \(2M\) for every address.
\end{lemma}

\begin{proof}
The graph uses \(D\) independent parts. We distinguish two types of \(D\)-cliques: those enforcing the point choices associated with a tuple, and those representing zero entries of the table. The first two parts contain the row and column tuple vertices, respectively. On each side place the \(b+1\) point sets in
the \(D-1\) parts other than that side's tuple part, one set per part.
Completely join different point sets on the same side. Give each tuple a vertex adjacent to precisely its points among all points.
For every addressed row tuple and addressed column tuple, join their
vertices if and only if their table entry is zero. Call these edges
\emph{table edges}.

In part \(i+2\), for \(1\le i\le b\), put \(B_0^2\) vertices called guards, indexed by ordered pairs of direction indices.
Join guards in different parts completely. A row tuple vertex sees
precisely the guards whose first index agrees with its direction in
that position, and a column tuple vertex uses the second index.
Guards have no point neighbors. A \(D\)-clique containing a point
must therefore consist of a tuple vertex and its points, since
points on opposite sides are nonadjacent. Every other \(D\)-clique
consists of a table edge and its unique \(b\) common guards.

Fix an address. We use the guards to restrict the potentially uncovered table cliques to the two addressed layers: in each guard part leave just the guard matching these layers unselected. Thus a table edge can belong to an uncovered \(D\)-clique only if its ends are in the addressed layers.
By Lemma~\ref{lem:layers}, the tuples with all points unselected are precisely the other tuples in the prescribed layer on each side.
Select their tuple vertices and no others.
Both addressed tuple vertices and their common guards are unselected.
They form the only uncovered \(D\)-clique if the entry is zero, and no \(D\)-clique is uncovered otherwise.

Each block has \(\lambda^b\) points.
In set \(i\) the map \(z\mapsto z+v_i\), with \(v_0=0\), is injective.
Thus at most one point per block is prescribed to be unselected.
If a first block has an unselected point, it starts a tuple with all its points unselected, so its tuple vertex must be selected.
Otherwise the block itself contributes one unit.
This accounts for precisely one unit per first block, hence \(2M\) units in total, independently of the chosen address. The fixed charge will be essential when enforcing the choices by a bounded-weight cover.
\end{proof}

The preceding lemma describes the intended vertex choices for an address. We must now enforce their consistency with the address emitted by \(C\), without using too much of the selection budget. We temporarily allow positive integer vertex weights and impose cover constraints on cliques of size at most \(D\).

For each Boolean variable, require at least one of its two values to be chosen. A choice costs the weight of that value, and choosing both costs their sum. For each clause, require at least one chosen literal. We implement these constraints by cliques, allowing extra variables local to each clause. The \emph{baseline} is the sum of the cheaper value weights. A variable is \emph{ambiguous} if both values are chosen. When the variables of a circuit, including its inputs and local clause variables, have unique values, these values must describe a correct computation.

The main difficulty is to check the choices made in all blocks within an \(O(m)\) budget. Checking the directions independently in each block would use \(O(Mp\log^2 p)\) gates, which is too large when \(b=1\), as then \(m=\Theta(Mp)\). Instead, we check a shared vector and have each block query a constant number of linear forms of it. Moreover, the checks must be robust: an incorrect block may save one of the \(2M\) units above, so we ensure that any savings from incorrect answers are outweighed by the excess cost of ambiguity. The next lemma achieves this by charging at least two units per exceptional block.

\begin{lemma}[Shared Linear-Form Verification with Cost-Bounded Inconsistency]\label{lem:shared-forms}
Let \(M=p^{\Theta(p)}\), and let \(P=p^{O(1)}\) be prime.
A vector \(w\) of \(O(p\log^{O(1)}p)\) field elements is valid if
it satisfies \(\ell=O(p\log^{O(1)}p)\) equations
\[
 A_i(w)B_i(w)=C_i(w)\qquad(1\le i\le\ell),
\]
where the forms are affine over \(\mathbb F_P\) and \(1\le\ell<P/8\).
Each of \(O(M)\) blocks requests a constant number of fixed linear
forms of \(w\). There are Boolean circuits with total baseline
\(M\log^{O(1)}p\), constructible in polynomial time in \(M\), with
the following properties.
\begin{itemize}
\item Every valid \(w\) gives exact answers at baseline. Given such
a \(w\) as input, a separate circuit with \(o(M)\) new variables of
unit weight can check that the shared tables encode \(w\).
\item For any choices meeting the requirements, let \(E\) be the cost
above baseline, excluding the separate circuit. If \(E\le2M\), some
valid \(w\) gives the answers in all but at most \(E/2\) blocks.
Any block with an ambiguous local variable counts as an exception.
At zero excess the field values in the tables determine \(w\) uniquely.
\end{itemize}
\end{lemma}

\begin{proof}
\para{Encoding the shared vector}
We first combine the validity equations into a single polynomial identity that can be checked at field points. Interpolate polynomials \(A,B,C_0\) of degree below \(\ell\) from the three lists of values at \(1,\ldots,\ell\), respectively. Append to \(w\) the \(\ell\) coefficients of a polynomial \(Q\) of degree below \(\ell\). With \(Z(X)=\prod_{i=1}^{\ell}(X-i)\) we test
\[
 AB-C_0=ZQ .
\]
For valid \(w\) one obtains \(Q\) by exact division. For invalid
\(w\), the identity fails at more than \(3P/4\) field points for
every \(Q\), by the degree bound. For fixed \(x\) each of
\(A(x),B(x),C_0(x),Q(x)\) is affine in the extended vector.

Split the extended vector into \(\log^{O(1)}p\) chunks \(w_j\) of
length \(d=\lfloor c_0p\rfloor\), padding with zeros. Choose \(c_0>0\)
small enough that, for \(U=\mathbb F_P^d\) and \(a=|U|\), we have
\(Pa^2=o(M)\). For each chunk store a table \(f_j\) on \(U\)
intended to give \(f_j(u)=\langle u,w_j\rangle\). A symbol uses
\(\lceil\log P\rceil\) bits, interpreted modulo \(P\). The separate
circuit can compute the interpolation and quotient, then require
the canonical bits of all these entries, in \(a p^{O(1)}=o(M)\)
gates. Without this circuit the tables need only be correct modulo
\(P\). We discard decoded padding coordinates, since every query
has coefficient zero there.

\para{Testing and answering queries}
The tables are intended to be linear, and their coefficients must encode a valid vector. We therefore test both additivity of the tables and the polynomial identity. For every \(j\) and ordered pair \(u,v\in U\), require
\(f_j(u)+f_j(v)=f_j(u+v)\). For each \(x\in\mathbb F_P\) and
\(u\in U\), require the polynomial identity at \(x\). For a linear
form with coefficient vector \(b_j\) on chunk \(j\), read
\[
 f_j(u)+f_j(b_j-u)
\]
and sum over the chunks, adding any affine constant once. Use the
same \(u\) for all four evaluations of one identity test. For each
fixed \(x,j\) both read positions of each evaluation are uniform as
\(u\) ranges over \(U\).

Answer the block queries by the same two reads per chunk. To prevent an incorrect table entry from affecting too many blocks, we balance the number of reads deterministically. For each table there are at
most \(C_1 M\) requests in total for a constant \(C_1\). For each
request choose \(u\) so that the first-read count at \(u\) and the
second-read count at \(b_j-u\) are both below
\(H_0=\lceil4C_1M/a\rceil\) before the choice. At most \(a/4\)
positions have reached each cap, so enumeration suffices.
Use fresh local variables for every test and every block, including
all variables used to implement their clauses. Each test and each
block needs only \(\log^{O(1)}p\) gates, since it processes that many
field symbols of \(O(\log p)\) bits.

\para{Robustness of the checks}
Temporarily give each table bit weight \(\lceil M/a\rceil\), each
variable local to an additivity test weight \(\lceil M/a^2\rceil\),
each local to an identity test weight \(\lceil M/(Pa)\rceil\), and
each local to an answer block weight one. The baseline is
\(M\log^{O(1)}p\). Let \(e_0\) be the excess at these weights.
Resolve ambiguous table bits arbitrarily. Let \(\alpha_j\) be the
fraction of entries of table \(j\) with an ambiguous bit and
\(\epsilon_j\) the fraction of its failed additivity tests after
resolution. A failed test has an ambiguous local variable or reads
an ambiguous entry. Each of its three positions is uniform, so
\[
 \sum_j\alpha_j\le e_0/M,\qquad
 \sum_j\epsilon_j\le e_0/M+3\sum_j\alpha_j\le4e_0/M .
\]

Suppose \(e_0<M/1000\). The next argument shows that each table is close to a genuinely linear table, even when a small number of bits or local variables are ambiguous. Specifically, each \(f=f_j\) agrees with a linear form except on a fraction at most \(2\epsilon_j\) of its entries.
Indeed, put \(D_x(y)=f(x+y)-f(y)\). For fixed \(x\) and independent
uniform \(y,z\), the additivity tests at \((x+y,z)\) and \((y,z)\)
both pass with probability at least \(1-2\epsilon_j\), implying
\(D_x(y)=D_x(y+z)\). Since \(y,y+z\) are independent and uniform,
the most frequent value \(g(x)\) has frequency at least this
collision probability. The identity
\(D_{x+x'}(y)=D_x(x'+y)+D_{x'}(y)\) gives additivity of \(g\),
since all three most frequent values occur together for some \(y\).
The field is prime, so \(g\) is linear. At any \(x\) with
\(f(x)\ne g(x)\), the test with first argument \(x\) fails with
probability at least \(1-2\epsilon_j\), proving the distance bound.

The coefficients of the linear forms \(g_j\), read off on the
standard basis, specify one extended vector. Let \(\rho_j\)
be the fraction of entries ambiguous or disagreeing with \(g_j\).
Then \(\sum_j\rho_j\le9e_0/M\). A failed identity on this vector
requires an ambiguous local variable or an exceptional read. With
eight reads per table, the affected fraction of identity tests is
at most \(e_0/M+8\sum_j\rho_j<3/4\). An invalid vector would fail
at more than \(3P/4\) values of \(x\), each repeated for all \(a\)
choices of \(u\). Hence the vector is valid. The number of answer
blocks with local ambiguity or an exceptional read is at most
\[
 e_0+2H_0a\sum_j\rho_j\le C_2 e_0
\]
where \(C_2=1+18(4C_1+1)\) suffices since \(a\le M\). At zero
excess all entries agree with the \(g_j\) in the field.
Finally multiply all temporary weights by a fixed integer
\(W>\max\{2000,2C_2\}\). If \(E=We_0\le2M\), then \(e_0<M/1000\)
and at most \(E/2\) blocks are exceptional.
\end{proof}

\subsubsection{Exact-Budget Address Enforcement and Weight Removal}

We now combine the table graph of Lemma~\ref{lem:table-cliques} with the shared consistency checks of Lemma~\ref{lem:shared-forms}. We use an exact-budget argument: the intended selections attain the baseline plus the \(2M\) units charged to the first blocks. Any excessive cost due to inconsistent choices must strictly exceed the possible savings in these units.

\begin{lemma}[Exact-Budget Address Enforcement via Weighted Clique Covers]\label{lem:weighted-table-cover}
Given the table above and a circuit \(C\) of size at most \(\sqrt m\), we can construct in polynomial time a weighted \(D\)-partite graph, a family of required cliques of size at most \(D\), and \(k=\Theta(m)\) with the following properties.
\begin{enumerate}
\item If \(C\) emits an address of a one, a vertex set of weight \(k\) hits all required cliques and all \(D\)-cliques.
\item If a set of weight at most \(k\) hits all required cliques, then \(C\) emits an address of a one.
\end{enumerate}
The required cliques of size \(D\) consist of the cliques in Lemma~\ref{lem:table-cliques} and, when \(D=3\), possibly some disjoint clause cliques.
Each clause clique uses fresh vertices of the same weight.
The points have weight two, and the tuple vertices and guards have weight one.
\end{lemma}

\begin{proof}
We start with the graph in Lemma~\ref{lem:table-cliques} and require all its \(D\)-cliques to be hit.
Give unit weight to the tuple vertices and guards.
We apply Lemma~\ref{lem:shared-forms} to a single vector for both
sides. On each side include the coordinates of \(v_1,\ldots,v_b\), an
exceptional vector \(z^*\in Z_1\), and all scalar products among
these \(b+1\) vectors. We allow any \(z^*\) for now. Include also
their binary representations and the wire values of a circuit
checking direction membership, bounds and scalar products. The
circuit has \(O(p\log^2 p)\) gates by Lemma~\ref{lem:layers} and
ordinary binary arithmetic. Choose a prime \(p^{10}<P<2p^{10}\)
by trial division, using Bertrand's postulate. Require Booleanity
by \(x^2=x\), encode AND by multiplication and NOT by \(1-x\), and
impose acceptance and the signed binary expansions by linear
equations. Taking one factor to be \(1\) for each linear equation
gives the form required by Lemma~\ref{lem:shared-forms}. We have
\(\ell=O(p\log^2 p)<P/8\), and the scalar products below have
magnitude \(O(p^3)\), so we recover their signed values modulo \(P\).

Consider the block with last vector \(z'\) in point set \(i\).
Its only possible point on a tuple of the prescribed
layer comes from \(z=z'-v_i\). Test membership in \(Z_0\), the dot
product bounds and, for \(i=0\), equality with \(z^*\). For example,
\[
 \|z\|^2=\|z'\|^2-2\langle z',v_i\rangle+\|v_i\|^2,\qquad
 \langle z,v_j\rangle=\langle z',v_j\rangle-\langle v_i,v_j\rangle .
\]
For \(i=0\) we test equality using
\(\|z'-z^*\|^2=\|z'\|^2-2\langle z',z^*\rangle+\|z^*\|^2\).
Thus a constant number of fixed linear queries suffices, including
the stored scalar products. The answers determine \(a\) and the
shift \(p e_i\) for \(i>0\). Leave that point unselected precisely
when the tuple exists and it is not the exceptional first point.
If \(z^*\) starts no tuple, no exception is made. In either case
each unselected first point belongs to a full unselected tuple.

Each block has its own decoder taking the answers as inputs. The
tests above use \(\log^{O(1)}p\) gates per block. A tree of prefix
tests decodes the resulting position into the
\(\lambda^b\) point indicators in \(O(\lambda^b)\) gates, by using
\(\lceil\log\lambda\rceil\) bits per coordinate. Give all variables
of this local decoder weight two, including the point indicators and
an indicator in each first block for selecting all its points.
Give the true value of this last indicator weight three to charge the
additional unit. Use the point itself as the true value of its
indicator.

Use a separate unit-weight circuit to simulate \(C\) and require success.
Decode both ranks and
require the shared tables to encode the corresponding vector, with \(z^*\)
on each side equal to the last \(p\) coordinates of the first point
of the addressed tuple. For each guard part decode the pair of indices by
a prefix tree and make each guard the true value of the indicator
that the pair differs from its own. The guard indicators take
\(O(B_0^2)=O(m)\) gates. Decoding the ranks takes \(o(m)\) gates
and checking the shared tables takes \(o(M)\) more.

We now encode the clauses by cliques. Use one vertex for each value
of each variable, reusing the points and guards as specified above.
Put the two values in different parts
and require their edge to be covered. Repeat the literal in each
unit clause. For a clause with literals \(z_1,\ldots,z_j\),
\(2\le j\le3\), introduce fresh pairs \(u_i,\bar u_i\) at the weight
of the local variables of the circuit imposing the clause. Thus a
circuit reading a shared bit pays for its own occurrence pairs, and
the bit itself is counted only once. Place the \(u_i\) in distinct parts and
place \(\bar u_i\) in a part different from those of \(u_i\) and
the value vertex of \(z_i\), possible since \(D\ge3\). Require the
clique on the \(u_i\) and each edge \(\bar u_i z_i\) to be covered,
as well as the pair edges. With unique choices some \(u_i\) must
be selected, forcing \(z_i\). Conversely a satisfying assignment
extends by selecting \(u_i\) for true literals and \(\bar u_i\) for
false ones. The same reasoning applies within any circuit with
unique local choices and unambiguous inputs.

All these graphs are \(D\)-partite. Under the intended choices every
required edge is covered. Among the remaining edges added for the
logic, only edges within disjoint occurrence cliques can survive,
and each such clique has lost a vertex. Hence a cover of the table
graph constructed from a successful address of a one extends to a
cover of all \(D\)-cliques and all shorter requirements.

Let \(A\) be the sum of the cheaper value weights over all variables,
including the occurrence pairs. Tuple vertices are counted separately.
Take
\[
 k=A+2M=\Theta(m).
\]
Indeed, the shared circuits cost \(M\log^{O(1)}p=o(m)\), the local
decoders cost \(O(M\lambda^b)=O(m)\), and the point indicators alone
cost \(\Omega(m)\). The intended cover for a one has cost \(k\).

Conversely, suppose a cover of all specified requirements, including the tuple and table cliques, costs at most \(k\). We show that the budget forces every shared and local computation to be consistent. The shared circuits have excess \(E\le2M\). Lemma~\ref{lem:shared-forms}
provides valid directions and exceptional vectors with at most
\(E/2\) exceptional answer blocks. Let \(f\) count further blocks
with any ambiguity in their local decoders. They cost at least
\(2f\) above baseline. All other blocks give the prescribed choices.
Consider the \(2M\) units due for this vector, even if it does not
yet agree with the address circuit. Each first block owes either
the extra unit on its indicator or the cost of a distinct forced
tuple vertex. An erroneous first block can lose only its own unit.
An erroneous shifted block can prevent at most one of these tuple
vertices from being forced, since \(z\mapsto z+v_i\) is injective.
The errors can therefore save at most \(E/2+f\) of the \(2M\)
units. Including the excess paid for these errors, the cost is at least
\[
 A+E+2f+2M-E/2-f=k+E/2+f .
\]
It follows that \(E=f=0\). All \(2M\) charges remain, so the
unit-weight circuit also has unique choices and no extra tuple
vertex can be selected. The circuit now forces the shared tables
to encode the directions and exceptions for the emitted address.
At zero excess these tables determine the vector uniquely.
Thus both addressed tuple vertices and all their matching guards
are unselected. A zero at this address would leave a table clique
uncovered.
\end{proof}

To complete the lookup reduction, we must obtain an unweighted \(K_q\)-free graph with only \(D\)-clique requirements and with a distinct assigned edge for each designated clique, as required by Lemma~\ref{lem:clique-cover-lower}. We achieve this by replacing weighted vertices by independent copies and extending shorter required cliques with fresh vertices. The designated cliques are chosen so that any unweighted selection of at most \(k\) vertices can be projected to a feasible weighted selection of cost at most \(k\).

\begin{proof}[Proof of Lemma~\ref{lem:common-lookup}]
For \(q=3\) apply Lemma~\ref{lem:vertex-cover-lookup}.
For \(q\ge4\) start with the weighted graph of Lemma~\ref{lem:weighted-table-cover}.
Replace every vertex of weight \(w\) by \(w\) independent copies
and each edge by a complete join of the two sets of copies. For
each required clique of size below \(D\) and each choice of copies
of its vertices, extend the chosen copies to a \(D\)-clique in
\(k+1\) ways. Use fresh vertices in the missing parts, adjacent only
within their extension. Designate every such clique and assign it
an edge incident with a fresh vertex.

Designate each table clique with its table edge, since tuple vertices
and guards have weight one. For each tuple vertex designate two
cliques, using the first copies of all its points in one and the
second copies in the other. In each clique assign the edge from the
tuple vertex to the copy of its first point. Finally, a clause
clique of size \(D\) can occur only when \(D=3\). Its three
occurrence vertices have equal weight.
Designate the clique at each common copy index and assign its edge
between the first two occurrences. All assigned edges are distinct.

Taking all copies of every selected vertex in the intended cover
hits every \(D\)-clique, including mixed choices of copies.
Conversely, a cover of the designated cliques of size at most \(k\)
must meet each shorter requirement on every choice of copies, since
otherwise it needs \(k+1\) fresh vertices. For each weight \(w\)
choose one index uniformly in \(\{1,\ldots,w\}\), using the same
index for every vertex of that weight. Select a weighted vertex
exactly when its indexed copy belongs to the cover. For a tuple
clique all points use the same index in \(\{1,2\}\), and for a
clause of size \(D\) all occurrences use the same index. Hence each
projection meets every requirement. Its expected total weight
equals the number of selected copies outside the extensions.
Some projection therefore has weight at most \(k\).
By Lemma~\ref{lem:weighted-table-cover}, the circuit must then emit an address of a one.

The resulting graph is \(D\)-partite and hence \(K_q\)-free. The distinct assigned edges let us apply Lemma~\ref{lem:clique-cover-lower}, obtaining the desired lookup reduction for both deletion and editing. All steps are polynomial in \(m\) for fixed \(H\), including the searches taking \(p^{O(p)}\) time. It remains to verify the relation between the table length and the modification parameter.
By Lemma~\ref{lem:layers}, \(M_0=\Theta(M)=\Theta(m/p^b)\) and \(\log k=\Theta(p\log p)\).
Thus \(1/p=\Theta(R)\), and \(B_0=\Theta(\sqrt m)\) gives
\[
 n=B_0^{2b}M_0^2=\Theta(m^D/p^{2b})=\Theta(k^{q-1}R^{2(q-3)}) .
\]
Increasing \(u\) by one raises the scale by at most a fixed power.
Computing successive scales until reaching \(x\) therefore takes
polynomial time in \(x\), as required in Lemma~\ref{lem:reductions}.
\end{proof}

\subsection{Diamond Lower Bounds via Deletion Costs and Insertions}\label{sec:diamond-lower}

For the diamond, the general construction of Lemma~\ref{lem:common-lookup} encodes \(\Theta(k^2)\) bits. To obtain the stronger bounds in the second and third rows of Lemma~\ref{lem:reductions}, we exploit additional structure specific to diamond-free graphs.

Both reductions use a common construction that forces the surviving original neighbors of a vertex \(z\) to agree with the output of an auxiliary circuit, while controlling how much of the modification budget remains. The two reductions use this remaining budget differently. For deletion, the prescribed neighbors force deletions within selected cliques; the total cost checks an entire word of the table rather than a single bit. For editing, the prescription forces exactly two insertions at \(z\), and a pair of tips chosen from nearly quadratic-size sets represents the addressed table entry.

\ifSubfilesClassLoaded{We use the characterization of diamond-free graphs by edge partitions into cliques such that every triangle lies in one of the cliques.}{We use the characterization of diamond-free graphs in Lemma~\ref{lem:diamond-cliques}.} In both reductions we prove that the graph obtained by the prescribed modifications is diamond-free by exhibiting edge-disjoint cliques containing every triangle.

\subsubsection{Enforcing Circuit Outputs through Neighborhoods}

We first isolate the construction that translates a circuit output into constraints on the neighborhood of \(z\). Suppose that \(z\) initially has neighborhood \(Z\), partitioned into \(g\) independent classes of sizes \(M_i\ge2\). Give the vertices of class \(i\) distinct identifiers of \(b_i=\lceil\log M_i\rceil\) bits. On accepting inputs, an auxiliary circuit specifies one vertex per class by its identifier and outputs a nonnegative correction \(\rho\) in \(a_0\) bits (we allow \(a_0=0\) for the constant zero).

Let \(s_0\) count the inputs, gates, wires and output bits, and fix an integer \(D\ge0\). We design the construction so that a feasible modification set determines an accepting computation, all surviving original neighbors in \(Z\) agree with that computation, and the sum of its correction, the number of missing prescribed neighbors, and the number of modifications not charged to the auxiliary construction is at most \(D\).

We add a set \(Y\) of neighbors of \(z\), partitioned into groups of independent copies of auxiliary vertices. Call the edges within \(Y\) and from \(Y\) to \(Z\) \emph{conflicts}, and the edges from \(z\) to \(Y\cup Z\) \emph{spokes}. The construction uses the cost of removing spokes or resolving conflicts to enforce the circuit's output. The following lemma gives the precise guarantee relating the remaining budget to the correction computed by the circuit.

\begin{lemma}[Enforcing Circuit Outputs via Spoke Deletions]\label{lem:diamond-control}
Given the graph and circuit above, we can add \(Y\), using only conflicts and spokes, and choose a parameter \(0\le\kappa\le |Y|+|Z|+D\) with
\begin{equation}\label{eq:diamond-copy-count}
 |Y|\le 8|Z|+O\bigl((s_0+\textstyle\sum_i b_i)(D+s_0+1)\bigr)+2^{a_0}-1.
\end{equation}
The construction takes polynomial time in the input size, \(D\) and \(2^{a_0}\).
No triangle avoiding \(z\) contains a conflict.
\begin{enumerate}
\item Consider any set of at most \(\kappa\) edits making the graph diamond-free.
Let \(p_0\) count the remaining neighbors of \(z\) in \(Z\) and \(e_0\) all edits except spoke deletions, conflict deletions and insertions between copies of the same auxiliary vertex.
There is an accepting computation that prescribes all \(p_0\) remaining neighbors and whose correction satisfies
\[
  \rho+(g-p_0)+e_0\le D .
\]
\item For any accepting computation we can delete \(\kappa-D+\rho\) spokes so that the remaining neighbors of \(z\) in \(Z\) are precisely the prescribed ones and no conflict has both ends adjacent to \(z\).
\end{enumerate}
For any \(k\ge\kappa\) we may increase the parameter to \(k\) by adding \(k-\kappa\) disjoint diamonds, preserving the answer for both deletion and editing.
\end{lemma}

\begin{proof}
We first represent accepting computations by independent sets attaining a prescribed size in an auxiliary triangle-free graph. We will then realize weights on these vertices by independent copies, so that the cost of preserving original neighbors of \(z\) enforces the independent set choices. Use distinct output variables for the identifier and correction bits, adding copy gates as necessary. Encode the circuit and
acceptance by clauses of width at most three. Remove tautologies
and repeated literals. For each variable make one pair of vertices
per literal occurrence and an additional \emph{reserved pair} if it
is an output bit of an identifier or the correction. Discard unused
variables. With \(d\) pairs make a cycle of length \(2d\), alternating
labels zero and one and keeping the two vertices of each pair
consecutive. Use just an edge if \(d=1\). An independent set has
size at most \(d\) here, with equality only if it chooses one common
label throughout.

For a clause of width one or two take a clique with one vertex per
literal. For a clause of width three take a five-cycle with three
consecutive vertices representing its literals. Join each literal
vertex to the vertex of its occurrence pair whose label falsifies
the literal. These joining edges form a matching, so the auxiliary
graph is triangle-free. The clause bounds on independent set size
are \(1,1,2\), respectively. In the five-cycle the two unlabeled
vertices are adjacent and each literal vertex has a nonadjacent
unlabeled vertex. Hence given full variable choices each clause
attains its bound precisely when some literal is true. Write \(I\)
for the sum of all variable and clause bounds and \(N_0=O(s_0)\)
for the auxiliary graph's order. An independent set of size \(I\)
is equivalent to an accepting computation.

We now assign weights to distinguish three purposes: enforcing a consistent computation, fixing each identifier, and charging the correction. Give every auxiliary vertex base weight \(B_0=D+N_0+1\); a deficit in the independent set size will exceed the available budget. For each bit of class \(i\), add
\[
 W_i=\lceil4M_i/b_i\rceil+B_0
\]
to the weight of each vertex in its reserved pair. Join each such
vertex to precisely the members of class \(i\) disagreeing with its
label in that bit. For bit \(j\) of the correction, starting at zero,
add \(2^j\) to the weight of the zero-labeled vertex in its reserved
pair. Put
\[
 J_0=2^{a_0}-1,\qquad I^*=B_0 I+\sum_i b_i W_i+J_0 .
\]
The independent set of an accepting computation has weight
\(I^*-\rho\).

We realize these weights in an unweighted graph. Replace every auxiliary vertex by as many independent copies as its weight, replacing auxiliary edges by complete joins and preserving all adjacencies to \(Z\). Denote the copies by \(Y\) and make them all adjacent to \(z\).
No triangle outside \(z\) uses a conflict.
Indeed, the auxiliary graph is triangle-free and each copy sees at most one independent class.
Moreover, adjacent copies with neighbors in \(Z\)
must come from the two ends of a single reserved pair, since each
variable has at most one reserved pair and neither end of a
reserved pair sees a clause vertex. The two ends have disjoint
neighborhoods in \(Z\).

Use the intermediate parameter
\[
 \kappa=|Y|+|Z|-I^*-g+D .
\]
It is nonnegative since \(|Y|\ge I^*\) and \(|Z|\ge g\).
Counting copies gives
\[
 |Y|=N_0 B_0+2\sum_i b_i W_i+J_0
 \le 8|Z|+O\bigl((s_0+\textstyle\sum_i b_i)B_0\bigr)+J_0 .
\]
Since \(N_0=O(s_0)\), this gives~\eqref{eq:diamond-copy-count}.
The construction takes polynomial time in the stated quantities.

We next establish soundness, including solutions that use insertions or delete conflicts rather than spokes. Consider a set of at most \(\kappa\) edits making the graph diamond-free. Within this proof, call a vertex in \(Y\cup Z\) active if its original spoke survives, and let \(y\) count active copies in \(Y\). Let \(r'\) count conflict
deletions and insertions between copies of the same auxiliary
vertex. The number of edits is
\(|Y|+|Z|-y-p_0+r'+e_0\le\kappa\).
For the count, discard from the active copies one endpoint in
\(Y\) of each of these \(r'\) edits with both endpoints active.
This leaves the active vertices of \(Z\) unchanged. If \(y'\)
active copies remain, then \(y-y'\le r'\). Substituting for
\(\kappa\) gives
\begin{equation}\label{eq:diamond-excess}
 (I^*-y')+(g-p_0)+e_0\le D .
\end{equation}

The removal of these active copies allows us to analyze an undamaged part of the construction: among the remaining active copies and active vertices of \(Z\), every original conflict is intact, and copies of the same auxiliary vertex are pairwise nonadjacent. Let \(U\) consist of the auxiliary vertices with at least two remaining active copies. If such a group had an
original conflict to any other remaining active copy or active
member of \(Z\), all copies in the group would have that same
conflict. Two of them, their common neighbor and \(z\) would
induce a diamond. Thus \(U\) is independent and
\(y'\le\operatorname{weight}(U)+N_0\).

Let \(d_i\) count the reserved pairs of class \(i\) with neither
end in \(U\). The other pairs fix their bits, so at most \(2^{d_i}\)
members of that class are active. Hence
\(p_0-g\le\sum_i(2^{d_i}-1)\). The identifier bonuses of \(U\)
sum to \(\sum_i(b_i-d_i)W_i\), and its correction bonuses sum to
at most \(J_0\). Thus the left side of~\eqref{eq:diamond-excess}
is at least
\[
 (I-|U|)B_0+\sum_i\bigl(d_i W_i-(2^{d_i}-1)\bigr)+e_0-N_0 .
\]
For \(1\le j\le b_i\), averaging successive powers of two gives
\((2^j-1)/j\le(2^{b_i}-1)/b_i\le2M_i/b_i\). Thus a positive
\(d_i\), or a deficit in \(|U|\) below \(I\), would cost at least
\(B_0-N_0>D\). It follows that \(U\) realizes an accepting
computation and fixes every identifier. Since \(U\) is a maximum
independent set, each vertex outside it has a neighbor in \(U\)
and hence has no remaining active copy. Now \(y'\le I^*-\rho\),
which proves the inequality.

Conversely, for an accepting computation retain the spokes of its \(g\) prescribed neighbors and of all copies of its independent set.
The independent set has weight \(I^*-\rho\) and agrees with every prescribed identifier, so no conflict has both ends adjacent to \(z\).
Deleting the other spokes costs \(|Y|+|Z|-g-I^*+\rho=\kappa-D+\rho\).

Finally, add \(k-\kappa\) disjoint diamond components.
Each requires an internal change even if insertions between components are allowed.
Conversely, deleting the edge between the two degree-three vertices of each diamond suffices.
Thus the padded graph with parameter \(k\) is equivalent to the unpadded graph with parameter \(\kappa\).
\end{proof}

\subsubsection{Diamond Deletion via Encoding Words as Costs}

To encode more than a quadratic number of bits, we group the table entries into short binary words and represent the words by positive integer costs. For \(m=2^\ell\), the aim is to check a guess \(p\) for an addressed word \(X_a\) by forcing a total cost of \(D+B(p-X_a)^2\). With a budget of \(D\), this cost can be met only if the guessed word equals the stored word.

The square term \(X_a^2\) is stored separately. The technical challenge is to obtain the cross term involving \(pX_a\) while sharing costs across all words of a block. We use the orthogonality of binary characters to isolate the contribution of the addressed word. The resulting positive integer costs will then be realized by deletions within cliques.

Put \(r=\lfloor\ell/100\rfloor\), \(P=2^r\) and
\(B=2^{\ell-r-1}\). Index the words of a block by
\[
 \mathcal I=\{a\in\mathbb F_2^\ell:
 a_1=1,\ \ 0.49\ell\le\operatorname{wt}(a)\le0.51\ell\}.
\]
Here \(\operatorname{wt}\) denotes Hamming weight.
Put \(A=2mP+1\), \(D=1+BAP\) and \(\rho(p)=B(A(P-p)+p^2)\).

\begin{lemma}[Quadratic Cost Encoding of Table Words]\label{lem:diamond-word-costs}
For sufficiently large \(\ell\), we have \(|\mathcal I|\ge m/4\).
For each \(a\in\mathcal I\) we can construct a binary \(r\times\ell\) matrix \(U_a\) such that for \(0\le p<P\) the set
\[
 S(a,p)=\{u\in\mathbb F_2^\ell:a\cdot u=0,\ U_a u<p\}
\]
has size \(Bp\), where \(U_a u\) is read as an unsigned binary integer.
For every block of words \(0\le X_b<P\), \(b\in\mathcal I\), we can assign positive integer costs \(W_u\) for \(u\in\mathbb F_2^\ell\) and \(V_b\) for \(b\in\mathcal I\) such that for every \(a\in\mathcal I\) and \(0\le p<P\),
\begin{equation}\label{eq:diamond-word}
 \rho(p)+V_a+\sum_{u\in S(a,p)}W_u=D+B(p-X_a)^2 .
\end{equation}
We have \(0\le\rho(p)\le D\), and \(D\) and all costs are \(O(m^2P)\).
The matrices and costs can be computed in time polynomial in \(m\).
\end{lemma}

\begin{proof}
On a uniform vector the Hamming weight has mean \(\ell/2\) and variance \(\ell/4\).
By Chebyshev's inequality only an \(O(1/\ell)\) fraction of all vectors miss the weight interval.
Half have first bit one, giving \(|\mathcal I|\ge m/4\) for large \(\ell\).
We construct \(U_a\) so that summing a binary character over \(S(a,p)\) cancels the contributions of all other word indices and isolates the addressed index \(a\). More precisely, we require
\begin{equation}\label{eq:diamond-character}
 \sum_{u\in S(a,p)}(-1)^{b\cdot u}=Bp\,\mathbf{1}_{b=a}
 \qquad (b\in\mathcal I).
\end{equation}

Construct a binary \(r\times\ell\) matrix \(U_a\) supported on
the \(d=\operatorname{wt}(a)-1\) nonfirst coordinates of the
support of \(a\). Greedily append rows at distance greater than
\(0.02\ell\) from the span so far. The number of forbidden vectors
on these coordinates is at most
\[
 2^r\sum_{j=0}^{\lfloor0.02\ell\rfloor}\binom dj
 \le 2^{r+d H_2(0.02\ell/d)}<2^d ,
\]
where \(H_2(x)=-x\log x-(1-x)\log(1-x)\). Indeed, for
\(x=0.02\ell/d\), each word of weight \(j\le xd\) has probability
\(x^j(1-x)^{d-j}\ge 2^{-dH_2(x)}\) under independent Bernoulli
trials of mean \(x\). Here \(d\ge0.48\ell\) and \(H_2(x)<0.26\)
for large \(\ell\). Enumeration takes polynomial time in \(m\).
Every nonzero vector \(v\) in the final row span has weight above
\(0.02\ell\), first bit zero and
\(\operatorname{wt}(a+v)=\operatorname{wt}(a)-\operatorname{wt}(v)
<0.49\ell\). Hence adjoining \(a\) gives rank \(r+1\) and the
resulting span meets \(\mathcal I\) only at \(a\).

Each of the \(p\) fibers defining \(S(a,p)\) has size \(B\).
The character of \(a\) is constant one on each fiber.
For any other \(b\in\mathcal I\) the kernel of the stacked matrix contains a vector of dot product one with \(b\), since its orthogonal complement is the row span.
Translation by this vector cancels the character sum in pairs, proving~\eqref{eq:diamond-character}.

We now encode the entire block of words in a common collection of costs, using the character identity to recover a single addressed word. For a block of words, take
\[
 W_u=A-2\sum_{b\in\mathcal I}(-1)^{b\cdot u}X_b
 \quad(u\in\mathbb F_2^\ell),\qquad
 V_b=1+BX_b^2\quad(b\in\mathcal I).
\]
These costs are positive since \(|\mathcal I|\le m\) and \(A>2mP\).
By~\eqref{eq:diamond-character}, the selected \(W_u\) sum to \(ABp-2BpX_a\).
Adding \(V_a\) and \(\rho(p)\) gives~\eqref{eq:diamond-word}.
Here \(0\le\rho(p)\le D\) since \(p^2\le Ap\).
The bounds on \(D\) and the costs follow from \(B=m/(2P)\), and direct summation takes polynomial time.
\end{proof}

We next realize the arithmetic cost identity of Lemma~\ref{lem:diamond-word-costs} by a graph. A positive cost will be represented by a clique, and a carefully chosen family of large cliques will represent possible row and column choices. Lemma~\ref{lem:diamond-control} will force the addressed choices to survive at \(z\), so that the corresponding cost cliques incur their costs simultaneously.

\begin{lemma}[Lookup Reduction for Diamond-Free Edge Deletion]\label{lem:diamond-deletion-lookup}
For every sufficiently large power of two \(m\), diamond-free edge deletion admits a deterministic polynomial-time lookup reduction with \(k=m^{64}\) and \(n=\Theta(k^2 L)\).
It allows all binary tables of length \(n\) and circuits of size at most \(m\).
\end{lemma}

\begin{proof}
Let \(C\) be the address circuit. We first construct the families representing possible choices and the cliques realizing their joint costs.

\para{Representing choices and costs}
A positive joint cost \(w\) is realized by a clique of order \(w+2\). Set \(f=m^3\), larger than \(D\) and every individual cost since \(P\le m^{1/100}\). We use several row families and one column family. A family of order \(d\), a power of two at least \(f\), has \(d^3\) choices. Form \((d/f)^3\) disjoint groups, each containing the
points of \(\mathbb F_f^3\) and one additional vertex called a
\emph{tip} for each triple \((t,b,c)\in\mathbb F_f^3\). Make the
tip and the following \(f\) points into a clique, called its line,
\[
 (x,b+tx,c+t^2x)\qquad(x\in\mathbb F_f).
\]
A choice is a tip together with its line. The lines have the crucial property that distinct lines meet in at most one point and every triangle within a family is contained in one line. Consequently, a large number of choices can share point vertices without creating additional triangles. Indeed, two sides of a point triangle with the same direction lie on the same line. Three distinct directions are impossible since
the vectors \((1,t,t^2)\) are then independent by the Vandermonde
determinant, whereas the three displacements sum to zero.

Let \(Z\) consist of all points and tips, and add \(z\) adjacent
to all of \(Z\). In each family take as classes the \(d^3\) tips
and, for each fixed \(x\), the \(d^3/f\) points of first coordinate
\(x\) across the groups. These classes are independent. Each line
specifies one member of each of its family's \(f+1\) classes.

For a row tip \(u\) and column tip \(v\) with joint cost \(w>0\),
make a clique on \(u,v\) and \(w\) private vertices having no other
neighbors. For cost zero add nothing. The lines and these cost
cliques are edge-disjoint and contain every triangle outside \(z\).
Indeed, the graph on tips is bipartite and no point sees tips on
both sides.

A clique of order \(w+2\) implements cost \(w\) because any diamond-free graph obtained by deleting at least one of its edges requires at least \(w\) deletions within that clique. Indeed, suppose a deletion solution removes an edge \(xy\) of the clique.
If \(j\) other clique vertices still see both \(x,y\), they must be independent. Counting \(xy\), one lost adjacency for each
of the other \(w-j\) vertices and all edges among the \(j\) common
neighbors gives at least \(1+w-j+\binom j2\ge w\) deletions.

If both chosen lines of \(u,v\) remain complete with \(z\), then \(uv\) must be
deleted whenever present. Otherwise \(u,v,z\) and a point on the
row line induce a diamond. Exactly \(w\) deletions suffice in this
cost clique. Delete \(uv\) and the edges from \(u\) to all but one
of the private vertices. What remains is a clique with one pendant
edge.

\para{Encoding the table}
Use \(m+|\mathcal I|\) row families of order
\(d=2^{21\ell-5}\), one for each \(W_u\) and \(V_b\), and one
column family of order \(d'\), the smallest power of two with
\((d')^3\ge md^3\). Thus
\[
 md^3=k/2^{15},\qquad md^3\le(d')^3\le4md^3 .
\]
Use the first \(d^3/2\) choices in each row family and the first
\((d')^3/2\) column choices as indices. Reserve the last choice
in each row family as a dummy. Let \(\mathcal I_0\) consist of the
first \(m/4\) indices in \(\mathcal I\) in lexicographic order and
put \(r_0=2^{\lfloor\log r\rfloor}\). An address \((i,j,a,\nu)\)
specifies a row index, a column index, an element of \(\mathcal I_0\)
and a bit position among the first \(r_0\) positions. We encode
\(a\) by its rank in \(\mathcal I_0\), starting at zero. All four
range sizes are powers of two, so concatenation gives
\[
 n=d^3(d')^3 m r_0/16=\Theta(k^2\log k)
\]
bits, since \(r_0=\Theta(\ell)\). For each \(i,j,a\) append zeros
to the \(r_0\) table bits to form an \(r\)-bit word \(X_{ij,a}\),
most significant bit first. Put the words outside
\(\mathcal I_0\) equal to zero. For each \(i,j\) compute the costs
of this block and assign each to the pair of row choice \(i\) in
its own family and column choice \(j\). All unused pairs have cost
zero. Only the cost cliques depend on the table bits.

\para{Enforcing the lookup}
The auxiliary circuit guesses an input to \(C\) and an \(r\)-bit word \(p\). Require success and, for the emitted \((i,j,a,\nu)\), require bit \(\nu\) of \(p\) to be one, using the same order as in \(X_{ij,a}\). We use the guess to determine which cost cliques must be damaged and to compute the correction \(\rho(p)\). Prescribe column
choice \(j\) and row choice \(i\) in the family for \(V_a\) and
those for \(W_u\) with \(u\in S(a,p)\).
In every other row family prescribe the dummy. Compute the
identifiers of all tips and points on the prescribed lines and the
correction \(\rho(p)\). Use \(a_0=\lceil\log(D+1)\rceil\) correction bits, so \(2^{a_0}<2(D+1)\).

The circuit has size \(s_0=O(m^4\ell^{O(1)})\). Indeed, select \(a\)
and its matrix from \(O(m\ell^2)\) hardwired bits and test all
\(m\) vectors for membership in \(S(a,p)\). There are
\(g=(m+|\mathcal I|+1)(f+1)=O(m^4)\) output identifiers, each of
\(O(\ell)\) bits. They consist of a group index and either two or
three field elements. The field operations take \(\ell^{O(1)}\)
gates by polynomial multiplication and reduction modulo an
irreducible binary polynomial of degree \(3\ell\). Such a polynomial
can be found by enumeration and trial division in polynomial time
in \(m\). All other arithmetic uses \(O(\ell)\)-bit integers.

\para{Correctness}
Apply Lemma~\ref{lem:diamond-control}. For soundness, we show that no solution can avoid paying the required word-checking costs by damaging the prescribed lines. In a deletion solution of size at most \(\kappa\), each prescribed line together with \(z\) is an original clique of order \(f+2\). Every missing spoke there
counts in \(g-p_0\), since only the prescribed vertex can be active
in each class. Every missing line edge counts in \(e_0\). Damaging
this clique therefore costs at least \(f>D\), which is impossible.
Consequently a cost \(w>0\) between prescribed tips forces at
least \(w\) deletions counted in \(e_0\). The cost cliques
are edge-disjoint, so by~\eqref{eq:diamond-word},
\[
 D\ge\rho(p)+e_0\ge\rho(p)+V_a+\sum_{u\in S(a,p)}W_u
   =D+B(p-X_{ij,a})^2 .
\]
The budget therefore forces \(p=X_{ij,a}\). Since the circuit required the requested bit of \(p\) to be one, the original lookup succeeds.

Conversely, for an emitted one take \(p=X_{ij,a}\) and perform the
spoke deletions of Lemma~\ref{lem:diamond-control}. Repair each
chosen positive cost clique as above. By~\eqref{eq:diamond-word}
the total cost is \(\kappa\). Every triangle through \(z\) lies
on a chosen line enlarged by \(z\), since no conflict has two
active ends and no chosen row and column tips remain adjacent.
Outside \(z\) the triangles remain in lines and intact or residual
cost cliques. These cliques, with the chosen lines enlarged, are
edge-disjoint, proving diamond-freeness.

\para{Size and parameter bounds}
We check that the prescribed budget scale suffices:
\[
 |Z|=2\bigl((m+|\mathcal I|)d^3+(d')^3\bigr)\le12k/2^{15}.
\]
Since \(D+s_0+\sum_i b_i=O(m^4\ell^{O(1)})\) and \(2^{a_0}<2(D+1)\), the terms after \(8|Z|\) in~\eqref{eq:diamond-copy-count} total \(O(m^8\ell^{O(1)})=o(k)\).
Hence \(\kappa\le9|Z|+o(k)<k\). There are at most \(|Z|^2\)
cost cliques, each with at most \(f\) private vertices. Padding by Lemma~\ref{lem:diamond-control} gives the required parameter \(k\), and the entire construction takes polynomial time in \(m\).
\end{proof}

\subsubsection{Diamond Editing via Progression-Free Sets and Forced Insertions}

For editing, we use the same neighborhood prescription but a different way to encode information. Rather than verifying a word through deletion costs, we represent each row and each column by a triple of points and a private tip. We use a large progression-free set to generate many triples while controlling the triangles on their shared points. The neighborhood prescription then leaves a budget of only two further modifications, forcing the insertion of one edge from \(z\) to the addressed tip on each side. Adjacency between the two tips encodes a zero entry of the table.

\begin{lemma}[Lookup Reduction for Diamond-Free Edge Editing]\label{lem:diamond-editing-lookup}
For every sufficiently large power of two \(m\), diamond-free edge editing admits a deterministic polynomial-time lookup reduction with \(k=1024m\) and \(n\ge k^4\exp(-2c\sqrt L)\) for an absolute constant \(c>0\).
It allows all binary tables of length \(n\) and circuits of size at most \(m^{1/64}\).
\end{lemma}

\begin{proof}
Write \(m=2^\ell\) and let \(C\) be the address circuit.
The table will be indexed by pairs of triples, one triple on each of two sides. We first construct a large progression-free set supporting these triples and a small circuit for decoding an index.

Use Behrend's construction~\cite{Behrend46} with
\(d=\lfloor\sqrt\ell\rfloor\) digits in \(\{0,\ldots,B-1\}\),
where \(B=2^{\lfloor\ell/d\rfloor-1}\). Read the digits in base
\(2B\), obtaining integers in \(\{0,\ldots,m-1\}\). Take a largest
class of digit vectors of equal squared Euclidean norm. Round its
size down to a power of two and keep that many vectors in
lexicographic order, obtaining a set \(A\) of integers with
\[
 |A|\ge\frac{B^d}{2(1+dB^2)}
      \ge m\exp(-O(\sqrt\ell)).
\]
The second inequality uses \(d\log B\ge\ell-2d\) and
\(\log(dB^2)=O(\sqrt\ell)\). In an equation \(a+b=2c\) with
\(a,b,c\in A\) there are no carries,
so the vector for \(c\) is the midpoint of the other two. Equal
norms force \(a=b=c\).

A circuit can recover the member of \(A\) of a specified rank in
\(\exp(O(\sqrt\ell))\) gates. Tabulate the counts of digit suffixes
by length and squared norm up to \(dB^2\), summing over the first
digit of a suffix. Decode successive digits by subtracting counts
for skipped digits. The counts have at most \(\ell+1\) bits, so
even full scans for each trial digit give the claimed size.

\para{Construction}
On each side use three independent classes of \(M=3m\) points
each, labeled from \(0\) to \(3m-1\). For every \(0\le x<m\)
and \(a\in A\) make the triple
\[
 (x,x+a,x+2a)
\]
in the three classes a clique together with its own new tip.
Two points determine at most one triple, and every triangle on points is one of the prescribed triples. The second property follows because the successive differences \(a,b\) and total difference \(2c\) satisfy \(a+b=2c\) with \(a,b,c\in A\). The absence of nontrivial three-term arithmetic progressions enforces \(a=b=c\), preventing unintended triangles among the shared points.
Use one side for rows and one for columns, indexing a triple by
\(x\) and the rank of \(a\). Join a row tip to a column tip exactly
when the corresponding bit is zero. Add no other edges between
sides. The table length is
\[
 n=(m|A|)^2\ge k^4\exp(-2c\sqrt L)
\]
for a sufficiently large absolute constant \(c\).

To prescribe one triple on each side, use all six point classes
as \(Z\) and join \(z\) to the points
and to no tip. Require success of \(C\) and compute the six point
identifiers of its addressed triples. Apply the construction of
Lemma~\ref{lem:diamond-control} with \(D=2\) and \(\rho=0\).
All triangles outside \(z\) lie in the original four-cliques of
triples and tips. Indeed, no conflict lies in such a triangle, the
tip graph is bipartite, and points see tips only on their own side.
The circuit has size
\(s_0=O(m^{1/64}+\exp(O(\sqrt\ell)))\). Since
\((s_0+\log m)(s_0+3)=o(m)\),~\eqref{eq:diamond-copy-count} gives
\(|Y|\le48M+o(m)\) and hence
\(\kappa\le54M+o(m)<k\).

\para{Correctness}
In any solution of size at most \(\kappa\), Lemma~\ref{lem:diamond-control} gives a successful computation and \((6-p_0)+e_0\le2\). The remaining budget forces exactly one insertion on each side. To see this, observe that the prescribed triple, its tip \(u\) and \(z\) initially induce \(K_5\) minus \(zu\). A deleted spoke in either set counts in
\(6-p_0\), since only prescribed points can remain adjacent to
\(z\). Every other internal edit counts in \(e_0\).
These two five-vertex sets share only \(z\) and each
requires a change, so exactly one change is made in each. The only
possibility is to insert \(zu\). Indeed, every possible deletion
touches a point, and omitting that point leaves \(K_4\) minus
\(zu\). Thus \(e_0=2\) and all six prescribed spokes survive.
No other pair among \(z\), the six points and the two tips can change. In particular, the adjacency encoding the table entry cannot be modified. If the two prescribed tips were adjacent, they would now induce a diamond with \(z\) and a prescribed row point. Their table entry is therefore one.

Conversely, for an emitted one perform the spoke deletions of
Lemma~\ref{lem:diamond-control} and insert both prescribed tip
edges at \(z\). The cost is \(\kappa\). No conflict has two active
ends and the two tips are nonadjacent. Thus every triangle through
\(z\) lies in one of the two prescribed four-cliques enlarged by
\(z\). These enlarged cliques together with all other original
four-cliques are edge-disjoint and contain every triangle.
This proves diamond-freeness.
Applying the padding of Lemma~\ref{lem:diamond-control} gives the required parameter \(k\).
The construction and padding take polynomial time in \(m\).
\end{proof}

\subsection{Lookup via Domination and Module Substitution}\label{sec:module-lower}
Unlike the preceding constructions, the following reduction uses a module inducing \(P_4\) rather than vertices common to the maximum cliques of \(H\). We first establish a lookup reduction for \(P_4\) itself and then lift it to any graph \(H\) containing such a module without increasing the modification budget.
\ifSubfilesClassLoaded{A graph is a cograph if it has no induced \(P_4\). Equivalently, nonempty cographs are obtained from single vertices by disjoint unions and complete joins~\cite{CLB81}.}{Recall from Lemma~\ref{lem:path-decomposition} the characterization of nonempty cographs by disjoint unions and complete joins~\cite{CLB81}.}

The key is to encode successful table lookups as minimum dominating sets in bipartite graphs with no four-cycle. In such graphs, the domination number \(\gamma(G)\) determines the minimum number of changes needed to obtain a cograph, by the star-forest argument used in the upper-bound construction. We organize the table into rows of words and restrict how often two rows can agree. This permits sharing vertices that represent the same word across different row constraints without creating a four-cycle. Although the table family is restricted, it still contains sufficiently many tables for Lemma~\ref{lem:lookup-bound}.

\begin{lemma}[Table Lookup via Domination]\label{lem:path-table}
For every sufficiently large \(k\), at scale \(m=k\) there is a polynomial-time recognizable family of \(n=\Theta(kL)\)-bit tables with \(\log|\mathcal T_k|=\Omega(kL)\).
For each such table \(T\) and each address circuit \(C\) of size at most \(k^{1/8}\), we can construct in polynomial time a bipartite graph \(G\) without four-cycles and an integer \(D\) such that
\[
 \gamma(G)\le D \quad\Longleftrightarrow\quad T_i=1\text{ for some }i\in E(C).
\]
Moreover, \(0\le |E(G)|-|V(G)|+D\le k\).
\end{lemma}

\begin{proof}
We first describe the allowed tables and bound their number. Let \(b=\lceil\log k\rceil\), \(w=\lfloor\log(k/b^2)\rfloor\), and \(N=\lfloor k/(2b)\rfloor\). Store \(N\) rows of \(b\) words of \(w\) bits each. Thus \(n=Nbw=\Theta(kL)\). Require any two rows to agree in at most one column. When choosing a new row, the fraction excluded
by earlier rows is at most \(N\binom b2 2^{-2w}=O(b^5/k)\).
Multiplying the available fractions gives
\(\log|\mathcal T_k|\ge n-O(b^4)\). Membership is tested by comparing
all pairs of rows.

We next encode a successful lookup by a Boolean formula. Decode the emitted address modulo \(n\) as a row, a column and a bit within a word, using binary division. Require success of the circuit, guess the word and require its specified bit to be one. Use indicators \(R_i\) for the selected row and \(W_{j,u}\) for
the event that column \(j\) is selected and word \(u\) is guessed.
Binary prefix trees and the
circuit constraints use \(O(N+b2^w+k^{1/8}+\log^{O(1)} k)=O(k/b)\)
literal occurrences in clauses of width at most three. Give the
indicators distinct variables. If \(u_{ij}\) is the stored word, add
one clause per row,
\[
 \neg R_i\ \lor\ \bigvee_{j=1}^{b} W_{j,u_{ij}} .
\]
Exactly one \(R_i\) and one \(W_{j,u}\) are true. Thus the clause of
the selected row enforces \(u=u_{ij}\), and the formula is satisfiable
exactly when the circuit can emit the address of a one.

We now encode satisfiability by the domination number of a bipartite graph without four-cycles. The important saving comes from reusing vertices corresponding to the same word indicator in different row clauses. Use a distinct vertex, called a \emph{port}, for each ordinary literal occurrence and each \(\neg R_i\) above. For each \(W_{j,u}\), share one additional port among its occurrences in the row clauses. Discard
tautologies and repeated literals before assigning ports. For each
variable with \(a'\ge1\) ports make a cycle of length \(6a'\) with
one block of six vertices per port. Within its block put a positive
port at position zero and a negative port at position four. Add one vertex per
clause and join it to its ports. The graph is bipartite since all ports
have even indices. A four-cycle with one clause vertex would require
a clause to meet one variable cycle twice. A four-cycle with two
clause vertices would require two shared ports, impossible since
only row clauses share ports and two rows agree in at most one
column. The variable cycles themselves have length at least six.

To force consistent variable assignments, we use an exact domination threshold. Put \(D=\sum 2a'\), summing over the variables. The cycle vertices
of index two modulo three are never ports. Their closed neighborhoods
partition the cycle vertices into \(D\) triples. Hence every dominating
set has size at least \(D\), with equality only if it takes \(2a'\)
vertices from each cycle and no clause vertices. In that case the
cyclic gaps are at most three and average three. Residues zero and one
give true and false, respectively. Residue two uses no port and permits
either value. Each clause must see a selected port and hence has a
true literal. Conversely, choosing the residue of each variable
according to a satisfying assignment dominates the cycles and every
clause vertex. Thus the domination number equals \(D\) exactly when
the formula is satisfiable.

Set \(k_0=|E(G)|-|V(G)|+D\). Sharing the word ports keeps the number
of cycle vertices at \(O(k/b)\), while the row clauses contribute
\(Nb\) word incidences. All other terms total \(O(k/b)\), so
\(k_0=Nb+O(k/b)\) lies between zero and \(k\) for large \(k\).
\end{proof}

It remains to translate the domination threshold into the number of changes needed to obtain a cograph. The star-forest characterization of optimal modifications on the constructed graph gives the same cost for deletion and editing. We pad the resulting instance so that the parameter equals the scale of the table family; completion follows by self-complementarity of \(P_4\).

\begin{lemma}[Lookup Reductions for \(P_4\)-Free Edge Modification]\label{lem:path-lookup}
For \(P_4\)-free edge deletion, editing and completion, there are polynomial-time lookup reductions with \(m=k\) and \(\log|\mathcal T_k|=\Omega(kL)\).
\end{lemma}

\begin{proof}
Take \(G,D\) from Lemma~\ref{lem:path-table}.
On this graph the minimum number of changes for cograph edge deletion and editing is \(|E(G)|-|V(G)|+\gamma(G)\).
\ifSubfilesClassLoaded{A minimum dominating set gives a spanning
star forest with \(|V(G)|-\gamma(G)\) edges by assigning every other
vertex to a neighboring dominator. Conversely every spanning star
forest supplies one dominator per component, counting isolated vertices.

To see why additions cannot help, let \(J\) be any cograph on the same
vertices. We find a star forest in \(G\cap J\) with at least
\(|E(G)\cap E(J)|-|E(J)\setminus E(G)|\) edges. Induct on the order.
For a disjoint union apply induction on each part. For a complete join
with parts \(X,Y\), do the same if no edge of \(G\) crosses the cut.
Otherwise take a nontrivial component of the crossing edges of \(G\),
with shores \(X'\subseteq X\), \(Y'\subseteq Y\) of sizes \(x,y\)
and \(e\) edges. Both shores are independent in \(G\).
For each \(v\in X\setminus X'\), its neighbors in \(X'\) have disjoint
nonempty neighborhoods in \(Y'\) by four-cycle exclusion. Thus the
\(y\) additions from \(v\) to \(Y'\) pay for discarding all its retained
edges into \(X'\). Apply the symmetric argument on the other side.

Inside the component it remains to keep \(2e-xy\) edges. For \(x=1\)
keep the star. For \(x\ge2\), any two vertices of \(X'\) have degree
sum at most \(y+1\), so \(2e\le x(y+1)\). Choose one incident edge
for each vertex of \(X'\), giving a star forest with \(x\ge2e-xy\)
edges. Induction on the remaining vertices completes the argument.}{%
Indeed, by Lemma~\ref{lem:star-forest} the maximum number of retained
edges minus the number of insertions is \(|V(G)|-\gamma(G)\).}

It follows that \(k_0=|E(G)|-|V(G)|+D\) changes suffice exactly when the lookup succeeds.
By Lemma~\ref{lem:path-table}, \(0\le k_0\le k\).
Add \(k-k_0\) disjoint copies of \(P_4\). Each requires an internal
change, and one per copy suffices since cographs are closed under
disjoint union. Complementing the deletion instance gives completion
since \(P_4\) is self-complementary.
\end{proof}

To lift the lookup reduction from \(P_4\) to \(H\), we exploit the uniform adjacencies between the specified module and every outside vertex. By replacing each outside vertex by sufficiently many false twins, we ensure that any remaining induced \(P_4\) in the substituted graph extends to an induced \(H\). For the reverse direction, we show that substituting a cograph for the path yields an \(H\)-free graph. The reduction preserves the parameter for all three types of modification.

\begin{lemma}[Parameter-Preserving Lifting via \(P_4\) Modules]\label{lem:module-lift}
Suppose \(H\) has a module inducing \(P_4\).
For deletion, editing and completion, a \(P_4\)-free edge modification instance \((G,k)\) can be transformed in polynomial time into an equivalent \(H\)-free instance with the same type of modification and the same parameter \(k\).
\end{lemma}

\begin{proof}
If \(k\ge\binom{|V(G)|}{2}\), the input is a yes-instance and we return the empty graph with parameter \(k\).
Otherwise, contract the specified module of \(H\) to one vertex. Substitute \(G\) for that vertex and \(2k+1\) false twins for every outside vertex, preserving adjacencies between parts. At most \(k\) changes touch at most \(2k\) vertices, so each outside part has an untouched representative. Any induced \(P_4\) remaining in the copy of \(G\) therefore extends to an induced \(H\), using one untouched vertex from each outside part. Thus any solution of the constructed instance restricts to a solution of the original instance.

Conversely, we need to establish that correcting the copy of \(G\) suffices, even if \(H\) has other induced copies of \(P_4\). For this purpose, write \(\pi(X)\) for the minimum number of modules inducing cographs in a partition of \(V(X)\). Taking an induced subgraph cannot increase \(\pi\), since the nonempty intersections of the parts with the remaining vertices still qualify. Substituting
cographs for vertices cannot increase \(\pi\) either. Each expanded
part remains a module and induces a cograph, since in its expression
by disjoint unions and complete joins we can replace each singleton
by the corresponding cograph.

Take an optimal partition of \(H\). Each part meets the distinguished
path in a module of \(P_4\). It cannot contain the entire path,
and \(P_4\) has no proper nonsingleton module. A part meeting the
path in one vertex contains no outside vertex, since the path
vertex has both a neighbor and a nonneighbor among the other three,
whereas every outsider sees them uniformly. Thus the four path
vertices are singleton parts. Contracting the path replaces these
parts by one and preserves all other parts as modules, so \(\pi\)
decreases by at least three. Substituting
a corrected cograph and independent sets now gives a graph with
smaller \(\pi\) than \(H\), which precludes an induced \(H\).
The construction preserves \(k\).
\end{proof}

\subsection{Proof of the Lower-Bound Meta-Theorem}\label{sec:lower-combine}
We have constructed lookup reductions for all the cases in Lemma~\ref{lem:reductions}. We now verify their information bounds and then invoke the common lower-bound argument of Lemma~\ref{lem:lookup-bound}, independently of the details of the graph constructions.

\begin{proof}[Proof of Lemma~\ref{lem:reductions}]
Lemma~\ref{lem:common-lookup} gives the first row.
Lemmas~\ref{lem:diamond-deletion-lookup} and~\ref{lem:diamond-editing-lookup} give the two rows for the diamond.
In each case all binary tables of the specified length are allowed, so \(\log|\mathcal T_m|=n\).

For the last row, apply Lemma~\ref{lem:path-lookup} and then Lemma~\ref{lem:module-lift}.
The latter preserves the parameter and the answer, so the same family of tables gives \(\log|\mathcal T_k|=\Omega(kL)\) for \(H\).
\end{proof}

\begin{proof}[Proof of Theorem~\paperref{thm:intro-lower}{2}]
Assume \(\NP\ne\coNP\).
Apply Lemma~\ref{lem:lookup-bound} to each row of Lemma~\ref{lem:reductions}.
For \(t\ge3\) and \(s\ge2\), the square root of the first bound is \(k^{(q-1)/2}R^{q-3}\).
For diamond deletion and editing the square roots are \(k\sqrt L\) and \(k^2\exp(-c\sqrt L)\), respectively.
For a module inducing \(P_4\) we obtain \(\sqrt{kL}\) for each type of modification.
These are precisely the functions \(f(k)\) for which the theorem excludes kernels on \(o(f(k))\) vertices.
\end{proof}
\ifSubfilesClassLoaded{\paperreferences}{}
\end{document}

\section{Conclusion}\label{sec:conclusion}
In this paper, we have established complementary kernelization meta-theorems concerning the vertex complexity of \(H\)-free edge modification. Rather than designing a separate kernelization for each forbidden graph \(H\), our upper-bound framework identifies conditions under which a compact verification procedure can be re-encoded as a small graph. Our lower-bound framework, in turn, relates the vertex complexity of a kernel to the amount of information that can be encoded in an edge modification instance. Together, these frameworks reveal how structural properties of forbidden graphs can be exploited to derive quantitative bounds for entire families of problems.

The main question raised by this work is whether a stronger meta-theorem can simultaneously improve the vertex bounds for a broad family of forbidden graphs, rather than improving the bounds for individual problems one at a time. Can the current conditions on the maximum cliques of \(H\) be replaced by more general structural conditions? More fundamentally, can we identify structural parameters of \(H\) that yield both strong upper bounds and matching or nearly matching lower bounds in a unified way? Such quantitative meta-theorems would take the study of kernelization beyond characterizing the existence of polynomial kernels, toward understanding the optimal kernel sizes of entire families of graph modification problems.

The re-encoding perspective also suggests a broader question: to what extent can compact verification procedures be transformed into small equivalent instances for other parameterized problems? In particular, it would be interesting to develop analogous meta-theorems for graph modification problems defined by finite families of forbidden induced subgraphs, and more generally for other classes of problems in which the solution can be verified using a compact representation. We believe that a systematic study of this connection offers a promising route towards stronger and more unified kernelization results.

\section*{AI Disclosure}
\(H\)-\textsc{Free Edge Modification} was one of the first problems we explored when we began experimenting with AI-assisted research.
Initially, we focused on a single problem, \textsc{Diamond-Free Edge Deletion}, aiming to improve both the upper and lower bounds on the number of vertices in a kernel.
Despite several rounds of discussions with successive models from GPT-5 to GPT-6, we were unable to improve the quadratic vertex bound.

When GPT-6.3 became available, we revisited the problem with the model, which developed a near-linear vertex kernel for \textsc{Diamond-Free Edge Deletion}.
As we examined the construction and worked through its proof, we realized that the improvement could be understood in terms of the re-encoding technique introduced by Sheng and Xiao~\cite{SX26} for \(d\)-\textsc{Hitting Set}.
It was particularly interesting to us that the ideas underlying their element-kernel could be adapted to obtain a vertex kernel for \textsc{Diamond-Free Edge Deletion}.

This observation led us to ask whether the same technique could be applied more broadly to \(H\)-\textsc{Free Edge Modification} and yield a kernelization meta-theorem.
Through further investigation and repeated discussions with AI, we obtained the upper- and lower-bound meta-theorems and their applications presented in this paper.

Throughout this process, we also used AI to help us understand and organize the proofs, draft and revise the manuscript, prepare the figures, and search the literature for related work and references.

The authors take full responsibility for the content of this paper, including the correctness of all results and proofs.

\paperreferences

@article{LY80,
  author       = {Lewis, John M. and Yannakakis, Mihalis},
  title        = {The node-deletion problem for hereditary properties is {NP}-complete},
  journal      = {Journal of Computer and System Sciences},
  volume       = {20},
  number       = {2},
  pages        = {219--230},
  year         = {1980},
  doi          = {10.1016/0022-0000(80)90060-4}
}

@article{Cai96,
  author       = {Cai, Leizhen},
  title        = {Fixed-parameter tractability of graph modification problems for hereditary properties},
  journal      = {Information Processing Letters},
  volume       = {58},
  number       = {4},
  pages        = {171--176},
  year         = {1996},
  doi          = {10.1016/0020-0190(96)00050-6}
}

@article{CDFG23,
  author       = {Crespelle, Christophe and Drange, P{\aa}l Gr{\o}n{\aa}s and Fomin, Fedor V. and Golovach, Petr A.},
  title        = {A survey of parameterized algorithms and the complexity of edge modification},
  journal      = {Computer Science Review},
  volume       = {48},
  pages        = {100556},
  year         = {2023},
  doi          = {10.1016/j.cosrev.2023.100556}
}

@article{AravindSS17,
  author       = {Aravind, N. R. and Sandeep, R. B. and Sivadasan, Naveen},
  title        = {Dichotomy results on the hardness of {$H$}-free edge modification problems},
  journal      = {SIAM Journal on Discrete Mathematics},
  volume       = {31},
  number       = {1},
  pages        = {542--561},
  year         = {2017},
  doi          = {10.1137/16M1055797}
}

@article{FKNRSSTW08,
  author       = {Fellows, Michael R. and Knauer, Christian and Nishimura, Naomi and
             Ragde, Prabhakar and Rosamond, Frances A. and Stege, Ulrike and
             Thilikos, Dimitrios M. and Whitesides, Sue},
  title        = {Faster fixed-parameter tractable algorithms for matching and packing problems},
  journal      = {Algorithmica},
  volume       = {52},
  number       = {2},
  pages        = {167--176},
  year         = {2008},
  doi          = {10.1007/s00453-007-9146-y}
}

@book{FG06,
  author       = {Flum, J{\"o}rg and Grohe, Martin},
  title        = {Parameterized complexity theory},
  series       = {Texts in Theoretical Computer Science. An EATCS Series},
  publisher    = {Springer},
  year         = {2006},
  doi          = {10.1007/3-540-29953-X}
}

@article{AbuKhzam10,
  author       = {Abu-Khzam, Faisal N.},
  title        = {A kernelization algorithm for {$d$}-hitting set},
  journal      = {Journal of Computer and System Sciences},
  volume       = {76},
  number       = {7},
  pages        = {524--531},
  year         = {2010},
  doi          = {10.1016/j.jcss.2009.09.002}
}

@book{Moser10,
  author       = {Moser, Hannes},
  title        = {Finding optimal solutions for covering and matching problems},
  publisher    = {Cuvillier Verlag},
  address      = {G{\"o}ttingen},
  year         = {2010},
  isbn         = {978-3-86955-243-9},
  url          = {https://cuvillier.de/get/ebook/881/9783869552439.pdf}
}

@article{LiuXHS27,
  author       = {Liu, Yuxi and Xiao, Mingyu},
  title        = {A refined kernel for {$d$}-hitting set},
  journal      = {Journal of Computer and System Sciences},
  volume       = {164},
  pages        = {103861},
  year         = {2027},
  doi          = {10.1016/j.jcss.2026.103861}
}

@article{CaiCai15,
  author       = {Cai, Leizhen and Cai, Yufei},
  title        = {Incompressibility of {$H$}-free edge modification problems},
  journal      = {Algorithmica},
  volume       = {71},
  number       = {3},
  pages        = {731--757},
  year         = {2015},
  doi          = {10.1007/s00453-014-9937-x}
}

@article{CKJ01,
  author       = {Chen, Jianer and Kanj, Iyad A. and Jia, Weijia},
  title        = {Vertex cover: Further observations and further improvements},
  journal      = {Journal of Algorithms},
  volume       = {41},
  number       = {2},
  pages        = {280--301},
  year         = {2001},
  doi          = {10.1006/jagm.2001.1186}
}

@article{Lampis11,
  author       = {Lampis, Michael},
  title        = {A kernel of order {$2k-c\log k$} for vertex cover},
  journal      = {Information Processing Letters},
  volume       = {111},
  number       = {23--24},
  pages        = {1089--1091},
  year         = {2011},
  doi          = {10.1016/j.ipl.2011.09.003}
}

@misc{KPSXZ26,
  author       = {Kundu, Madhumita and Panolan, Fahad and Saurabh, Saket and
             Xue, Jie and Zehavi, Meirav},
  title        = {After {ETH}: Foundations of subexponential parameterized algorithms},
  howpublished = {arXiv preprint},
  year         = {2026},
  url          = {https://arxiv.org/abs/2612.03668}
}

@article{CM12,
  author       = {Chen, Jianer and Meng, Jie},
  title        = {A {$2k$} kernel for the cluster editing problem},
  journal      = {Journal of Computer and System Sciences},
  volume       = {78},
  number       = {1},
  pages        = {211--220},
  year         = {2012},
  doi          = {10.1016/j.jcss.2011.04.001}
}

@article{CC12,
  author       = {Cao, Yixin and Chen, Jianer},
  title        = {Cluster editing: Kernelization based on edge cuts},
  journal      = {Algorithmica},
  volume       = {64},
  number       = {1},
  pages        = {152--169},
  year         = {2012},
  doi          = {10.1007/s00453-011-9595-1}
}

@misc{FS26,
  author       = {Firbas, Alexander and Sorge, Manuel},
  title        = {Cluster editing in subexponential fixed-parameter time},
  howpublished = {arXiv preprint},
  year         = {2026},
  url          = {https://arxiv.org/abs/2611.27956}
}

@article{Tsur20,
  author       = {Tsur, Dekel},
  title        = {Faster algorithms for cograph edge modification problems},
  journal      = {Information Processing Letters},
  volume       = {158},
  pages        = {105946},
  year         = {2020},
  doi          = {10.1016/j.ipl.2020.105946}
}

@article{GGHN05,
  author       = {Gramm, Jens and Guo, Jiong and H{\"u}ffner, Falk and Niedermeier, Rolf},
  title        = {Graph-modeled data clustering: Exact algorithms for clique generation},
  journal      = {Theory of Computing Systems},
  volume       = {38},
  number       = {4},
  pages        = {373--392},
  year         = {2005},
  doi          = {10.1007/s00224-004-1178-y}
}

@techreport{BCCFTM06,
  author       = {Bodlaender, Hans L. and Cai, Leizhen and Chen, Jianer and
                 Fellows, Michael R. and Telle, Jan Arne and Marx, D{\'a}niel},
  title        = {Open problems in parameterized and exact computation --- {IWPEC} 2006},
  institution  = {Department of Information and Computing Sciences, Utrecht University},
  number       = {UU-CS-2006-052},
  year         = {2006},
  url          = {https://ics-archive.science.uu.nl/research/techreps/repo/CS-2006/2006-052.pdf}
}

@inproceedings{FLRS07,
  author       = {Fellows, Michael R. and Langston, Michael A. and Rosamond, Frances A. and Shaw, Peter},
  title        = {Efficient parameterized preprocessing for cluster editing},
  booktitle    = {Fundamentals of Computation Theory (FCT 2007)},
  series       = {Lecture Notes in Computer Science},
  volume       = {4639},
  pages        = {312--321},
  publisher    = {Springer},
  year         = {2007},
  doi          = {10.1007/978-3-540-74240-1_27}
}

@phdthesis{Guo06,
  author       = {Guo, Jiong},
  title        = {Algorithm design techniques for parameterized graph modification problems},
  school       = {Friedrich Schiller University Jena},
  year         = {2006},
  url          = {https://fpt.akt.tu-berlin.de/publications/theses/guo06.pdf}
}

@article{Guo09,
  author       = {Guo, Jiong},
  title        = {A more effective linear kernelization for cluster editing},
  journal      = {Theoretical Computer Science},
  volume       = {410},
  number       = {8--10},
  pages        = {718--726},
  year         = {2009},
  doi          = {10.1016/j.tcs.2008.10.021}
}

@article{GK20,
  author       = {Gr{\"u}ttemeier, Niels and Komusiewicz, Christian},
  title        = {On the relation of strong triadic closure and cluster deletion},
  journal      = {Algorithmica},
  volume       = {82},
  number       = {4},
  pages        = {853--880},
  year         = {2020},
  doi          = {10.1007/s00453-019-00617-1}
}

@article{BBCKP22,
  author       = {Bathie, Gabriel and Bousquet, Nicolas and Cao, Yixin and Ke, Yuping and Pierron, Th{\'e}o},
  title        = {(Sub)linear kernels for edge modification problems toward structured graph classes},
  journal      = {Algorithmica},
  volume       = {84},
  number       = {11},
  pages        = {3338--3364},
  year         = {2022},
  doi          = {10.1007/s00453-022-00969-1}
}

@article{GG23,
  author       = {Gao, Wen-Yu and Gao, Hang},
  title        = {{$2k$}-vertex kernels for cluster deletion and strong triadic closure},
  journal      = {Journal of Computer Science and Technology},
  volume       = {38},
  number       = {6},
  pages        = {1431--1439},
  year         = {2023},
  doi          = {10.1007/s11390-023-1420-1}
}

@mastersthesis{YCai12,
  author       = {Cai, Yufei},
  title        = {Polynomial kernelisation of {$H$}-free edge modification problems},
  type         = {MPhil thesis},
  school       = {The Chinese University of Hong Kong},
  year         = {2012}
}

@article{FGKNU11,
  author       = {Fellows, Michael R. and Guo, Jiong and Komusiewicz, Christian and Niedermeier, Rolf and Uhlmann, Johannes},
  title        = {Graph-based data clustering with overlaps},
  journal      = {Discrete Optimization},
  volume       = {8},
  number       = {1},
  pages        = {2--17},
  year         = {2011},
  doi          = {10.1016/j.disopt.2010.09.006}
}

@inproceedings{SS15,
  author       = {Sandeep, R. B. and Sivadasan, Naveen},
  title        = {Parameterized lower bound and improved kernel for diamond-free edge deletion},
  booktitle    = {10th International Symposium on Parameterized and Exact Computation (IPEC 2015)},
  series       = {Leibniz International Proceedings in Informatics (LIPIcs)},
  volume       = {43},
  pages        = {365--376},
  publisher    = {Schloss Dagstuhl -- Leibniz-Zentrum f{\"u}r Informatik},
  year         = {2015},
  doi          = {10.4230/LIPIcs.IPEC.2015.365}
}

@article{KW13,
  author       = {Kratsch, Stefan and Wahlstr{\"o}m, Magnus},
  title        = {Two edge modification problems without polynomial kernels},
  journal      = {Discrete Optimization},
  volume       = {10},
  number       = {3},
  pages        = {193--199},
  year         = {2013},
  doi          = {10.1016/j.disopt.2013.02.001}
}

@article{SST04,
  author       = {Shamir, Ron and Sharan, Roded and Tsur, Dekel},
  title        = {Cluster graph modification problems},
  journal      = {Discrete Applied Mathematics},
  volume       = {144},
  number       = {1--2},
  pages        = {173--182},
  year         = {2004},
  doi          = {10.1016/j.dam.2004.01.007}
}

@article{vanBevern14,
  author       = {van Bevern, Ren{\'e}},
  title        = {Towards optimal and expressive kernelization for {$d$}-hitting set},
  journal      = {Algorithmica},
  volume       = {70},
  number       = {1},
  pages        = {129--147},
  year         = {2014},
  doi          = {10.1007/s00453-013-9774-3}
}

@article{Olariu88,
  author       = {Olariu, Stephan},
  title        = {Paw-free graphs},
  journal      = {Information Processing Letters},
  volume       = {28},
  number       = {1},
  pages        = {53--54},
  year         = {1988},
  doi          = {10.1016/0020-0190(88)90143-3}
}

@article{CLB81,
  author       = {Corneil, Derek G. and Lerchs, H. and Stewart Burlingham, L.},
  title        = {Complement reducible graphs},
  journal      = {Discrete Applied Mathematics},
  volume       = {3},
  number       = {3},
  pages        = {163--174},
  year         = {1981},
  doi          = {10.1016/0166-218X(81)90013-5}
}

@article{Behrend46,
  author       = {Behrend, Felix A.},
  title        = {On sets of integers which contain no three terms in arithmetical progression},
  journal      = {Proceedings of the National Academy of Sciences},
  volume       = {32},
  number       = {12},
  pages        = {331--332},
  year         = {1946},
  doi          = {10.1073/pnas.32.12.331}
}

@article{MS22,
  author       = {Marx, D{\'a}niel and Sandeep, R. B.},
  title        = {Incompressibility of {$H$}-free edge modification problems: Towards a dichotomy},
  journal      = {Journal of Computer and System Sciences},
  volume       = {125},
  pages        = {25--58},
  year         = {2022},
  doi          = {10.1016/j.jcss.2021.11.001}
}

@misc{CKP13,
  author       = {Cygan, Marek and Kowalik, {\L}ukasz and Pilipczuk, Marcin},
  title        = {Open problems from {Workshop on Kernels}},
  howpublished = {WorKer 2013, Warsaw, Poland},
  month        = apr,
  year         = {2013}
}

@article{ASSClaw17,
  author       = {Aravind, N. R. and Sandeep, R. B. and Sivadasan, Naveen},
  title        = {On polynomial kernelization of {$\mathcal{H}$}-free edge deletion},
  journal      = {Algorithmica},
  volume       = {79},
  number       = {3},
  pages        = {654--666},
  year         = {2017},
  doi          = {10.1007/s00453-016-0215-y}
}

@misc{Yuan26,
  author       = {Yuan, Hanchun},
  title        = {A kernel lower bound for claw-free edge completion},
  howpublished = {arXiv preprint},
  year         = {2026},
  url          = {https://arxiv.org/abs/2612.20429}
}

@misc{YSX26,
  author       = {Yuan, Hanchun and Sheng, Zimo and Xiao, Mingyu},
  title        = {A polynomial kernel for claw-free edge deletion},
  howpublished = {arXiv preprint},
  year         = {2026},
  url          = {https://arxiv.org/abs/2612.29226}
}

@misc{SX26,
  author       = {Sheng, Zimo and Xiao, Mingyu},
  title        = {A near-linear element-kernel for {$d$}-hitting set},
  howpublished = {arXiv preprint},
  year         = {2026},
  url          = {https://arxiv.org/abs/2609.06512}
}

@inproceedings{LOZ22,
  author       = {Lu, Zhenjian and Oliveira, Igor C. and Zimand, Marius},
  title        = {Optimal coding theorems in time-bounded {Kolmogorov} complexity},
  booktitle    = {49th International Colloquium on Automata, Languages, and Programming (ICALP 2022)},
  series       = {Leibniz International Proceedings in Informatics (LIPIcs)},
  volume       = {229},
  pages        = {92:1--92:14},
  year         = {2022},
  publisher    = {Schloss Dagstuhl -- Leibniz-Zentrum f{\"u}r Informatik},
  doi          = {10.4230/LIPIcs.ICALP.2022.92}
}

@misc{BZ26,
  author       = {Bauwens, Bruno and Zimand, Marius},
  title        = {Shorter lists with short programs via unbalanced {$1$}-expanders with almost optimal right size},
  howpublished = {arXiv preprint},
  year         = {2026},
  url          = {https://arxiv.org/abs/2609.14587}
}

@misc{FG26,
  author       = {Fomin, Fedor V. and Golovach, Petr A.},
  title        = {Kernelization lower bounds under {$\mathrm{NP}\ne\mathrm{coNP}$}},
  howpublished = {arXiv preprint},
  year         = {2026},
  url          = {https://arxiv.org/abs/2612.25558}
}

@article{BKM09,
  author       = {Br{\"u}gmann, Daniel and Komusiewicz, Christian and Moser, Hannes},
  title        = {On generating triangle-free graphs},
  journal      = {Electronic Notes in Discrete Mathematics},
  volume       = {32},
  pages        = {51--58},
  year         = {2009},
  doi          = {10.1016/j.endm.2009.02.008}
}

@article{SX24,
  author       = {Sheng, Zimo and Xiao, Mingyu},
  title        = {Kernelization for edge triangle packing and covering via a discharging method},
  journal      = {Theoretical Computer Science},
  volume       = {1004},
  pages        = {114635},
  year         = {2024},
  doi          = {10.1016/j.tcs.2024.114635}
}

@article{LiuX27,
  author       = {Liu, Yuxi and Xiao, Mingyu},
  title        = {Towards optimal kernel for edge triangle deletion},
  journal      = {Theoretical Computer Science},
  volume       = {1089},
  pages        = {116296},
  year         = {2027},
  doi          = {10.1016/j.tcs.2026.116296}
}

@article{Tsur21,
  author       = {Tsur, Dekel},
  title        = {Kernel for {$K_t$}-free edge deletion},
  journal      = {Information Processing Letters},
  volume       = {167},
  pages        = {106082},
  year         = {2021},
  doi          = {10.1016/j.ipl.2020.106082}
}

@inproceedings{ELS20,
  author       = {Eiben, Eduard and Lochet, William and Saurabh, Saket},
  title        = {A polynomial kernel for paw-free editing},
  booktitle    = {15th International Symposium on Parameterized and Exact Computation (IPEC 2020)},
  series       = {Leibniz International Proceedings in Informatics (LIPIcs)},
  volume       = {180},
  pages        = {10:1--10:15},
  year         = {2020},
  publisher    = {Schloss Dagstuhl -- Leibniz-Zentrum f{\"u}r Informatik},
  doi          = {10.4230/LIPIcs.IPEC.2020.10}
}

@article{YKC21,
  author       = {Yuan, Hanchun and Ke, Yuping and Cao, Yixin},
  title        = {Polynomial kernels for paw-free edge modification problems},
  journal      = {Theoretical Computer Science},
  volume       = {891},
  pages        = {1--12},
  year         = {2021},
  doi          = {10.1016/j.tcs.2021.08.015}
}

@article{CRSY22,
  author       = {Cao, Yixin and Rai, Ashutosh and Sandeep, R. B. and Ye, Junjie},
  title        = {A polynomial kernel for diamond-free editing},
  journal      = {Algorithmica},
  volume       = {84},
  number       = {1},
  pages        = {197--215},
  year         = {2022},
  doi          = {10.1007/s00453-021-00891-y}
}

@inproceedings{TPX25,
  author       = {Tian, Kangyi and Pan, Haotian and Xiao, Mingyu},
  title        = {A quadratic vertex kernel for diamond-free edge deletion},
  booktitle    = {Computing and Combinatorics (COCOON 2024), Part I},
  series       = {Lecture Notes in Computer Science},
  volume       = {15161},
  pages        = {455--466},
  year         = {2025},
  publisher    = {Springer},
  doi          = {10.1007/978-981-96-1090-7_37}
}

@misc{TX26,
  author       = {Tian, Kangyi and Xiao, Mingyu},
  title        = {An improved kernel for diamond-free edge editing},
  howpublished = {arXiv preprint},
  year         = {2026},
  url          = {https://arxiv.org/abs/2612.22315}
}

@inproceedings{BEW25,
  author       = {Bel Houari-Durand, S{\'e}hane and Eiben, Eduard and Wahlstr{\"o}m, Magnus},
  title        = {Polynomial kernel and incompressibility for prison-free edge deletion and completion},
  booktitle    = {42nd International Symposium on Theoretical Aspects of Computer Science (STACS 2025)},
  series       = {Leibniz International Proceedings in Informatics (LIPIcs)},
  volume       = {327},
  pages        = {52:1--52:17},
  year         = {2025},
  publisher    = {Schloss Dagstuhl -- Leibniz-Zentrum f{\"u}r Informatik},
  doi          = {10.4230/LIPIcs.STACS.2025.52}
}

@article{GHPP13,
  author       = {Guillemot, Sylvain and Havet, Fr{\'e}d{\'e}ric and Paul, Christophe and Perez, Anthony},
  title        = {On the (non-)existence of polynomial kernels for {$P_\ell$}-free edge modification problems},
  journal      = {Algorithmica},
  volume       = {65},
  number       = {4},
  pages        = {900--926},
  year         = {2013},
  doi          = {10.1007/s00453-012-9619-5}
}

@article{CPT24,
  author       = {Crespelle, Christophe and Pellerin, R{\'e}mi and Thomass{\'e}, St{\'e}phan},
  title        = {A quasi-quadratic vertex-kernel for cograph edge editing},
  journal      = {Discrete Applied Mathematics},
  volume       = {357},
  pages        = {282--296},
  year         = {2024},
  doi          = {10.1016/j.dam.2024.05.014}
}
\end{document}